\documentclass[10pt,a4paper]{article}

\usepackage[T1]{fontenc}
\usepackage[utf8]{inputenc}
\usepackage{lmodern}
\usepackage{mathptmx}
\DeclareMathAlphabet{\mathcal}{OMS}{cmsy}{m}{n}
\usepackage{microtype}
\usepackage[a4paper,margin=18mm,footskip=8mm]{geometry}
\usepackage{amsmath,amssymb,bm}
\usepackage{graphicx}
\usepackage{booktabs}
\usepackage{array}
\usepackage{caption}
\usepackage{enumitem}
\usepackage{multicol}
\usepackage[compact]{titlesec}
\usepackage{xcolor}
\usepackage[numbers,sort&compress]{natbib}
\usepackage[colorlinks=true,linkcolor=blue!45!black,citecolor=blue!45!black,urlcolor=blue!45!black]{hyperref}
\hypersetup{%
  pdftitle={Dynamic subgrid-scale models and shock capturing in Burgers turbulence},
  pdfauthor={Amirhossein Taran},
  pdfkeywords={Burgers turbulence; large-eddy simulation; subgrid-scale modelling; dynamic procedure;
    shock capturing; artificial viscosity}}

\graphicspath{{figures/}}
\titlespacing*{\section}{0pt}{9pt plus 2pt minus 2pt}{4pt plus 1pt}
\titlespacing*{\subsection}{0pt}{7pt plus 2pt minus 2pt}{3pt plus 1pt}
\titlespacing*{\paragraph}{0pt}{5pt plus 1pt minus 1pt}{0.6em}
\AtBeginDocument{%
  \setlength{\abovedisplayskip}{6pt plus 2pt minus 3pt}\setlength{\belowdisplayskip}{6pt plus 2pt minus 3pt}%
  \setlength{\abovedisplayshortskip}{2pt plus 2pt}\setlength{\belowdisplayshortskip}{4pt plus 2pt minus 2pt}}

\makeatletter
\expandafter\def\csname burg@ap.box.diss1\endcsname{70}
\expandafter\def\csname burg@ap.box.diss5\endcsname{96}
\expandafter\def\csname burg@ap.box_fd2.512.cs2diss\endcsname{0.172}
\expandafter\def\csname burg@ap.box_fd2.512.cs2dyn\endcsname{0.172}
\expandafter\def\csname burg@ap.box_fd2.512.csdyn\endcsname{0.41}
\expandafter\def\csname burg@ap.box_fd4.2048.corr.stress.grad\endcsname{0.81}
\expandafter\def\csname burg@ap.box_fd4.2048.corr.stress.smag\endcsname{0.80}
\expandafter\def\csname burg@ap.box_fd4.2048.corr.stress.wl\endcsname{0.42}
\expandafter\def\csname burg@ap.box_fd4.2048.cs2diss\endcsname{0.089}
\expandafter\def\csname burg@ap.box_fd4.2048.dynoverdiss\endcsname{1.61}
\expandafter\def\csname burg@ap.box_fd4.2048.dynoverflux\endcsname{1.10}
\expandafter\def\csname burg@ap.box_fd4.512.backfrac\endcsname{57}
\expandafter\def\csname burg@ap.box_fd4.512.backratio\endcsname{11}
\expandafter\def\csname burg@ap.box_fd4.512.classic\endcsname{21}
\expandafter\def\csname burg@ap.box_fd4.512.classicflux\endcsname{12}
\expandafter\def\csname burg@ap.box_fd4.512.cmixdyn\endcsname{0.108}
\expandafter\def\csname burg@ap.box_fd4.512.corr.stress.smag\endcsname{0.71}
\expandafter\def\csname burg@ap.box_fd4.512.corr.transfer.smag\endcsname{0.80}
\expandafter\def\csname burg@ap.box_fd4.512.cs2diss\endcsname{0.124}
\expandafter\def\csname burg@ap.box_fd4.512.cs2dyn\endcsname{0.144}
\expandafter\def\csname burg@ap.box_fd4.512.cs2dynsimp\endcsname{0.079}
\expandafter\def\csname burg@ap.box_fd4.512.cs2dynstd\endcsname{0.019}
\expandafter\def\csname burg@ap.box_fd4.512.cs2dyntrap6\endcsname{0.083}
\expandafter\def\csname burg@ap.box_fd4.512.cs2ls\endcsname{0.155}
\expandafter\def\csname burg@ap.box_fd4.512.csdiss\endcsname{0.35}
\expandafter\def\csname burg@ap.box_fd4.512.csdyn\endcsname{0.38}
\expandafter\def\csname burg@ap.box_fd4.512.cwldiss\endcsname{0.92}
\expandafter\def\csname burg@ap.box_fd4.512.cwldyn\endcsname{1.14}
\expandafter\def\csname burg@ap.box_fd4.512.cwldynstd\endcsname{0.33}
\expandafter\def\csname burg@ap.box_fd4.512.cwlflux\endcsname{1.61}
\expandafter\def\csname burg@ap.box_fd4.512.dynoverdiss\endcsname{1.16}
\expandafter\def\csname burg@ap.box_fd4.512.dynoverflux\endcsname{0.67}
\expandafter\def\csname burg@ap.box_fd4.64.corr.stress.grad\endcsname{0.63}
\expandafter\def\csname burg@ap.box_fd4.64.corr.stress.smag\endcsname{0.64}
\expandafter\def\csname burg@ap.box_fd4.64.corr.stress.wl\endcsname{0.50}
\expandafter\def\csname burg@ap.box_fd4.cs2dynmax\endcsname{0.147}
\expandafter\def\csname burg@ap.box_fd4.cs2dynmin\endcsname{0.140}
\expandafter\def\csname burg@ap.box_fd4.cwlgrowth\endcsname{2.3}
\expandafter\def\csname burg@ap.box_fd4.cwlslope\endcsname{0.23}
\expandafter\def\csname burg@ap.cond.cs2max\endcsname{0.21}
\expandafter\def\csname burg@ap.cond.cs2mid\endcsname{0.14}
\expandafter\def\csname burg@ap.cond.plateaufrac\endcsname{41}
\expandafter\def\csname burg@ap.cond.plateaufracneg\endcsname{46}
\expandafter\def\csname burg@ap.cond.plateauneg\endcsname{0.16}
\expandafter\def\csname burg@ap.cond.plateaupos\endcsname{0.14}
\expandafter\def\csname burg@ap.cond.smax\endcsname{7}
\expandafter\def\csname burg@ap.cond.sposmax\endcsname{2.4}
\expandafter\def\csname burg@ap.cut_spec.2048.corr.transfer.smag\endcsname{0.97}
\expandafter\def\csname burg@ap.cut_spec.512.backfrac\endcsname{40}
\expandafter\def\csname burg@ap.cut_spec.512.backratio\endcsname{13}
\expandafter\def\csname burg@ap.cut_spec.512.corr.stress.smag\endcsname{0.73}
\expandafter\def\csname burg@ap.cut_spec.512.corr.transfer.smag\endcsname{0.96}
\expandafter\def\csname burg@ap.cut_spec.64.corr.stress.smag\endcsname{0.67}
\expandafter\def\csname burg@ap.cut_spec.64.corr.transfer.smag\endcsname{0.86}
\expandafter\def\csname burg@ap.mixdiff\endcsname{0.036}
\expandafter\def\csname burg@ap.nsnap\endcsname{201}
\expandafter\def\csname burg@ap.sample.gradratio\endcsname{9.5}
\expandafter\def\csname burg@ap.sample.smagratio\endcsname{3.2}
\expandafter\def\csname burg@ap.sample.wlratio\endcsname{5.0}
\expandafter\def\csname burg@ap.taucv\endcsname{3.7}
\expandafter\def\csname burg@apc.512.backratio\endcsname{11}
\expandafter\def\csname burg@apc.512.cs2\endcsname{0.061}
\expandafter\def\csname burg@apc.512.cs2comp\endcsname{0.078}
\expandafter\def\csname burg@apc.512.smagexp\endcsname{12.4}
\expandafter\def\csname burg@apstep.fd2_trap.cs2dyn\endcsname{0.192}
\expandafter\def\csname burg@apstep.fd2_trap.csflux\endcsname{0.67}
\expandafter\def\csname burg@apstep.fd2_trap.dissratio\endcsname{0.77}
\expandafter\def\csname burg@apstep.fd2_trap.dns.cs2flux\endcsname{0.353}
\expandafter\def\csname burg@apstep.fd2_trap.dns.csflux\endcsname{0.59}
\expandafter\def\csname burg@apstep.fd2_trap.dns.frac\endcsname{49}
\expandafter\def\csname burg@apstep.fd2_trap.dns.grad\endcsname{17}
\expandafter\def\csname burg@apstep.fd2_trap.dynratio\endcsname{0.90}
\expandafter\def\csname burg@apstep.fd2_trap.fluxratio\endcsname{0.79}
\expandafter\def\csname burg@apstep.fd2_trap.grad\endcsname{19}
\expandafter\def\csname burg@apstep.fd4_trap.cs2diss\endcsname{0.170}
\expandafter\def\csname burg@apstep.fd4_trap.cs2dyn\endcsname{0.163}
\expandafter\def\csname burg@apstep.fd4_trap.cs2flux\endcsname{0.292}
\expandafter\def\csname burg@apstep.fd4_trap.csflux\endcsname{0.54}
\expandafter\def\csname burg@apstep.fd4_trap.dissratio\endcsname{0.73}
\expandafter\def\csname burg@apstep.fd4_trap.dns.cs2flux\endcsname{0.215}
\expandafter\def\csname burg@apstep.fd4_trap.dns.csflux\endcsname{0.46}
\expandafter\def\csname burg@apstep.fd4_trap.dns.frac\endcsname{58}
\expandafter\def\csname burg@apstep.fd4_trap.dns.grad\endcsname{23}
\expandafter\def\csname burg@apstep.fd4_trap.dynratio\endcsname{0.88}
\expandafter\def\csname burg@apstep.fd4_trap.grad\endcsname{24}
\expandafter\def\csname burg@beta.dsovernone.max\endcsname{47}
\expandafter\def\csname burg@beta.dsovernone.min\endcsname{41}
\expandafter\def\csname burg@campaign.cpuhours\endcsname{15}
\expandafter\def\csname burg@campaign.nles\endcsname{160}
\expandafter\def\csname burg@campaign.nruns\endcsname{172}
\expandafter\def\csname burg@conv.dns_fd2.err512\endcsname{2.6\times10^{-3}}
\expandafter\def\csname burg@conv.dns_fd4_n16384.flat\endcsname{191}
\expandafter\def\csname burg@conv.dns_fd4_n16384.flatref\endcsname{143}
\expandafter\def\csname burg@conv.dns_fd4_n16384.nfields\endcsname{101}
\expandafter\def\csname burg@conv.dns_fd4_n16384.skew\endcsname{\ensuremath{-}6.3}
\expandafter\def\csname burg@conv.dns_fd4_n16384.skewref\endcsname{\ensuremath{-}5.7}
\expandafter\def\csname burg@dns_fd4.budgetpct\endcsname{1.1}
\expandafter\def\csname burg@dns_fd4.dkdt\endcsname{1.7}
\expandafter\def\csname burg@dns_fd4.e1frac\endcsname{27}
\expandafter\def\csname burg@dns_fd4.e3frac\endcsname{49}
\expandafter\def\csname burg@dns_fd4.eps5\endcsname{5.65}
\expandafter\def\csname burg@dns_fd4.epsearly\endcsname{89}
\expandafter\def\csname burg@dns_fd4.epsin5\endcsname{5.71}
\expandafter\def\csname burg@dns_fd4.epsspecpct\endcsname{6.6}
\expandafter\def\csname burg@dns_fd4.eta3\endcsname{2.05}
\expandafter\def\csname burg@dns_fd4.flat\endcsname{133}
\expandafter\def\csname burg@dns_fd4.gradmin\endcsname{158}
\expandafter\def\csname burg@dns_fd4.gradminsig\endcsname{66}
\expandafter\def\csname burg@dns_fd4.h4\endcsname{7.67}
\expandafter\def\csname burg@dns_fd4.hovereta\endcsname{0.37}
\expandafter\def\csname burg@dns_fd4.inj1std\endcsname{96}
\expandafter\def\csname burg@dns_fd4.injstd\endcsname{5}
\expandafter\def\csname burg@dns_fd4.jump\endcsname{0.134}
\expandafter\def\csname burg@dns_fd4.jumprel\endcsname{5.1}
\expandafter\def\csname burg@dns_fd4.ke4\endcsname{3.44}
\expandafter\def\csname burg@dns_fd4.kecv\endcsname{24}
\expandafter\def\csname burg@dns_fd4.kemax4\endcsname{6.6}
\expandafter\def\csname burg@dns_fd4.kemaxt\endcsname{62}
\expandafter\def\csname burg@dns_fd4.kemin4\endcsname{1.8}
\expandafter\def\csname burg@dns_fd4.kewmax4\endcsname{5.4}
\expandafter\def\csname burg@dns_fd4.lint\endcsname{0.43}
\expandafter\def\csname burg@dns_fd4.relint\endcsname{1120}
\expandafter\def\csname burg@dns_fd4.skew\endcsname{\ensuremath{-}5.5}
\expandafter\def\csname burg@dns_fd4.slope8_128\endcsname{\ensuremath{-}1.54}
\expandafter\def\csname burg@dns_fd4.slopeerr8_128\endcsname{0.02}
\expandafter\def\csname burg@dns_fd4.t1\endcsname{46}
\expandafter\def\csname burg@dns_fd4.thickh\endcsname{0.39}
\expandafter\def\csname burg@dns_fd4.tturn\endcsname{16}
\expandafter\def\csname burg@dns_fd4.typwidth\endcsname{2.2}
\expandafter\def\csname burg@dns_fd4.umax\endcsname{0.095}
\expandafter\def\csname burg@dns_fd4.urms\endcsname{0.0262}
\expandafter\def\csname burg@dns_fd4.wallmin\endcsname{20}
\expandafter\def\csname burg@dnsens.budgetres\endcsname{2.3}
\expandafter\def\csname burg@dnsens.fluxconst\endcsname{0.28}
\expandafter\def\csname burg@dnsens.fluxconststd\endcsname{0.02}
\expandafter\def\csname burg@dnsens.fluxmax\endcsname{29}
\expandafter\def\csname burg@dnsens.fluxmaxk\endcsname{194}
\expandafter\def\csname burg@dnsens.khmerr01\endcsname{7}
\expandafter\def\csname burg@dnsens.khmerr03\endcsname{14}
\expandafter\def\csname burg@dnsens.tailexp\endcsname{3.0}
\expandafter\def\csname burg@dnsens.zeta.1\endcsname{0.31}
\expandafter\def\csname burg@dnsens.zeta.2\endcsname{0.58}
\expandafter\def\csname burg@dnsens.zeta.3\endcsname{0.75}
\expandafter\def\csname burg@dnsens.zeta.4\endcsname{0.83}
\expandafter\def\csname burg@dnsens.zeta.6\endcsname{0.83}
\expandafter\def\csname burg@dnsens.zeta.8\endcsname{0.79}
\expandafter\def\csname burg@dnsens.zeta3\endcsname{0.57}
\expandafter\def\csname burg@dnsens.zeta3exact\endcsname{0.59}
\expandafter\def\csname burg@dnsens.zetalo.6\endcsname{0.91}
\expandafter\def\csname burg@dnsens.zetarhi\endcsname{0.3}
\expandafter\def\csname burg@dnsens.zetarlo\endcsname{0.023}
\expandafter\def\csname burg@dnsflux.2048.dissfrac\endcsname{79}
\expandafter\def\csname burg@dnsflux.2048.fluxfrac\endcsname{21}
\expandafter\def\csname burg@dnsflux.512.cumin\endcsname{44}
\expandafter\def\csname burg@dnsflux.512.dissfrac\endcsname{31}
\expandafter\def\csname burg@dnsflux.512.epsin5\endcsname{2.51}
\expandafter\def\csname burg@dnsflux.512.fluxfrac\endcsname{67}
\expandafter\def\csname burg@dnsflux.512.kefrac\endcsname{98.4}
\expandafter\def\csname burg@dnsflux.64.dissfrac\endcsname{3}
\expandafter\def\csname burg@dnsflux.64.fluxfrac\endcsname{94}
\expandafter\def\csname burg@dnshighk.1024\endcsname{1.8}
\expandafter\def\csname burg@dnshighk.2048\endcsname{1.4}
\expandafter\def\csname burg@dnshighk.3072\endcsname{1.2}
\expandafter\def\csname burg@dnshighk.4000\endcsname{1.1}
\expandafter\def\csname burg@dnsseeds.kecv\endcsname{12}
\expandafter\def\csname burg@dnsseeds.nword\endcsname{four}
\expandafter\def\csname burg@dnsseeds.slope\endcsname{\ensuremath{-}1.51}
\expandafter\def\csname burg@dnsseeds.slopestd\endcsname{0.02}
\expandafter\def\csname burg@les.dsmag.orderratio\endcsname{1.21}
\expandafter\def\csname burg@les.hratio\endcsname{16}
\expandafter\def\csname burg@les.hthick\endcsname{41}
\expandafter\def\csname burg@les.hthick1024\endcsname{21}
\expandafter\def\csname burg@les.hthick2048\endcsname{10}
\expandafter\def\csname burg@les.hthick512\endcsname{41}
\expandafter\def\csname burg@les.hthick64\endcsname{329}
\expandafter\def\csname burg@les.mixdiff.fd2\endcsname{0.039}
\expandafter\def\csname burg@les.mixdiff.fd4\endcsname{0.039}
\expandafter\def\csname burg@les.mixdiff.max\endcsname{0.039}
\expandafter\def\csname burg@les.mixdiff.min\endcsname{0.038}
\expandafter\def\csname burg@les.mixexp.fd4\endcsname{0.078}
\expandafter\def\csname burg@les.ref.flat\endcsname{9.5}
\expandafter\def\csname burg@les.ref.skew\endcsname{\ensuremath{-}1.59}
\expandafter\def\csname burg@les128_fd4rk4_dwl.clip\endcsname{4.7}
\expandafter\def\csname burg@les2048_weno5_none.convfrac\endcsname{72}
\expandafter\def\csname burg@les2048_weno5_none.kedef\endcsname{2.9}
\expandafter\def\csname burg@les512_fd2ab2_dsmag.cs\endcsname{0.44}
\expandafter\def\csname burg@les512_fd2ab2_dsmag.nutfac\endcsname{7.5}
\expandafter\def\csname burg@les512_fd2ab2_dsmag.spec.k25\endcsname{81}
\expandafter\def\csname burg@les512_fd2ab2_dwl.corramp\endcsname{0.78}
\expandafter\def\csname burg@les512_fd2ab2_none.kepct\endcsname{+13.4}
\expandafter\def\csname burg@les512_fd2ab2_none.spec.rlowmin\endcsname{0.58}
\expandafter\def\csname burg@les512_fd2ab2_smag.spec.rlowmin\endcsname{0.76}
\expandafter\def\csname burg@les512_fd2ab2_tke.spec.rlowmin\endcsname{0.79}
\expandafter\def\csname burg@les512_fd2rk4_dsmag.coef\endcsname{0.193}
\expandafter\def\csname burg@les512_fd2rk4_dsmag.cs\endcsname{0.44}
\expandafter\def\csname burg@les512_fd2rk4_dsmag.spec.k25hi\endcsname{81}
\expandafter\def\csname burg@les512_fd4rk4_dgrad.gradvar\endcsname{1.38}
\expandafter\def\csname burg@les512_fd4rk4_dgrad.keblock\endcsname{1.4}
\expandafter\def\csname burg@les512_fd4rk4_dgrad.tv\endcsname{1.20}
\expandafter\def\csname burg@les512_fd4rk4_dgrad_stag.err\endcsname{0.166}
\expandafter\def\csname burg@les512_fd4rk4_dsmag.budget\endcsname{0.979}
\expandafter\def\csname burg@les512_fd4rk4_dsmag.coef\endcsname{0.159}
\expandafter\def\csname burg@les512_fd4rk4_dsmag.coefcv\endcsname{17}
\expandafter\def\csname burg@les512_fd4rk4_dsmag.corramp\endcsname{0.44}
\expandafter\def\csname burg@les512_fd4rk4_dsmag.cs\endcsname{0.40}
\expandafter\def\csname burg@les512_fd4rk4_dsmag.err\endcsname{0.195}
\expandafter\def\csname burg@les512_fd4rk4_dsmag.errbox\endcsname{0.193}
\expandafter\def\csname burg@les512_fd4rk4_dsmag.gradvar\endcsname{1.30}
\expandafter\def\csname burg@les512_fd4rk4_dsmag.keblock\endcsname{0.8}
\expandafter\def\csname burg@les512_fd4rk4_dsmag.nutfac\endcsname{6.2}
\expandafter\def\csname burg@les512_fd4rk4_dsmag.sgsfrac\endcsname{62}
\expandafter\def\csname burg@les512_fd4rk4_dsmag.spec\endcsname{0.182}
\expandafter\def\csname burg@les512_fd4rk4_dsmag.spec.k25\endcsname{163}
\expandafter\def\csname burg@les512_fd4rk4_dsmag.spec.k25hi\endcsname{163}
\expandafter\def\csname burg@les512_fd4rk4_dsmag.spec.rkc\endcsname{2.9}
\expandafter\def\csname burg@les512_fd4rk4_dsmag.spechigh\endcsname{0.257}
\expandafter\def\csname burg@les512_fd4rk4_dsmag.speclow\endcsname{0.022}
\expandafter\def\csname burg@les512_fd4rk4_dsmag.speedmed\endcsname{0.22}
\expandafter\def\csname burg@les512_fd4rk4_dsmag.speedq1\endcsname{0.10}
\expandafter\def\csname burg@les512_fd4rk4_dsmag.speedq3\endcsname{0.48}
\expandafter\def\csname burg@les512_fd4rk4_dsmag_adv.tdiv\endcsname{4.5}
\expandafter\def\csname burg@les512_fd4rk4_dsmag_b050.lmneg\endcsname{18}
\expandafter\def\csname burg@les512_fd4rk4_dsmag_b050.spec\endcsname{0.196}
\expandafter\def\csname burg@les512_fd4rk4_dsmag_b100.spec\endcsname{0.204}
\expandafter\def\csname burg@les512_fd4rk4_dsmag_b150.coef\endcsname{0.180}
\expandafter\def\csname burg@les512_fd4rk4_dsmag_b150.lmneg\endcsname{1}
\expandafter\def\csname burg@les512_fd4rk4_dsmag_b150.spec\endcsname{0.294}
\expandafter\def\csname burg@les512_fd4rk4_dsmag_b150.spec.rkc\endcsname{5.9}
\expandafter\def\csname burg@les512_fd4rk4_dsmag_b150.spechigh\endcsname{0.415}
\expandafter\def\csname burg@les512_fd4rk4_dsmag_b150.speclow\endcsname{0.034}
\expandafter\def\csname burg@les512_fd4rk4_dsmag_div.err\endcsname{1.069}
\expandafter\def\csname burg@les512_fd4rk4_dsmag_stag.coefcv\endcsname{10}
\expandafter\def\csname burg@les512_fd4rk4_dsmag_stag.err\endcsname{0.151}
\expandafter\def\csname burg@les512_fd4rk4_dsmag_stag.gradvar\endcsname{0.83}
\expandafter\def\csname burg@les512_fd4rk4_dsmag_stag.sgsfrac\endcsname{76}
\expandafter\def\csname burg@les512_fd4rk4_dsmag_stag.spec.rkc\endcsname{0.5}
\expandafter\def\csname burg@les512_fd4rk4_dwl.coefcv\endcsname{37}
\expandafter\def\csname burg@les512_fd4rk4_dwl.coefpmax\endcsname{3.68}
\expandafter\def\csname burg@les512_fd4rk4_dwl.coefpmin\endcsname{0.45}
\expandafter\def\csname burg@les512_fd4rk4_dwl.corramp\endcsname{0.85}
\expandafter\def\csname burg@les512_fd4rk4_dwl.corrke\endcsname{\ensuremath{-}0.59}
\expandafter\def\csname burg@les512_fd4rk4_dwl.flat\endcsname{13.7}
\expandafter\def\csname burg@les512_fd4rk4_dwl.gradvar\endcsname{1.25}
\expandafter\def\csname burg@les512_fd4rk4_dwl.spec.kmin\endcsname{95}
\expandafter\def\csname burg@les512_fd4rk4_dwl.spec.rmin\endcsname{0.64}
\expandafter\def\csname burg@les512_fd4rk4_dwl.theta\endcsname{0.080}
\expandafter\def\csname burg@les512_fd4rk4_dwl.thetaeff\endcsname{0.079}
\expandafter\def\csname burg@les512_fd4rk4_dwl.thetaeffstd\endcsname{0.018}
\expandafter\def\csname burg@les512_fd4rk4_dwl.tv\endcsname{1.06}
\expandafter\def\csname burg@les512_fd4rk4_dwl_b150.theta\endcsname{0.103}
\expandafter\def\csname burg@les512_fd4rk4_dwl_stag.corramp\endcsname{0.95}
\expandafter\def\csname burg@les512_fd4rk4_dwl_stag.flat\endcsname{21.8}
\expandafter\def\csname burg@les512_fd4rk4_dwl_stag.kedef\endcsname{3.1}
\expandafter\def\csname burg@les512_fd4rk4_dwl_stag.skew\endcsname{\ensuremath{-}2.48}
\expandafter\def\csname burg@les512_fd4rk4_grad.err\endcsname{0.434}
\expandafter\def\csname burg@les512_fd4rk4_grad.sgsfrac\endcsname{16}
\expandafter\def\csname burg@les512_fd4rk4_none.gradvar\endcsname{3.48}
\expandafter\def\csname burg@les512_fd4rk4_none.kepct\endcsname{+9.8}
\expandafter\def\csname burg@les512_fd4rk4_none.spec.rhalf\endcsname{3.5}
\expandafter\def\csname burg@les512_fd4rk4_none.spec.rkc\endcsname{7.4}
\expandafter\def\csname burg@les512_fd4rk4_none.spec.rlowmin\endcsname{0.74}
\expandafter\def\csname burg@les512_fd4rk4_none.spec.xlowabs\endcsname{1.1}
\expandafter\def\csname burg@les512_fd4rk4_none.tv\endcsname{1.80}
\expandafter\def\csname burg@les512_fd4rk4_none_adv.tdiv\endcsname{2.3}
\expandafter\def\csname burg@les512_fd4rk4_none_div.tdiv\endcsname{15.5}
\expandafter\def\csname burg@les512_fd4rk4_smag.err\endcsname{0.352}
\expandafter\def\csname burg@les512_fd4rk4_smag.gradvar\endcsname{2.66}
\expandafter\def\csname burg@les512_fd4rk4_smag.sgsfrac\endcsname{24}
\expandafter\def\csname burg@les512_fd4rk4_smag.spec.rhalf\endcsname{2.3}
\expandafter\def\csname burg@les512_fd4rk4_smag.spec.rkc\endcsname{6.3}
\expandafter\def\csname burg@les512_fd4rk4_smag.spec.rlowmin\endcsname{0.84}
\expandafter\def\csname burg@les512_fd4rk4_smag.tv\endcsname{1.59}
\expandafter\def\csname burg@les512_fd4rk4_smag_cs010.err\endcsname{0.404}
\expandafter\def\csname burg@les512_fd4rk4_smag_cs010.kepct\endcsname{+8.0}
\expandafter\def\csname burg@les512_fd4rk4_smag_cs010.spec\endcsname{0.494}
\expandafter\def\csname burg@les512_fd4rk4_smag_cs040.err\endcsname{0.195}
\expandafter\def\csname burg@les512_fd4rk4_smag_cs040.spec\endcsname{0.188}
\expandafter\def\csname burg@les512_fd4rk4_smag_cs050.err\endcsname{0.175}
\expandafter\def\csname burg@les512_fd4rk4_smag_cs050.spec\endcsname{0.131}
\expandafter\def\csname burg@les512_fd4rk4_smag_cs060.err\endcsname{0.171}
\expandafter\def\csname burg@les512_fd4rk4_smag_cs060.kedef\endcsname{3.0}
\expandafter\def\csname burg@les512_fd4rk4_smag_stag.sgsfrac\endcsname{49}
\expandafter\def\csname burg@les512_fd4rk4_tke.err\endcsname{0.333}
\expandafter\def\csname burg@les512_fd4rk4_tke.gradvar\endcsname{2.33}
\expandafter\def\csname burg@les512_fd4rk4_tke.ksdiss\endcsname{1.12}
\expandafter\def\csname burg@les512_fd4rk4_tke.kslimprod\endcsname{2.4}
\expandafter\def\csname burg@les512_fd4rk4_tke.ksprod\endcsname{0.33}
\expandafter\def\csname burg@les512_fd4rk4_tke.sgsfrac\endcsname{33}
\expandafter\def\csname burg@les512_fd4rk4_tke.spec.rhalf\endcsname{2.1}
\expandafter\def\csname burg@les512_fd4rk4_tke.spec.rkc\endcsname{5.6}
\expandafter\def\csname burg@les512_fd4rk4_tke.tv\endcsname{1.52}
\expandafter\def\csname burg@les512_fd4rk4_tke_ck025.err\endcsname{0.232}
\expandafter\def\csname burg@les512_fd4rk4_tke_ck025.kslimprod\endcsname{0.6}
\expandafter\def\csname burg@les512_fd4rk4_tke_stag.err\endcsname{0.255}
\expandafter\def\csname burg@les512_fd4rk4_tke_stag.kslimprod\endcsname{1.1}
\expandafter\def\csname burg@les512_fd4rk4_tke_stag.sgsfrac\endcsname{55}
\expandafter\def\csname burg@les512_fd4rk4_tke_stag_ck025.err\endcsname{0.169}
\expandafter\def\csname burg@les512_fd4rk4_tke_stag_ck025.kslimprod\endcsname{0.3}
\expandafter\def\csname burg@les512_fd4rk4_tke_stag_upw.err\endcsname{0.273}
\expandafter\def\csname burg@les512_fd4rk4_tke_stag_upw.sgsfrac\endcsname{50}
\expandafter\def\csname burg@les512_fd4rk4_tke_stag_upw_ck025.err\endcsname{0.163}
\expandafter\def\csname burg@les512_fd4rk4_tke_upw.err\endcsname{0.349}
\expandafter\def\csname burg@les512_fd4rk4_tke_upw.sgsfrac\endcsname{26}
\expandafter\def\csname burg@les512_fd4rk4_tke_upw_ck025.err\endcsname{0.223}
\expandafter\def\csname burg@les512_fd6rk4_dsmag.coef\endcsname{0.149}
\expandafter\def\csname burg@les512_fd6rk4_dsmag.cs\endcsname{0.39}
\expandafter\def\csname burg@les512_fd6rk4_dsmag.spec.k25hi\endcsname{186}
\expandafter\def\csname burg@les512_specrk4_dsmag.flat\endcsname{10.1}
\expandafter\def\csname burg@les512_specrk4_dsmag.keratio\endcsname{0.984}
\expandafter\def\csname burg@les512_specrk4_dsmag.skew\endcsname{\ensuremath{-}1.64}
\expandafter\def\csname burg@les512_specrk4_dsmag_trap.keratio\endcsname{0.977}
\expandafter\def\csname burg@les512_specrk4_dwl.flat\endcsname{16.4}
\expandafter\def\csname burg@les512_specrk4_dwl.skew\endcsname{\ensuremath{-}2.19}
\expandafter\def\csname burg@les512_specrk4_none.spec.rkc\endcsname{36.6}
\expandafter\def\csname burg@les512_specrk4_none.spec.xlow\endcsname{4.6}
\expandafter\def\csname burg@les512_weno5_none.gradvar\endcsname{0.31}
\expandafter\def\csname burg@les512_weno5_none.spec\endcsname{0.746}
\expandafter\def\csname burg@les512_weno5_none.spec.rhalf\endcsname{0.23}
\expandafter\def\csname burg@les64_fd4rk4_dgrad.clip\endcsname{14.9}
\expandafter\def\csname burg@les64_fd4rk4_dsmag.clip\endcsname{2.6}
\expandafter\def\csname burg@les64_fd4rk4_dsmag.gradvar\endcsname{2.27}
\expandafter\def\csname burg@les64_fd4rk4_dwl.clip\endcsname{14.4}
\expandafter\def\csname burg@les64_fd4rk4_none.keratio\endcsname{6.147}
\expandafter\def\csname burg@les64_fd4rk4_none.viscfrac\endcsname{71}
\expandafter\def\csname burg@les64_fd4rk4_tke.keratio\endcsname{1.694}
\expandafter\def\csname burg@les64_weno5_none.convfrac\endcsname{97}
\expandafter\def\csname burg@les64_weno5_none.gradvar\endcsname{0.41}
\expandafter\def\csname burg@les64_weno5_none.kedef\endcsname{15.1}
\expandafter\def\csname burg@les64_weno5_none.spec\endcsname{0.563}
\expandafter\def\csname burg@seeds.512.dsmag.coefmax\endcsname{0.159}
\expandafter\def\csname burg@seeds.512.dsmag.coefmin\endcsname{0.147}
\expandafter\def\csname burg@seeds.512.dynkespread\endcsname{0.5}
\expandafter\def\csname burg@sens.ab2rk4.diffmax\endcsname{5\times10^{-4}}
\expandafter\def\csname burg@sens.cons.dsmag.coefearly\endcsname{0.12}
\expandafter\def\csname burg@sens.cons.dsmag.lmneg\endcsname{9}
\expandafter\def\csname burg@sens.cons.dsmag.lmnegearly\endcsname{23}
\expandafter\def\csname burg@sens.cs.050.coefratio\endcsname{1.6}
\expandafter\def\csname burg@sens.cs.050.gainerr\endcsname{11}
\expandafter\def\csname burg@sens.cs.050.gainspec\endcsname{28}
\expandafter\def\csname burg@sens.cs.fluxmatch\endcsname{0.45}
\expandafter\def\csname burg@sens.cs.fluxmatchhi\endcsname{0.5}
\expandafter\def\csname burg@sens.cs.fluxmatchhisgs\endcsname{71}
\expandafter\def\csname burg@sens.cs.fluxmatchlo\endcsname{0.4}
\expandafter\def\csname burg@sens.cs.fluxmatchlosgs\endcsname{62}
\expandafter\def\csname burg@sens.div.dsmag.coefearly\endcsname{0.06}
\expandafter\def\csname burg@sens.div.dsmag.kemax\endcsname{634}
\expandafter\def\csname burg@sens.div.dsmag.lmnegearly\endcsname{52}
\expandafter\def\csname burg@sens.div.dsmag.tclip\endcsname{13}
\expandafter\def\csname burg@sens.div.dsmag.tkemax\endcsname{33.5}
\expandafter\def\csname burg@sens.div.dsmag.umax\endcsname{5.7}
\expandafter\def\csname burg@sens.dsmag.f24\endcsname{0.66}
\expandafter\def\csname burg@sens.dsmag.fboth\endcsname{0.51}
\expandafter\def\csname burg@sens.dsmag.fstag\endcsname{0.78}
\expandafter\def\csname burg@sens.dynke.maxdev\endcsname{4}
\expandafter\def\csname burg@sens.filter.dgrad_simp.coef\endcsname{0.40}
\expandafter\def\csname burg@sens.filter.dsmag_simp.coef\endcsname{0.54}
\expandafter\def\csname burg@sens.filter.dsmag_trap6.coef\endcsname{0.63}
\expandafter\def\csname burg@sens.filtererr.max\endcsname{40}
\expandafter\def\csname burg@sens.filtererr.min\endcsname{8}
\expandafter\def\csname burg@sens.filterfac\endcsname{1.8}
\expandafter\def\csname burg@sens.order24.max\endcsname{34}
\expandafter\def\csname burg@sens.order24.min\endcsname{23}
\expandafter\def\csname burg@sens.order24.none\endcsname{23}
\expandafter\def\csname burg@sens.order46.max\endcsname{20}
\expandafter\def\csname burg@sens.order46.min\endcsname{11}
\expandafter\def\csname burg@sens.order46.none\endcsname{11}
\expandafter\def\csname burg@sens.orderfac\endcsname{21}
\expandafter\def\csname burg@sens.spec6.dsmag\endcsname{0.50}
\expandafter\def\csname burg@sens.spec6.dwl\endcsname{0.60}
\expandafter\def\csname burg@sens.stag.max\endcsname{27}
\expandafter\def\csname burg@sens.stag.min\endcsname{21}
\expandafter\def\csname burg@sens.stagfac\endcsname{15}
\expandafter\def\csname burg@sens.stagfac2\endcsname{20}
\expandafter\def\csname burg@sens.tke.compact.floor\endcsname{12}
\expandafter\def\csname burg@sens.tke.cseq.central.max\endcsname{0.21}
\expandafter\def\csname burg@sens.tke.cseq.central.min\endcsname{0.18}
\expandafter\def\csname burg@sens.tke.cseq.upwind.max\endcsname{0.17}
\expandafter\def\csname burg@sens.tke.cseq.upwind.min\endcsname{0.16}
\expandafter\def\csname burg@sens.tke.upw.errmax\endcsname{7}
\expandafter\def\csname burg@sens.tke.upw.specmax\endcsname{22}
\expandafter\def\csname burg@sens.tke.wide.floor\endcsname{15}
\expandafter\def\csname burg@shock.fd4_simp.cs2rel\endcsname{0.60}
\expandafter\def\csname burg@shock.fd4_trap.cs\endcsname{0.39}
\expandafter\def\csname burg@shock.fd4_trap.cs2\endcsname{0.149}
\expandafter\def\csname burg@shock.fd4_trap.dyn016\endcsname{0.19}
\expandafter\def\csname burg@shock.fd4_trap.theta\endcsname{0.097}
\expandafter\def\csname burg@shock.fd4_trap.w80\endcsname{1.01}
\expandafter\def\csname burg@shock.fd4_trap.wlw80\endcsname{0.85}
\expandafter\def\csname burg@shock.fd4_trap6.cs2rel\endcsname{0.63}
\expandafter\def\csname burg@shockcmp.les.allmax\endcsname{+21}
\expandafter\def\csname burg@shockcmp.les.allmin\endcsname{\ensuremath{-}21}
\expandafter\def\csname burg@shockcmp.les.compactmax\endcsname{\ensuremath{-}9}
\expandafter\def\csname burg@shockcmp.les.maxdev\endcsname{14}
\expandafter\def\csname burg@shockcmp.les.maxdevall\endcsname{21}
\expandafter\def\csname burg@shockcmp.les.nall\endcsname{32}
\expandafter\def\csname burg@shockcmp.les.nword\endcsname{seven}
\expandafter\def\csname burg@shockcmp.les.widemax\endcsname{+14}
\expandafter\def\csname burg@shockcmp.les.widemin\endcsname{\ensuremath{-}3}
\expandafter\def\csname burg@shockcmp.slow.defmax\endcsname{22}
\expandafter\def\csname burg@shockcmp.slow.defmin\endcsname{15}
\expandafter\def\csname burg@shockcmp.theta.def\endcsname{18}
\expandafter\def\csname burg@shockcmp.theta.defmax\endcsname{31}
\expandafter\def\csname burg@shockcmp.theta.defmin\endcsname{16}
\expandafter\def\csname burg@shockcmp.theta.notherword\endcsname{six}
\expandafter\def\csname burg@ss.dsmag.nmax\endcsname{0.179}
\expandafter\def\csname burg@ss.dsmag.nmin\endcsname{0.178}
\expandafter\def\csname burg@ss.dsmag_fd2_trap_c0.05.coef\endcsname{0.329}
\expandafter\def\csname burg@ss.dsmag_fd2_trap_c0.25.coef\endcsname{0.247}
\expandafter\def\csname burg@ss.dsmag_fd2_trap_c1.coef\endcsname{0.175}
\expandafter\def\csname burg@ss.dsmag_fd2_trap_c4.coef\endcsname{0.015}
\expandafter\def\csname burg@ss.dsmag_fd2_trap_c4_x2.coef\endcsname{0.006}
\expandafter\def\csname burg@ss.dsmag_fd2_trap_stag_c0.25.coef\endcsname{0.184}
\expandafter\def\csname burg@ss.dsmag_fd2_trap_stag_c1.coef\endcsname{0.163}
\expandafter\def\csname burg@ss.dsmag_fd2_trap_stag_c4.coef\endcsname{0.032}
\expandafter\def\csname burg@ss.dsmag_fd2_trap_stag_c4_x2.coef\endcsname{0.018}
\expandafter\def\csname burg@ss.dsmag_fd4_trap.coef\endcsname{0.178}
\expandafter\def\csname burg@ss.dsmag_fd4_trap.coefstd\endcsname{0.011}
\expandafter\def\csname burg@ss.dsmag_fd4_trap.over\endcsname{0.22}
\expandafter\def\csname burg@ss.dsmag_fd4_trap.smooth\endcsname{0.35}
\expandafter\def\csname burg@ss.dsmag_fd4_trap.width\endcsname{0.98}
\expandafter\def\csname burg@ss.dsmag_fd4_trap_c0.05.coef\endcsname{0.223}
\expandafter\def\csname burg@ss.dsmag_fd4_trap_c0.25.coef\endcsname{0.204}
\expandafter\def\csname burg@ss.dsmag_fd4_trap_c1.coef\endcsname{0.158}
\expandafter\def\csname burg@ss.dsmag_fd4_trap_stag.coef\endcsname{0.156}
\expandafter\def\csname burg@ss.dsmag_fd4_trap_stag.coefstd\endcsname{0.004}
\expandafter\def\csname burg@ss.dsmag_fd4_trap_stag.over\endcsname{0.13}
\expandafter\def\csname burg@ss.dsmag_fd4_trap_stag.smooth\endcsname{0.06}
\expandafter\def\csname burg@ss.dsmag_fd4_trap_stag.width\endcsname{1.14}
\expandafter\def\csname burg@ss.dsmag_fd4_trap_stag_c0.25.coef\endcsname{0.160}
\expandafter\def\csname burg@ss.dsmag_fd4_trap_stag_c1.coef\endcsname{0.149}
\expandafter\def\csname burg@ss.dwl.nslope\endcsname{0.35}
\expandafter\def\csname burg@ss.dwl.thetamax\endcsname{0.111}
\expandafter\def\csname burg@ss.dwl.thetamin\endcsname{0.105}
\expandafter\def\csname burg@ss.dwl_fd4_trap.theta\endcsname{0.110}
\expandafter\def\csname burg@ss.fixed.compactmax\endcsname{8}
\expandafter\def\csname burg@ss.fixed.widemax\endcsname{23}
\expandafter\def\csname burg@ss.fixed.widemin\endcsname{6}
\expandafter\def\csname burg@ss.grad_fd4.over\endcsname{1.89}
\expandafter\def\csname burg@ss.grad_fd4_x2.over0\endcsname{42}
\expandafter\def\csname burg@ss.mixdiff.min\endcsname{0.041}
\expandafter\def\csname burg@ss.smag_fd4_cs016.over\endcsname{0.49}
\expandafter\def\csname burg@ss.smag_fd4_cs016_stag.over\endcsname{0.36}
\expandafter\def\csname burg@ss.smag_fd4_cs020.over\endcsname{0.43}
\expandafter\def\csname burg@ss.smag_fd4_cs020_stag.over\endcsname{0.31}
\expandafter\def\csname burg@ss.smag_fd4_cs040.over\endcsname{0.24}
\expandafter\def\csname burg@ss.smag_fd4_cs040_stag.over\endcsname{0.13}
\expandafter\def\csname burg@ss.smag_wide_cs016.width\endcsname{3.35}
\expandafter\def\csname burg@ss.smag_wide_cs040.width\endcsname{8.37}
\expandafter\def\csname burg@ss.tke_fd4.over\endcsname{0.40}
\expandafter\def\csname burg@ss.tke_fd4_stag.over\endcsname{0.30}
\expandafter\def\csname burg@ss.tke_fd4_stag_upw.over\endcsname{0.34}
\expandafter\def\csname burg@ss.tke_fd4_upw.over\endcsname{0.46}
\expandafter\def\csname burg@ss.tke_wide.cseq\endcsname{0.19}
\expandafter\def\csname burg@ss.tke_wide.widthdelta\endcsname{0.50}
\expandafter\def\csname burg@sum.seeds.eu\endcsname{6}
\expandafter\def\csname burg@sweep.1024.dsmag.sgsoverflux\endcsname{1.08}
\expandafter\def\csname burg@sweep.1024.dsmagstag.sgsoverflux\endcsname{1.34}
\expandafter\def\csname burg@sweep.1024.smag.sgsoverflux\endcsname{0.32}
\expandafter\def\csname burg@sweep.128.smag.sgsoverflux\endcsname{0.66}
\expandafter\def\csname burg@sweep.128.tke.sgsoverflux\endcsname{0.80}
\expandafter\def\csname burg@sweep.2048.dsmag.sgsoverflux\endcsname{1.44}
\expandafter\def\csname burg@sweep.2048.dsmagstag.sgsoverflux\endcsname{1.76}
\expandafter\def\csname burg@sweep.2048.weno5.numoverflux\endcsname{3.44}
\expandafter\def\csname burg@sweep.512.dsmag.sgsoverflux\endcsname{0.94}
\expandafter\def\csname burg@sweep.512.dsmagstag.sgsoverflux\endcsname{1.14}
\expandafter\def\csname burg@sweep.512.tke.sgsoverflux\endcsname{0.50}
\expandafter\def\csname burg@sweep.64.dsmag.sgsoverflux\endcsname{0.86}
\expandafter\def\csname burg@sweep.64.dsmagstag.sgsoverflux\endcsname{0.99}
\expandafter\def\csname burg@sweep.aeff.drop\endcsname{37}
\expandafter\def\csname burg@sweep.cross.eu\endcsname{512}
\expandafter\def\csname burg@sweep.cs2.max\endcsname{0.159}
\expandafter\def\csname burg@sweep.cs2.min\endcsname{0.135}
\expandafter\def\csname burg@sweep.cs2fc2.max\endcsname{0.195}
\expandafter\def\csname burg@sweep.cs2fc2.min\endcsname{0.175}
\expandafter\def\csname burg@sweep.cs2stag.max\endcsname{0.135}
\expandafter\def\csname burg@sweep.cs2stag.min\endcsname{0.118}
\expandafter\def\csname burg@sweep.cwl.growth\endcsname{2.5}
\expandafter\def\csname burg@sweep.cwl.third\endcsname{3.2}
\expandafter\def\csname burg@sweep.dsmag.ratecoarse\endcsname{0.54}
\expandafter\def\csname burg@sweep.dsmag.ratefine\endcsname{0.97}
\expandafter\def\csname burg@sweep.dsmagstag.ratecoarse\endcsname{0.30}
\expandafter\def\csname burg@sweep.dsmagstag.ratefine\endcsname{0.83}
\expandafter\def\csname burg@sweep.dwl.rates\endcsname{$N^{-0.74}$ over both ranges}
\expandafter\def\csname burg@sweep.fc2.ratio.max\endcsname{2.0}
\expandafter\def\csname burg@sweep.fc2.ratio.min\endcsname{1.4}
\expandafter\def\csname burg@sweep.finest.errspread\endcsname{1.6}
\expandafter\def\csname burg@sweep.finest.nfc4word\endcsname{seven}
\expandafter\def\csname burg@sweep.mixdiff.max\endcsname{0.056}
\expandafter\def\csname burg@sweep.mixdiff.min\endcsname{0.038}
\expandafter\def\csname burg@sweep.stag.belowweno.coarse\endcsname{13}
\expandafter\def\csname burg@sweep.stag.belowweno.coarsemax\endcsname{16}
\expandafter\def\csname burg@sweep.stag.belowweno.max\endcsname{58}
\expandafter\def\csname burg@sweep.stag.belowweno.min\endcsname{13}
\expandafter\def\csname burg@sweep.stag.gain.max\endcsname{49}
\expandafter\def\csname burg@sweep.stag.gain.min\endcsname{6}
\expandafter\def\csname burg@sweep.stag.kedef.max\endcsname{1.9}
\expandafter\def\csname burg@sweep.stag.kedef.min\endcsname{0.5}
\expandafter\def\csname burg@sweep.stag.specbetter.nmax\endcsname{512}
\expandafter\def\csname burg@sweep.theta.max\endcsname{0.080}
\expandafter\def\csname burg@sweep.theta.min\endcsname{0.060}
\expandafter\def\csname burg@sweep.tke.kslimprod.max\endcsname{3.4}
\expandafter\def\csname burg@sweep.tke.kslimprod.min\endcsname{1.6}
\expandafter\def\csname burg@sweep.weno5.ratecoarse\endcsname{0.20}
\expandafter\def\csname burg@sweep.weno5.ratefine\endcsname{0.41}
\expandafter\def\csname burg@sync.dns.efold\endcsname{120}
\expandafter\def\csname burg@sync.dns.finalf\endcsname{0.36}
\expandafter\def\csname burg@sync.dns.initialf\endcsname{1.9}
\expandafter\def\csname burg@sync.les_dsmag.finalf\endcsname{0.35}
\expandafter\def\csname burg@sync.les_none.finalf\endcsname{0.47}
\expandafter\def\csname burg@ver.blowup.adv2\endcsname{2.2}
\expandafter\def\csname burg@ver.blowup.div2\endcsname{2.8}
\expandafter\def\csname burg@ver.cons.skew2\endcsname{1.2\times10^{-12}}
\expandafter\def\csname burg@ver.cons.skew4\endcsname{1.4\times10^{-12}}
\expandafter\def\csname burg@ver.cons.skew6\endcsname{2.4\times10^{-11}}
\expandafter\def\csname burg@ver.drift.rate\endcsname{4.9}
\expandafter\def\csname burg@ver.drift.ratelast\endcsname{4.1}
\expandafter\def\csname burg@ver.forcing.mean\endcsname{0.9996}
\expandafter\def\csname burg@ver.forcing.std\endcsname{0.0068}
\expandafter\def\csname burg@ver.forcing.trunc\endcsname{3.9\times10^{-16}}
\expandafter\def\csname burg@ver.moin.fd2_ab2\endcsname{0.240}
\expandafter\def\csname burg@ver.moin.fd2_rk2\endcsname{0.244}
\expandafter\def\csname burg@ver.moin.fd4_rk4\endcsname{0.064}
\expandafter\def\csname burg@ver.moin.fd6_rk4\endcsname{0.025}
\expandafter\def\csname burg@ver.moin.spec_rk4\endcsname{0.018}
\expandafter\def\csname burg@ver.space.fd2\endcsname{1.99}
\expandafter\def\csname burg@ver.space.fd4\endcsname{3.95}
\expandafter\def\csname burg@ver.space.fd6\endcsname{5.71}
\expandafter\def\csname burg@ver.time.ab2\endcsname{2.00}
\expandafter\def\csname burg@ver.time.euler\endcsname{1.01}
\expandafter\def\csname burg@ver.time.rk2\endcsname{2.02}
\expandafter\def\csname burg@ver.time.rk3\endcsname{3.01}
\expandafter\def\csname burg@ver.time.rk4\endcsname{4.04}
\expandafter\def\csname burg@ver.weno.deficit\endcsname{5}

\newcommand{\val}[1]{\ifcsname burg@#1\endcsname\csname burg@#1\endcsname\else
  \typeout{Missing number: #1}\textbf{??}\fi}
\makeatother

\newcommand{\dd}{\mathrm{d}}
\newcommand{\ee}{\mathrm{e}}
\newcommand{\ii}{\mathrm{i}}
\newcommand{\pd}[2]{\frac{\partial #1}{\partial #2}}
\newcommand{\ub}{\bar{u}}
\newcommand{\avg}[1]{\langle #1 \rangle}
\newcommand{\tf}[1]{\widehat{#1}}
\newcommand{\Cs}{C_s}
\newcommand{\Cwl}{C_{\mathrm{WL}}}
\newcommand{\epsin}{\varepsilon_{\mathrm{in}}}
\newcommand{\epssgs}{\varepsilon_{\mathrm{sgs}}}
\newcommand{\epsnu}{\varepsilon_{\nu}}
\newcommand{\urms}{u_{\mathrm{rms}}}
\newcommand{\code}[1]{\texttt{#1}}
\newcommand{\burg}{\code{burgulence}}
\providecommand{\doi}[1]{\href{https://doi.org/\detokenize{#1}}{doi:\nolinkurl{#1}}}

\begin{document}

\begin{center}
{\Large\bfseries Dynamic subgrid-scale models and shock capturing in Burgers turbulence\par}
\vspace{9pt}
{\large Amirhossein Taran}\\[3pt]
{\small University College Dublin, Belfield, Dublin 4, Ireland\\
\href{mailto:amirhossein.taran@ucd.ie}{\nolinkurl{amirhossein.taran@ucd.ie}}}
\end{center}
\vspace{2pt}

\begin{abstract}
\noindent The stochastically forced one-dimensional Burgers equation is widely used to test subgrid-scale
closures for large-eddy simulation (LES), including machine-learned ones. The present study shows
that this benchmark tests shock capturing on a given grid rather than the modelling of a cascade.
The subgrid energy transfer is concentrated in the shocks, where the exact stress has the Smagorinsky
form, and a closure acts as an artificial viscosity. A single-shock analysis shows that the dynamic
procedure settles at the coefficient that spreads a shock over one grid spacing. This coefficient is
set by the difference stencil and the test filter and does not involve an inertial range. The
parameter-free analysis reproduces the dynamic Smagorinsky coefficients of the LES to within
$\val{shockcmp.les.maxdevall}\,\%$. Constants calibrated for three-dimensional turbulence give an
eddy viscosity several times too small, and static closures with a suitable constant perform like
dynamic ones. The order of the scheme and the discretisation of the subgrid term change the pointwise
error more than the choice of dynamic closure. These results are obtained from
$\val{campaign.nles}$ LES on $64$ to $2048$ points, which vary the closure, the numerical method and
the forcing exponent. Since perturbations of a solution decay, each LES is compared point by point
with a direct numerical simulation on $8192$ points with the same force and initial state. For
machine-learned closures, the Smagorinsky model with its standard constant is a weak baseline, which
a new closure can outperform by being more dissipative. Code and reference data are openly available.

\end{abstract}

\section{Introduction}
\label{sec:intro}

The accuracy of a large-eddy simulation (LES) depends on its subgrid-scale (SGS) closure
\citep{Smagorinsky1963,Deardorff1970,Pope2000,Sagaut2006}, and closures are developed and assessed by
comparison with filtered direct numerical simulations (DNS). For the Navier--Stokes equations, such
comparisons are computationally expensive and, because nearby solutions diverge, can only be statistical.
The one-dimensional Burgers equation \citep{Bateman1915,Burgers1948} has therefore long served as an
inexpensive surrogate. It retains the quadratic nonlinearity and the transfer of energy to small
scales. When it is driven by a random force with a power-law spectrum, it develops a power-law
energy spectrum and intermittent small-scale statistics \citep{Chekhlov1995a,Hayot1996}. A fully resolved reference solution is obtained in minutes, and every term of the filtered equation
can be evaluated exactly. Data-driven closures \citep{Duraisamy2019,Sanderse2024} are now commonly tested first on the forced
Burgers equation. However, the conclusions that such a test permits depend on what the benchmark tests.

The flow itself is well understood. The Cole--Hopf transformation maps the unforced equation onto the
heat equation \citep{Hopf1950,Cole1951}. For vanishing viscosity, the solution consists of ramps
separated by shocks \citep{Bec2007}. This state, known as `burgulence' \citep{Frisch2001}, has no
pressure and no vortex stretching. \citet{Chekhlov1995a,Chekhlov1995b} drove the equation with a
white-in-time force with a $k^{-1}$ spectrum. They found $E(k)\propto k^{-5/3}$ together with
`biscaling' of the structure functions, $S_p(r)=\avg{|u(x+r)-u(x)|^p}\propto r^{p/3}$ for $p\le3$ and
$S_p\propto r$ for $p>3$. \citet{Hayot1996,Hayot1997} varied the exponent $\beta$ of the force variance, $\avg{|\hat\eta_k|^2}\propto|k|^{\beta}$ \citep[see also][]{Medina1989}. They reported that, for $-1<\beta<0$, the low-order exponents remain $\zeta_p=-p\beta/3$, the high orders are dominated by shocks, and
$E(k)\sim k^{-1+2\beta/3}$ \citep{Hayot2000}. \citet{Mitra2005} showed that apparent multiscaling at
intermediate orders is an artefact of slow cross-overs and that bifractal scaling,
$\zeta_p=\min(-p\beta/3,1)$, is likely. The probability density function (PDF) of the velocity
gradient has an algebraic left tail caused by nascent shocks. Its exponent was long debated
\citep{Polyakov1995,E1997,Gotoh1998}, and \citet{E1999,E2000b} argued for $-7/2$. The analogue of Kolmogorov's four-fifths law reads
$\avg{[u(x+r)-u(x)]^3}=-12\,\varepsilon\,r$ for large-scale forcing \citep{Frisch1995,Gao2023}, and
with power-law forcing the right-hand side becomes an integral of the forcing correlation
\citep{Hayot1997b,Mitra2005}. For a force that is periodic in space and white in time,
almost every realisation has a unique solution that attracts all others driven by the same force
\citep{E2000a}. This `one force, one solution' property permits pointwise comparisons.

The conventional closures applied to this flow were developed for three-dimensional turbulence
\citep{Meneveau2000,Sagaut2006,Moser2021}. They include the eddy-viscosity model of
\citet{Smagorinsky1963} with the constant of \citet{Lilly1967}, transport-equation models for the SGS
energy \citep{Deardorff1980,Moeng1984}, the gradient model \citep{Leonard1975,Clark1979}, mixed models \citep{Bardina1980,Zang1993} and the
dynamic procedure \citep{Germano1991,Lilly1992}. This procedure computes the coefficient of a closure from the resolved field with a second, coarser filter, called the test
filter. It has been extended to mixed models \citep{Zang1993,Vreman1996Clark} and to an eddy viscosity
with Kolmogorov scaling \citep{Wong1994}. Eddy-viscosity closures cannot represent backscatter, the
transfer of energy from the subgrid to the resolved scales \citep{Piomelli1991}.

For the Navier--Stokes equations, a closure cannot be separated from the numerical method when the
filter width is set by the grid spacing. \citet{Ghosal1996} showed that the
truncation error of low-order schemes can exceed the SGS force over much of the resolved range.
Aliasing errors and the form of the nonlinear term also affect the result
\citep{Kravchenko1997,Chow2003}, as does the discretisation of the SGS term in a Smagorinsky LES
\citep[see also \citealp{Mehta2019}]{Vire2009}. Dynamic models are sensitive to the width ratio of the
test filter \citep{Najjar1996}. The three-point trapezoidal filter is commonly used with an assumed
ratio of two. By its second moment, its width is $\sqrt6$ grid spacings, whereas that of the Simpson filter is two \citep{Lund1997}. Non-dissipative schemes are preferred because
numerical dissipation competes with the model \citep{Mittal1997,Garnier1999}.
\citet{Morinishi1998} derived fully conservative finite differences of higher order. For the Burgers
equation, the energy-conserving form weights the divergence and advective forms by $2/3$ and $1/3$
\citep{Zabusky1965,Fornberg1973}. In contrast, implicit LES uses the truncation error of a dissipative
scheme, such as a weighted essentially non-oscillatory (WENO) scheme \citep{Jiang1996}, as the closure
\citep{Boris1992,Grinstein2007}. \citet{SolanFustero2021} analysed this approach for Burgers
turbulence.

SGS studies with the Burgers equation began with \citet{Love1980}. \citet{Basu2009} introduced to LES
the configuration considered here, $\beta=-3/4$, for which $E\propto k^{-3/2}$ and the scaling
exponents cross over at $p=4$. In that study, the dynamic Smagorinsky and dynamic Wong--Lilly models
preserved the inertial-range properties of the flow, whereas a simulation without closure did not.
Optimal LES \citep{Das2002}, the filter shape \citep{DeStefano2002} and implicit modelling by
deconvolution \citep{Adams2004} have also been studied on this equation. Further closures have been
tested \citep{LaBryer2015,Bayona2018,Dolaptchiev2013a,Dolaptchiev2013b,Ross2023,ZhaoYin2024,Sun2025},
and explicit and implicit closures have been compared \citep{Li2016,Heinz2016,Maulik2018}. Among the
data-driven approaches, \citet{BarSinai2019} learned discretisations that remain accurate on coarse
grids. \citet{Subel2021} obtained stable LES from neural-network closures and attributed the
instability of naively trained models to the localisation of the SGS term around shocks.
\citet{Alcala2021} learned the distribution of the subgrid flux with a generative model, and
\citet{Melchers2023} found that fitting the closure term alone works poorly. \citet{Shankar2023}
and \citet{vanGastelen2024} embedded known closures and discrete energy conservation in the learned
models. The dynamic Smagorinsky model is the baseline in several of these studies
\citep{Subel2021,TabeJamaat2022}. Closest to the present work are the code PyBurgers
\citep{Gibbs_pyBurgers} and the study of \citet{Sharifi2024}. PyBurgers follows \citet{Basu2009} and
offers the Smagorinsky, dynamic Smagorinsky, dynamic Wong--Lilly and Deardorff closures.
\citet{Sharifi2024} combined these and two further closures with second- and fourth-order conservative
schemes and reported that the second-order scheme amplifies the fluctuations of the dynamic
coefficients.

The test problem itself has received less attention than the closures tested on it. To the author's
knowledge, it has not been explained why the dynamic coefficients take the values they do in a flow whose small scales are shocks. It has also not been established whether constants calibrated for
three-dimensional turbulence are appropriate for this flow. The influence of the discretisation of the SGS term and of the test filter has not been separated from that of the closure. Finally, LES have
been compared with DNS statistically, although the solution is determined by the force. It is therefore not clear what the performance of a closure on this benchmark indicates, or how demanding the conventional baselines for new closures are.

To address these points, $\val{campaign.nles}$ LES on $64$ to $2048$ points are compared with DNS on
$8192$ points, whose accuracy is established with other schemes
and a finer grid. The LES vary the closure, the convective scheme, the discretisation of the SGS term,
the test filter, the time integration, the model constants, and the realisation and the exponent of
the forcing. The convective schemes include fully conservative finite differences of order two, four and
six, a Fourier method, and a WENO scheme as an implicit LES. Each LES is driven by the force of its DNS, truncated to the resolved wavenumbers, and starts from the same state, so that the two can be compared point by point as well as statistically. The closures are examined
a priori and a posteriori. The observations are explained by the behaviour of each closure at
a single shock.

The main result is that the subgrid problem of this flow is a shock-capturing problem. The transfer
to the subgrid scales is concentrated in the shocks, where the exact stress has the Smagorinsky form.
In compression, the one-dimensional Smagorinsky closure is the artificial viscosity of
\citet{VonNeumann1950}, and the dynamic Smagorinsky model is a self-calibrating version of it. Its coefficient is the fixed point at which the dynamic procedure, applied to the steady shock of the model, returns the coefficient with which that shock was computed. This number is set by the difference stencil and the test filter and does not involve an inertial range. The argument has no adjustable parameter and reproduces the dynamic Smagorinsky
coefficients of the turbulent simulations to within $\val{shockcmp.les.maxdev}\,\%$ for $\beta=-3/4$ on $512$ points and $\val{shockcmp.les.maxdevall}\,\%$ overall, including their dependence on the order of the
scheme and the test filter.
In keeping with this, the constants of three-dimensional turbulence give an eddy viscosity several
times too small, and static closures with a suitable constant perform like dynamic ones. The order of the scheme and the discretisation of the SGS term change the pointwise error more than the choice of dynamic closure. The solver, \burg, and the processed results are openly available.

Sections~\ref{sec:formulation} and~\ref{sec:numerics} set out the problem, the closures and the
numerical method, verified in Section~\ref{sec:verification}. Section~\ref{sec:dns} presents
the DNS, Section~\ref{sec:apriori} the a priori analysis, Section~\ref{sec:aposteriori} the
baseline LES and Section~\ref{sec:sensitivity} their sensitivity to the numerical method, the
constants, the resolution and the forcing. Section~\ref{sec:shock} analyses the closures at a single
shock, and Section~\ref{sec:discussion} concludes.

\section{Problem formulation}
\label{sec:formulation}

\subsection{Equation, energy budget and expected scaling}
\label{sec:equation}

The velocity $u(x,t)$ on the periodic domain $0\le x<L=2\pi$ is governed by
\begin{equation}
  \pd{u}{t} + \pd{}{x}\!\left(\frac{u^2}{2}\right) = \nu\,\pd{^2u}{x^2} + \eta(x,t), \qquad u(x,0)=0 .
  \label{eq:burgers}
\end{equation}
With $u=\sum_k \hat u_k(t)\,\ee^{\ii kx}$ and the same convention for $\eta$, the force $\eta$ is Gaussian with
zero mean and
\begin{equation}
  \avg{\hat\eta_k(t)\,\hat\eta_{k'}(t')} = 2D\,|k|^{\beta}\,\delta_{k+k',0}\,\delta(t-t'), \qquad 1\le |k|\le k_f ,
  \label{eq:forcing}
\end{equation}
i.e.\ white in time and with a power-law variance spectrum up to the wavenumber $k_f$. In a simulation, the
force is constant during a time step $\Delta t$, and $\delta(t-t')$ becomes $\delta_{tt'}/\Delta t$
\citep{Basu2009,Gibbs_pyBurgers}. Unless stated otherwise, $\nu=10^{-5}$, $D=10^{-6}$ and
$\beta=-3/4$, and the simulations run to $t=200$ with $\Delta t=10^{-4}$.

With the spectrum $E(k)=\tfrac12\avg{|\hat u_k|^2}$ for $k\ge0$, the energy is
$K=\tfrac12\avg{u^2}=2\sum_{k\ge1}E(k)$. Angular brackets denote an average over
realisations in \eqref{eq:forcing}, over time in $E(k)$, and otherwise over $x$ and, where indicated,
time. Because the force is white in time, its injection rate does not depend on the solution, and the
energy budget reads
\begin{equation}
  \frac{\dd K}{\dd t} = \epsin - \varepsilon, \qquad
  \varepsilon = \nu\avg{(\partial_x u)^2}, \qquad
  \epsin = 2D\sum_{k=1}^{k_f} k^{\beta} .
  \label{eq:budget}
\end{equation}
In a steady state, the energy flux through wavenumber $k$ equals the injection minus the dissipation
below $k$,
\begin{equation}
  \Pi(k) = 2D\sum_{k'=1}^{k} k'^{\beta} \;-\; 4\nu\sum_{k'=1}^{k} k'^2E(k') .
  \label{eq:flux}
\end{equation}
Unlike in turbulence forced at large scales, the injection for $\beta>-1$ is dominated by the small forced scales. Every resolved mode except the Nyquist
mode is forced, $k_f=N/2-1$ for $N$ grid points, so that the injection rate depends on the resolution.
It is $\epsin=\val{dns_fd4.epsin5}\times10^{-5}$ for $N=8192$ and $\val{dnsflux.512.epsin5}\times10^{-5}$ for
$N=512$. An LES is driven by the filtered force only, and the rest of the energy that the DNS receives is injected directly into the subgrid range, where it
is dissipated. There is also no range of constant flux, since each octave receives an injection $\varepsilon(k)\sim D\,k^{1+\beta}$ and $\Pi(k)\propto k^{1+\beta}$ where viscosity is negligible. The Kolmogorov estimate $E(k)\sim\varepsilon(k)^{2/3}k^{-5/3}$ then gives
\begin{equation}
  E(k)\propto k^{-1+2\beta/3}, \qquad \zeta_p=\min(-p\beta/3,\,1),
  \label{eq:spectrum-law}
\end{equation}
the spectrum of \citet{Hayot2000}, $k^{-3/2}$ for $\beta=-3/4$, and the bifractal exponents of the
structure functions $S_p(r)=\avg{|\delta u|^p}$, $\delta u=u(x+r)-u(x)$. For $\beta<-1$ the flux is
dominated by the largest scales. However, the estimate can be expected to hold if it gives a spectrum
less steep than the $k^{-2}$ of a field of shocks, i.e.\ for $\beta>-3/2$ (Section~\ref{sec:beta}).

For $S_3^{\pm}(r)=\avg{(\delta u)^3}$ the equation for the two-point correlation gives the exact
relation \citep{Hayot1997b,Mitra2005}
\begin{equation}
  S_3^{\pm}(r) = 6\nu\,\frac{\dd S_2}{\dd r} - 24D\sum_{k=1}^{k_f} k^{\beta-1}\sin(kr), \qquad
  \sum_{k\ge1} k^{\beta-1}\sin(kr) = \Gamma(\beta)\sin\!\left(\tfrac{\pi\beta}{2}\right) r^{-\beta}
  + \zeta(-\beta)\,r + O(r^3),
  \label{eq:khm}
\end{equation}
where the expansion holds for $-1<\beta<0$ and $k_f^{-1}\ll r\ll1$, and $\zeta$ is the Riemann zeta
function. The leading term gives $\zeta_3=-\beta$. The second term is a consequence of the discrete
wavenumbers of a periodic domain. It has the opposite sign ($\Gamma(\beta)\sin(\pi\beta/2)=4.47$ and
$\zeta(-\beta)=-3.44$ for $\beta=-3/4$) and decays only slightly faster, so that the local exponent of
$-S_3^{\pm}$ approaches $-\beta$ slowly as $r$ decreases.

\subsection{The filtered equation}
\label{sec:filtered}

Filtering \eqref{eq:burgers} with a kernel of width $\Delta$ (overbar) gives \citep{Basu2009}
\begin{equation}
  \pd{\ub}{t} + \pd{}{x}\!\left(\frac{\ub^{\,2}}{2}\right)
  = \nu\,\pd{^2\ub}{x^2} - \frac12\,\pd{\tau}{x} + \bar\eta , \qquad
  \tau = \overline{u^2} - \ub^{\,2},
  \label{eq:filtered}
\end{equation}
with the SGS stress $\tau$, and the resolved energy $K^R=\tfrac12\avg{\ub^{\,2}}$ obeys
\begin{equation}
  \frac{\dd K^R}{\dd t} = \epsin^R - \nu\avg{S^2} - \avg{\Pi_\Delta}, \qquad
  S=\pd{\ub}{x}, \qquad \Pi_\Delta = -\tfrac12\,\tau\,S ,
  \label{eq:resolved-budget}
\end{equation}
where $\epsin^R$ is the injection by the filtered force and $\Pi_\Delta$ is the local transfer to the
subgrid scales. Negative values of $\Pi_\Delta$ are backscatter. In one dimension, $\tau$ is twice the SGS kinetic
energy $k_s$, and it is non-negative for any filter with a non-negative kernel \citep{Vreman1994Realizability}.
The transfer $\Pi_\Delta$ then has the sign of $-S$. Thus, the exact SGS term removes energy in compressions,
i.e.\ in shocks, and returns it in expansions. This does not hold for the sharp spectral cut-off, whose kernel
changes sign. In the simulations, the filter is implicit and $\Delta=h=L/N$. The LES is compared with
DNS fields that are filtered, with the sharp cut-off at the LES Nyquist wavenumber or the box filter
of width $h$, and sampled on the LES grid (Section~\ref{sec:diagnostics}).

\subsection{Subgrid-scale closures}
\label{sec:closures}

Hereafter, the overbar is dropped, and $S=\partial_xu$ is the resolved gradient. Without a closure,
$\tau=0$ and the LES is an under-resolved DNS. The \emph{Smagorinsky} model is
\begin{equation}
  \tau = -2\,\nu_t\,S, \qquad \nu_t = (\Cs\Delta)^2\,|S| ,
  \label{eq:smag}
\end{equation}
with $\Cs=0.16$ unless stated otherwise \citep{Smagorinsky1963,Lilly1967}. The \emph{dynamic
Smagorinsky} model computes $C=\Cs^2$ from the resolved field \citep{Germano1991,Lilly1992}. With a
test filter (hat) of width $\widehat\Delta=\alpha\Delta$ and the same coefficient at both levels, the
Germano identity relates the resolved stress $\mathcal L=\tf{u\,u}-\tf u\,\tf u$ to the model,
$\mathcal L=C\,M$, and least squares with averaging over $x$ gives
\begin{equation}
  C = \frac{\avg{\mathcal L\,M}}{\avg{M\,M}}, \qquad
  M = 2\Delta^2\left(\tf{|S|S} - \alpha^2\,|\tf S|\,\tf S\right) ,
  \label{eq:dyn}
\end{equation}
i.e.\ one number per evaluation of the right-hand side. The coefficient is clipped at zero,
as are the coefficients of the two dynamic models below. The baseline test filter is the three-point trapezoidal
filter with $\alpha=2$. The \emph{dynamic Wong--Lilly} model \citep{Wong1994} uses the Kolmogorov
scaling $\nu_t\propto\varepsilon^{1/3}\Delta^{4/3}$ and absorbs the dissipation rate in the coefficient,
\begin{equation}
  \tau = -2\,\Cwl\,\Delta^{4/3}\,S , \qquad \Cwl=\frac{\avg{\mathcal L\mathcal N}}{\avg{\mathcal N\mathcal N}},
  \qquad \mathcal N=2\Delta^{4/3}(1-\alpha^{4/3})\,\tf S,
  \label{eq:wl}
\end{equation}
so that the eddy viscosity is uniform in space. The coefficient $\Cwl$ has the dimension of
$\varepsilon^{1/3}$. The
\emph{Deardorff} model \citep{Deardorff1980,Moeng1984} takes the eddy viscosity from a transport
equation for $k_s$,
\begin{equation}
  \tau = -2\,\nu_t\,S, \quad \nu_t = C_k\,\Delta\,k_s^{1/2}, \qquad
  \pd{k_s}{t} + \pd{(u\,k_s)}{x} = \nu_t\,S^2
     + \pd{}{x}\!\left[(\nu+2\nu_t)\pd{k_s}{x}\right] - C_\varepsilon\,\frac{k_s^{3/2}}{\Delta} ,
  \label{eq:tke}
\end{equation}
with the constants $C_k=0.1$ and $C_\varepsilon=0.7$ of \citet{Deardorff1980}. The production $\nu_tS^2=-\tfrac12\tau S$ is exactly the energy removed from
the resolved scales. The SGS energy $k_s$ starts from $10^{-8}$ and is kept above $10^{-14}$
(Appendix~\ref{app:deardorff}). The \emph{gradient} model is the leading term of the expansion of
$\tau$ in the filter width \citep{Leonard1975,Clark1979}. The \emph{dynamic mixed} model adds to it
a Smagorinsky term with a dynamic coefficient and is the one-dimensional form of the dynamic Clark
model of \citet{Vreman1996Clark}. The two models read
\begin{equation}
  \tau_{\rm grad} = c_g\,\Delta^2\,S^2, \quad c_g=\tfrac1{12}; \qquad
  \tau_{\rm mixed} = c_g\,\Delta^2\,S^2 - 2\,C\,\Delta^2\,|S|\,S, \quad
  C=\frac{\avg{(\mathcal L-H)M}}{\avg{MM}}, \quad H=c_g\Delta^2(\alpha^2\tf S^{\,2}-\tf{S^2}) .
  \label{eq:mixed}
\end{equation}
The gradient model is realisable, i.e.\ its stress is non-negative, and has the sign structure of the
exact transfer,
$\Pi_\Delta=-\tfrac12c_g\Delta^2S^3$.

Three elementary relations connect these closures in one dimension. \label{sec:exact}\emph{(i)}~Where
$S<0$, $S^2=-|S|S$ and the gradient model is the Smagorinsky model with $\Cs^2=c_g/2=1/24$, i.e.\
$\Cs=0.204$. Where $S>0$, it is the same model with a negative eddy viscosity. \emph{(ii)}~Where $S<0$
at all points of the test-filter stencil, $H=(c_g/2)\,M$ identically. If such regions dominate the
averages of the dynamic procedure, the mixed model returns
\begin{equation}
    C = \Cs^2\big|_{\rm dyn} - \frac1{24},
  \label{eq:mixed-identity}
\end{equation}
and by (i) its total stress in compression is that of the dynamic Smagorinsky model. The two models
then differ only where the flow expands. \emph{(iii)}~If production balances dissipation in
\eqref{eq:tke}, $k_s=(C_k/C_\varepsilon)\Delta^2S^2$ and the Deardorff model is a Smagorinsky model with
\begin{equation}
  \Cs = \left(C_k^3/C_\varepsilon\right)^{1/4} = 0.19 .
  \label{eq:tke-equilibrium}
\end{equation}

\section{Numerical method and simulation campaign}
\label{sec:numerics}

\subsection{Spatial discretisation}
\label{sec:conservative}

On the uniform grid $x_i=ih$, a discretisation of the convective term that conserves the momentum
$\avg u$ and the energy $\tfrac12\avg{u^2}$ is nonlinearly stable and non-dissipative, so that all dissipation is due to the
viscous and SGS terms. With the central difference over $2m$ intervals,
$\delta_m f_i=(f_{i+m}-f_{i-m})/(2mh)$, the divergence and advective forms with the weights $2/3$ and
$1/3$ give
\begin{equation}
  \mathcal C_m[u]_i = \tfrac23\,\delta_m\!\left(\tfrac12u^2\right)_i + \tfrac13\,u_i\,\delta_mu_i
  = \frac{(u_{i+m}+u_i+u_{i-m})\,(u_{i+m}-u_{i-m})}{6mh} ,
  \label{eq:skew}
\end{equation}
which for $m=1$ is the scheme of \citet{Zabusky1965}. Both $\mathcal C_m[u]_i$ and
$u_i\,\mathcal C_m[u]_i$ are differences over the distance $mh$ of the fluxes
$(u_i^2+u_iu_{i+m}+u_{i+m}^2)/6$ and $u_iu_{i+m}(u_i+u_{i+m})/6$, which telescope on a periodic grid, so
that the semi-discrete scheme conserves momentum and energy exactly \citep{Majda2002,Jameson2008,Fisher2013}.
No other weighting conserves the energy \citep{Fornberg1973}. Richardson combinations in the manner of
\citet{Morinishi1998} raise the order while retaining both properties, and give
\begin{equation}
  \mathcal C^{(2)}=\mathcal C_1, \qquad
  \mathcal C^{(4)}=\tfrac43\,\mathcal C_1-\tfrac13\,\mathcal C_2, \qquad
  \mathcal C^{(6)}=\tfrac32\,\mathcal C_1-\tfrac35\,\mathcal C_2+\tfrac1{10}\,\mathcal C_3 .
  \label{eq:schemes}
\end{equation}
These are referred to as the fully conservative schemes FC2, FC4 and FC6. The divergence and advective forms with
the same stencils, which conserve momentum only, are available for comparison. The viscous term uses central stencils of the same order. A Fourier pseudo-spectral method serves as an infinite-order scheme for the DNS and for LES without a closure and with the Smagorinsky, dynamic Smagorinsky and dynamic Wong--Lilly closures. Its products (including $|S|S$) are dealiased by the $3/2$ rule \citep{Orszag1971,Canuto2006}. The fifth-order WENO scheme of \citet{Jiang1996} (WENO5)
with global Lax--Friedrichs splitting is used without closure as an implicit LES. The small parameter of its smoothness
indicators is scaled with $\max|u|^4$, since with the customary $10^{-6}$ the nonlinear weights would
be switched off for the small velocities of this problem.

\subsection{Discretisation of the SGS term}
\label{sec:stencils}

The SGS force $F_{\rm sgs}=-\tfrac12\partial_x\tau$ involves two first derivatives. With the \emph{wide}
(collocated) stencil, the gradient, the stress and its divergence are evaluated at the nodes with the
central difference of the convective scheme. For second order and constant eddy viscosity, this gives $\nu_t(u_{i+2}-2u_i+u_{i-2})/(4h^2)$. The SGS term then vanishes for the grid-scale mode $u_i\propto(-1)^i$ and does not damp the shortest resolved wave. With the
\emph{compact} (staggered) stencil, the gradient and the stress are evaluated at the mid-points,
with $S_{i+1/2}=(u_{i+1}-u_i)/h$ at second order and four- and six-point formulas at higher order.
The adjoint of this gradient gives the divergence at the nodes. For second order and constant eddy
viscosity, this gives the three-point Laplacian, with maximum damping at the grid scale. The energy
removed by an eddy-viscosity closure, $\avg{\nu_tS_{i+1/2}^2}$, is then non-negative. In both
variants, the recorded SGS dissipation is the discrete quantity $-\avg{u\,F_{\rm sgs}}$, and the dynamic
coefficients are computed from nodal quantities. The wide stencil, obtained by applying one derivative routine twice, is the baseline.

\subsection{Time integration, forcing and test filters}
\label{sec:time}

The main comparisons use the second-order Adams--Bashforth scheme (AB2) and the classical fourth-order
Runge--Kutta scheme (RK4). The Euler, Heun (RK2) and three-stage strong-stability-preserving (RK3)
schemes \citep{Shu1988} are also available. The force is held fixed over the stages of a Runge--Kutta step
and added as an Euler--Maruyama increment in AB2 \citep{Kloeden1992}, so that every scheme adds exactly
$\Delta t\,\eta^n$ per step. With $\Delta t=10^{-4}$ and $\max|u|\approx0.1$, the Courant number is about
$10^{-2}$ and the diffusion number $\nu\Delta t/h^2$ is $2\times10^{-3}$ for $N=8192$.

\label{sec:forcing-impl}The force is usually obtained from a white field drawn on the computational grid,
so that different grids are driven by different forces. In the present work, the Fourier coefficients
$\hat\eta_k$ are drawn directly. Each octave band $2^b\le k<2^{b+1}$ has its own random-number stream,
whose seed depends only on the master seed and on $b$, and a band is always drawn completely. Simulations that
share the master seed and the time step are then driven by the same realisation on all wavenumbers
that they have in common. Thus, the force of an LES is the sharp truncation of the DNS force at
$k_f=N/2-1$. By
the `one force, one solution' property, an LES and the DNS, both started from rest, approximate the
same solution and can be compared point by point, without sampling noise from the force. The
variability between realisations is assessed with four master seeds.

\label{sec:testfilters-def}The dynamic procedures use the three-point test filter
$\tf f_i=w\,f_{i-1}+(1-2w)f_i+w\,f_{i+1}$ with the trapezoidal weight $w=1/4$ or the Simpson weight
$w=1/6$, whose widths by the second moment are $\sqrt6\,h$ and $2h$ \citep{Lund1997}. The baseline is the
trapezoidal filter with the nominal ratio $\alpha=2$, which is widespread but inconsistent in this
sense. The consistent alternatives, the Simpson filter with $\alpha=2$ and the trapezoidal filter with
$\alpha=\sqrt6$, are examined in Section~\ref{sec:testfilter}. The Fourier solver can also use the sharp cut-off at the wavenumber $N/(2\alpha)$.

\subsection{Software, campaign and diagnostics}
\label{sec:software}

The solver \burg{} uses NumPy \citep{Harris2020}, SciPy \citep{Virtanen2020}, the Numba just-in-time
compiler \citep{Lam2015} and Matplotlib \citep{Hunter2007}. Every number, table and figure of this paper is generated by scripts in its repository
from the stored results. \label{sec:campaign}Table~\ref{tab:campaign} lists the
\val{campaign.nruns} simulations. The baseline LES resolution, $N=512$, is a sixteenth of that of the
DNS.

\begin{table}[t]
\centering
\caption{The simulation campaign. FC$p$: fully conservative scheme of order $p$; closures: none (N),
Smagorinsky (S), dynamic Smagorinsky (DS), dynamic Wong--Lilly (DWL), Deardorff (TKE), gradient (G),
dynamic mixed (DM). Unless noted: wide SGS stencil, trapezoidal test filter ($\alpha=2$), RK4, seed~1.}
\label{tab:campaign}
\footnotesize
\begin{tabular}{@{}p{3.1cm}p{12.4cm}r@{}}
\toprule
Group & Simulations & Runs \\
\midrule
Reference DNS & $N=8192$: FC4 with four forcing seeds; FC2, FC6 and Fourier with seed 1.
  $N=16384$: FC4, same forced band as $N=8192$ & 8 \\
Baseline LES, $N=512$ & \{FC2+AB2, FC2+RK4, FC4+RK4, FC6+RK4\} $\times$ \{N, S, DS, DWL, TKE, DM\}; FC4 with G;
  Fourier with N, S, DS, DWL (cut-off test filter) and DS (trapezoidal) & 30 \\
Convective form & fourth-order stencils in divergence and advective form $\times$ \{N, DS\} & 4 \\
Compact SGS stencil & \{FC2, FC4\} $\times$ \{S, DS, DWL, TKE, DM\} & 10 \\
Transport of $k_s$ & FC4 $\times$ TKE with first-order upwind transport of $k_s$: both stencils, $C_k=0.1$ and $0.25$ & 4 \\
Test filter & FC4 $\times$ \{DS, DWL, DM\} $\times$ \{Simpson with $\alpha=2$, trapezoidal with $\alpha=\sqrt6$\} & 6 \\
Model constants & FC4: Smagorinsky with $\Cs=0.1,\,0.2,\dots,0.6$; Deardorff with $C_k=0.25$, wide and compact stencil & 8 \\
Resolution & $N=64,128,256,1024,2048$: FC4 $\times$ \{N, S, DS, DWL, TKE, DM\}; FC4 $\times$ DS (compact); FC2 $\times$ \{N, DS\} & 45 \\
Implicit LES & WENO5 without closure, $N=64,\dots,2048$ & 6 \\
Forcing realisation & seeds 2--4: FC4 $\times$ \{N, S, DS, DWL, TKE, DM\} at $N=128$ and $512$ & 36 \\
Forcing exponent & $\beta=-\tfrac12,-1,-\tfrac32$: DNS ($N=8192$) and LES ($N=512$; N, DS, DWL) & 12 \\
Synchronisation & random initial condition, forcing seed 1: DNS; LES with N and DS & 3 \\
\midrule
Total & & \val{campaign.nruns} \\
\bottomrule
\end{tabular}
\end{table}

\label{sec:diagnostics}Every $1000$ steps ($0.1$ time units), the energy, its budget and the velocity
are stored. Statistics are taken over $100\le t\le200$, from $1001$ fields ($501$ for the forcing exponents other
than $-3/4$ and $101$ for the DNS on $16384$ points). The budget is recorded
as the resolved viscous dissipation $\epsnu=-\nu\avg{u\,\delta^2u}$ ($\delta^2$ is the discrete second derivative), the SGS dissipation
$\epssgs=-\avg{u\,F_{\rm sgs}}$ and the energy removed by the convective scheme, which vanishes for the
FC schemes. Each DNS field is filtered and sampled on the LES grid. Unless stated otherwise, the filter is the
sharp cut-off that retains $|k|<N/2$, which is the filter implied by the truncation of the force. With
$\tilde u$ the filtered DNS field, the following measures are averaged over $100\le t\le200$. The relative
pointwise error is $e_u=\|u-\tilde u\|_2/\|\tilde u\|_2$, and $\rho$ is the correlation coefficient of
$u$ and $\tilde u$. The energy ratio is $K^R/K^R_{\rm DNS}$, and the spectral error is
$e_E=\big\langle[\log_{10}E(k)-\log_{10}E_{\rm DNS}(k)]^2\big\rangle_k^{1/2}$ over $1\le k\le N/2-1$,
where $e_E=0.1$ corresponds to a typical factor of $1.26$. The skewness $\mathrm{Sk}$ and the flatness
of the resolved gradient are also recorded, together with the total variation
$\sum_i|u_{i+1}-u_i|$, which is a measure of grid-scale oscillations.

\section{Verification}
\label{sec:verification}

\label{sec:moin}
\begin{figure}[t]
\centering
\includegraphics[width=\textwidth]{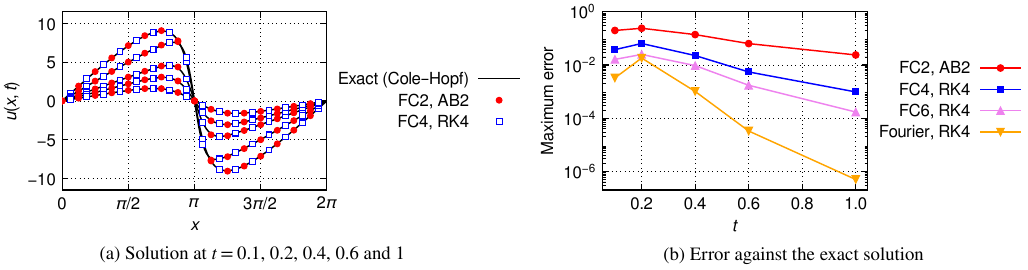}
\caption{Deterministic test case ($u_0=10\sin x$, $\nu=1$, $N=32$, $\Delta t=0.005$): numerical solutions,
shown at alternate grid points, and the exact solution \eqref{eq:colehopf}.}
\label{fig:verif-moin}
\end{figure}

\begin{figure}[t]
\centering
\includegraphics[width=\textwidth]{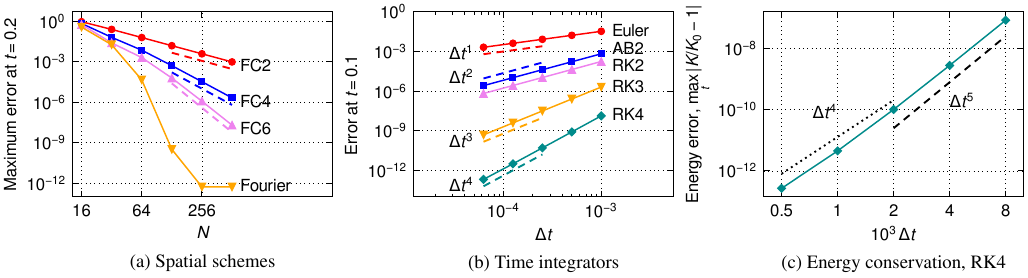}
\caption{Convergence for the test case of Figure~\ref{fig:verif-moin}: (a)~error at $t=0.2$ (RK4,
$\Delta t=2\times10^{-5}$); (b)~error at $t=0.1$ against a solution of the same semi-discrete system
($N=64$, FC6) with a small time step; (c)~largest relative change of the energy in the inviscid
test of Figure~\ref{fig:verif-conservation} with FC4.}
\label{fig:verif-convergence}
\end{figure}

The unforced equation with $u(x,0)=A\sin x$ has the Cole--Hopf solution
\begin{equation}
  u(x,t) = 4\nu\,\frac{\sum_{n\ge1} n\,I_n(R)\,\ee^{-\nu n^2t}\sin nx}
                      {I_0(R)+2\sum_{n\ge1} I_n(R)\,\ee^{-\nu n^2t}\cos nx}, \qquad R=\frac{A}{2\nu},
  \label{eq:colehopf}
\end{equation}
with $I_n$ the modified Bessel functions. For $A=10$ and $\nu=1$, the sine wave steepens into a thin
viscous layer at $x=\pi$ at $t\approx0.2$ and then decays. This is Example~6.8 of \citet{Moin2010},
with $N=32$ and $\Delta t=0.005$ (Figure~\ref{fig:verif-moin}). The layer is resolved by two to three
points. The maximum error over the five instants shown is $\val{ver.moin.fd2_ab2}$ for FC2 with
AB2, $\val{ver.moin.fd4_rk4}$ for
FC4 with RK4, $\val{ver.moin.fd6_rk4}$ for FC6 and $\val{ver.moin.spec_rk4}$ for the Fourier method, to
be compared with the amplitude $10$. With RK2 in place of AB2, the error of FC2 is $\val{ver.moin.fd2_rk2}$, which shows that it is spatial. The observed orders of the FC schemes between $N=128$ and $256$
are $\val{ver.space.fd2}$, $\val{ver.space.fd4}$ and $\val{ver.space.fd6}$, and the Fourier method
converges exponentially down to machine precision (Figure~\ref{fig:verif-convergence}a). The observed temporal orders (Figure~\ref{fig:verif-convergence}b) are $\val{ver.time.euler}$ (Euler), $\val{ver.time.ab2}$ (AB2), $\val{ver.time.rk2}$ (RK2),
$\val{ver.time.rk3}$ (RK3) and $\val{ver.time.rk4}$ (RK4).

\begin{figure}[t]
\centering
\includegraphics[width=\textwidth]{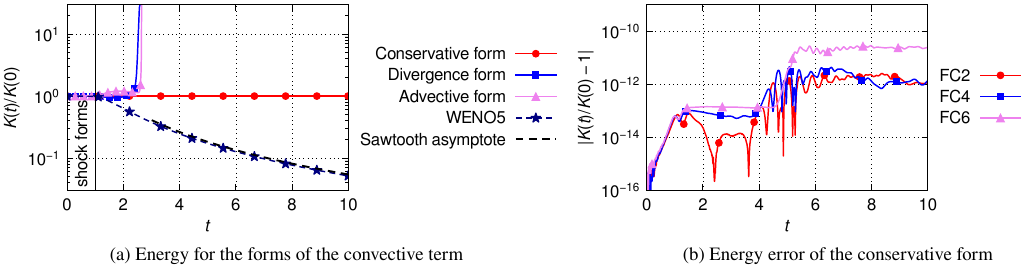}
\caption{Inviscid, unforced test ($u_0=\sin x$, $N=64$, RK4, $\Delta t=10^{-3}$): (a)~fourth-order stencils
in three forms and the WENO scheme; (b)~conservative schemes of order two, four and six.}
\label{fig:verif-conservation}
\end{figure}

\label{sec:verif-conservation}Conservation is tested on the inviscid, unforced equation with
$u_0=\sin x$ on $64$ points, integrated with RK4 and $\Delta t=10^{-3}$ to $t=10$, ten times the time at
which the exact solution forms a shock (Figure~\ref{fig:verif-conservation}). No term dissipates
energy in this test, so that the solutions of the FC schemes develop grid-scale oscillations.
However, their energy at $t=10$ differs from the initial value by only $\val{ver.cons.skew2}$, $\val{ver.cons.skew4}$ and
$\val{ver.cons.skew6}$ in relative terms for orders two, four and six. This error is due to the time integration, and its observed order changes from five at the largest steps to four at the smallest ($\val{ver.drift.rate}$ and $\val{ver.drift.ratelast}$, Figure~\ref{fig:verif-convergence}c), because
the fifth-order contribution, the leading one for a linear system, has the larger coefficient here.
With the same stencils, the divergence and advective forms blow up between
$t=\val{ver.blowup.adv2}$ and $t=\val{ver.blowup.div2}$ for all three orders. The energy of the WENO
solution follows that of the entropy solution, which tends to the sawtooth $u=x/(1+t)$, $|x|<\pi$, with
energy $\pi^2/[6(1+t)^2]$. It lies $\val{ver.weno.deficit}\,\%$ below the energy of the entropy solution at $t=10$, a difference proportional to the grid spacing.

\begin{figure}[t]
\centering
\includegraphics[width=\textwidth]{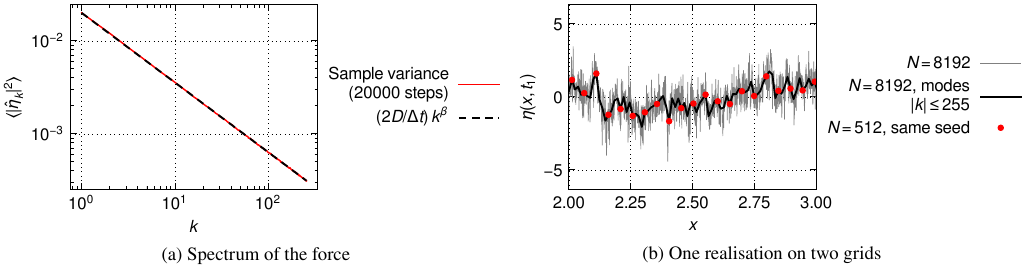}
\caption{The force: (a)~variance of its Fourier coefficients ($N=512$); (b)~one realisation, same
seed, on two grids (every fourth coarse-grid value marked).}
\label{fig:verif-forcing}
\end{figure}

\label{sec:verif-forcing}The sample variance of the Fourier coefficients of the force over $20000$
steps (Figure~\ref{fig:verif-forcing}a) agrees with \eqref{eq:forcing}. Their ratio, averaged over the
forced wavenumbers, is $\val{ver.forcing.mean}$ with a mode-to-mode scatter of $\val{ver.forcing.std}$,
which is the expected sampling error. The force generated on $512$ points equals that generated on
$8192$ points and truncated to the coarse grid to within $\val{ver.forcing.trunc}$
in relative terms (Figure~\ref{fig:verif-forcing}b). The test suite also verifies the adjointness of
the compact gradient and divergence, the energy budget of every closure to machine precision, and the
dynamic coefficients against an independent implementation.

\section{Reference direct numerical simulation}
\label{sec:dns}

\subsection{Resolution and accuracy of the reference solution}
\label{sec:dns-resolution}

The reference solution is computed on $N=8192$ points with FC4 and RK4 (Table~\ref{tab:dns}), in
about $\val{dns_fd4.wallmin}$ minutes on one processor core. The smallest scale of
Burgers turbulence is the thickness of the strongest shocks. A steady viscous shock with jump $a$ has
the profile $u=-(a/2)\tanh(ax/4\nu)$, the maximum compression rate $a^2/8\nu$ and the thickness
$\delta=4\nu/a$, and $80\,\%$ of the jump takes place over $2.2\,\delta$. The strongest shock in the
stored fields is located by the largest compression rate, $|\partial_xu|=\val{dns_fd4.gradmin}$. Its
jump $a_{\max}$ and thickness are listed in Table~\ref{tab:dns}, the jump being measured between the
averages of the velocity over eight grid points on either side of it. For this shock, $80\,\%$ of the
jump takes place within one grid spacing, whereas a shock of amplitude $2\urms$ extends over about $\val{dns_fd4.typwidth}$
spacings. Since the strongest shocks are marginally resolved, the reference is checked directly.

\begin{table}[t]
\centering
\caption{Reference DNS (FC4, RK4, $N=8192$, seed 1), averaged over $100\le t\le200$;
$L_u=\sum_k k^{-1}E(k)/\sum_k E(k)$ and $\ell_d=(\nu^3/\varepsilon)^{1/4}$. The gradient moments,
from differences over one grid spacing, depend on $h$: the $\val{conv.dns_fd4_n16384.nfields}$ fields stored with $16384$ points give $\val{conv.dns_fd4_n16384.skew}$ and $\val{conv.dns_fd4_n16384.flat}$, against $\val{conv.dns_fd4_n16384.skewref}$ and $\val{conv.dns_fd4_n16384.flatref}$ with $8192$.}
\label{tab:dns}
\footnotesize
\begin{tabular}{@{}lc@{\hspace{2em}}lc@{}}
\toprule
Grid spacing $h$ & $\val{dns_fd4.h4}\times10^{-4}$ &
Integral scale $L_u$ & $\val{dns_fd4.lint}$ \\
Kinetic energy $K$ & $\val{dns_fd4.ke4}\times10^{-4}$ &
Turnover time $L_u/\urms$ & $\val{dns_fd4.tturn}$ \\
Injection rate $\epsin$ & $\val{dns_fd4.epsin5}\times10^{-5}$ &
Reynolds number $\urms L_u/\nu$ & $\val{dns_fd4.relint}$ \\
Dissipation rate $\varepsilon$ & $\val{dns_fd4.eps5}\times10^{-5}$ &
Dissipation scale $\ell_d$ & $\val{dns_fd4.eta3}\times10^{-3}$ $(=h/\val{dns_fd4.hovereta})$ \\
Root-mean-square velocity $\urms$ & $\val{dns_fd4.urms}$ &
Largest shock amplitude $a_{\max}$ & $\val{dns_fd4.jump}$ $(=\val{dns_fd4.jumprel}\,\urms)$ \\
Maximum velocity $|u|_{\max}$ & $\val{dns_fd4.umax}$ &
Thickness of that shock, $4\nu/a_{\max}$ & $\val{dns_fd4.thickh}\,h$ \\
Gradient skewness & $\val{dns_fd4.skew}$ &
Gradient flatness & $\val{dns_fd4.flat}$ \\
\bottomrule
\end{tabular}
\end{table}

\begin{table}[t]
\centering
\caption{Other DNS of the same forcing realisation compared with the reference DNS over
$100\le t\le200$: relative differences of the mean energy and dissipation rate, pointwise difference
$e_u$ after truncation to the stated number of Fourier modes, and spectral difference $e_E$ over the
stated wavenumbers.}
\label{tab:dns-convergence}
\footnotesize\setlength{\tabcolsep}{3.5pt}
\begin{tabular}{lccccccc}
\toprule
 & & & \multicolumn{3}{c}{pointwise difference, filtered to} & \multicolumn{2}{c}{spectrum, $k\le$} \\
\cmidrule(lr){4-6}\cmidrule(lr){7-8}
Simulation & $|\Delta K|/K$ & $|\Delta\varepsilon|/\varepsilon$ & $N=512$ & $N=2048$ & $N=8192$ & $256$ & $2048$ \\
\midrule
FC2, $N=8192$ & $5.3\times10^{-4}$ & $8.3\times10^{-6}$ & $2.6\times10^{-3}$ & $8.4\times10^{-3}$ & $1.2\times10^{-2}$ & $1.7\times10^{-3}$ & $3.4\times10^{-2}$ \\
FC6, $N=8192$ & $6.2\times10^{-5}$ & $3.9\times10^{-6}$ & $5.4\times10^{-5}$ & $4.2\times10^{-4}$ & $2.1\times10^{-3}$ & $7.0\times10^{-5}$ & $7.8\times10^{-3}$ \\
Fourier, $N=8192$ & $1.2\times10^{-4}$ & $5.6\times10^{-5}$ & $6.9\times10^{-5}$ & $5.0\times10^{-4}$ & $5.7\times10^{-3}$ & $1.2\times10^{-4}$ & $1.5\times10^{-2}$ \\
FC4, $N=16384$ & $1.1\times10^{-4}$ & $5.2\times10^{-5}$ & $6.3\times10^{-5}$ & $4.7\times10^{-4}$ & $5.2\times10^{-3}$ & $1.1\times10^{-4}$ & $1.4\times10^{-2}$ \\
\bottomrule
\end{tabular}

\end{table}

Table~\ref{tab:dns-convergence} compares the reference with solutions of the same problem, i.e.\ the
same realisation of the force acting on $|k|\le4095$, obtained with FC2, FC6 and the Fourier method on the same grid
and with FC4 on $16384$ points. The last three are more accurate than the reference. They agree
with it to about one part in $10^4$ in the mean energy and dissipation rate, to within $10^{-4}$
in the fields on the $512$ modes of the baseline LES grid, and to half a per cent at full resolution. On
the modes of each LES grid, the pointwise differences are smaller than the smallest LES error reported below by about two orders of magnitude or more. The differences are
concentrated at the highest wavenumbers, where the solution depends on the discrete viscous operator.
For example, the dissipation rate evaluated from the reference fields with spectral derivatives is
$\val{dns_fd4.epsspecpct}\,\%$ larger than that of the discrete system, which is the quantity that
enters the budget. The FC2 solution on the same grid is further away by a factor of forty ($\val{conv.dns_fd2.err512}$ on the
$512$ modes). Fourth order is therefore needed at this resolution.

\subsection{Flow structure and energy budget}
\label{sec:dns-flow}

\begin{figure}[t]
\centering
\includegraphics[width=\textwidth]{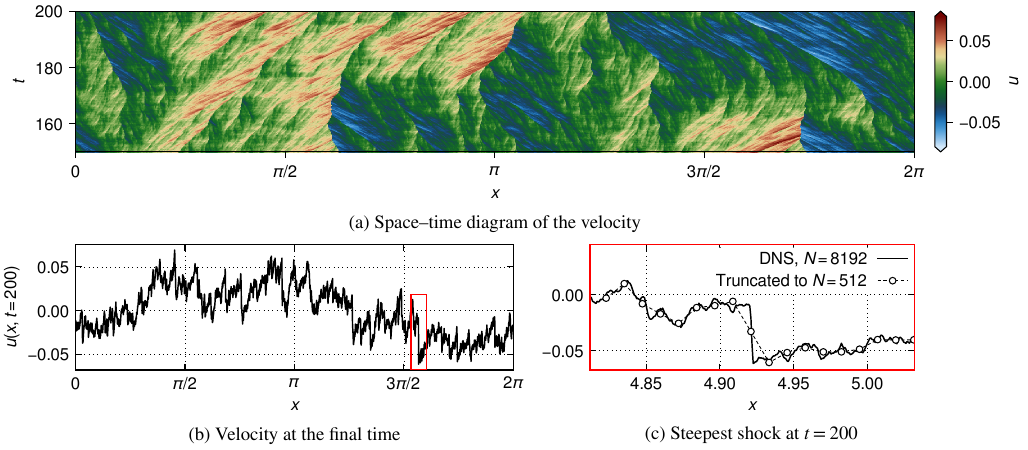}
\caption{Reference DNS. Panel (c) shows the interval framed in (b), with the field truncated to
the Fourier modes of a $512$-point grid and sampled on it.}
\label{fig:dns-fields}
\end{figure}

The velocity consists of a few large-scale ramps bounded by strong shocks, on which shocks of all
smaller amplitudes are superposed (Figure~\ref{fig:dns-fields}). The smaller shocks are generated
continuously by the small-scale forcing, travel towards the stronger shocks and merge with them. The
grid spacing of an
LES on $512$ points is $\val{les.hratio}$ times that of the DNS and $\val{les.hthick}$ times the
thickness of the strongest shock. The shocks are therefore subgrid-scale features, and the cut-off-filtered
field oscillates around them.

\begin{figure}[t]
\centering
\includegraphics[width=\textwidth]{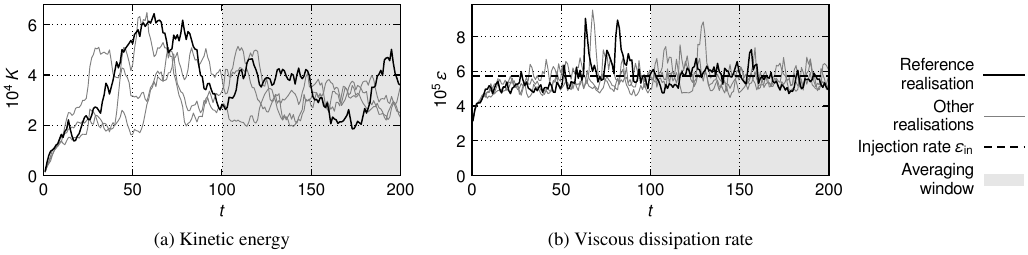}
\caption{Kinetic energy and dissipation rate of the DNS (averages over one time unit) for four
realisations of the force.}
\label{fig:dns-timeseries}
\end{figure}

The small scales reach equilibrium quickly (Figure~\ref{fig:dns-timeseries}). Over $10<t\le20$, the
dissipation already amounts to $\val{dns_fd4.epsearly}\,\%$ of the injection. In contrast, the large scales adjust slowly. The time $E(k)/Dk^\beta$ needed to inject the energy of the mode pair $\pm k$ is
$\val{dns_fd4.t1}$ time units for $k=1$, a mode that holds $\val{dns_fd4.e1frac}\,\%$ of the energy
(the first three modes hold $\val{dns_fd4.e3frac}\,\%$). Consequently, $K$ overshoots to
$\val{dns_fd4.kemax4}\times10^{-4}$ at $t\approx\val{dns_fd4.kemaxt}$ and varies between
$\val{dns_fd4.kemin4}\times10^{-4}$ and $\val{dns_fd4.kewmax4}\times10^{-4}$ within the statistics
window, with a standard deviation of $\val{dns_fd4.kecv}\,\%$ of its mean. The window means of the
\val{dnsseeds.nword} realisations have a standard deviation of $\val{dnsseeds.kecv}\,\%$. A window of six
turnover times is therefore too short for accurate one-point statistics of the large scales, which is
the practical reason for comparing each LES with the DNS of the same realisation. Over the
window, the dissipation rate is $\val{dns_fd4.budgetpct}\,\%$ smaller than $\epsin$ and the energy increases at a
mean rate of $\val{dns_fd4.dkdt}\,\%$ of $\epsin$. Both values are within the statistical uncertainty
of the injection. The work of the force on the mode pair $\pm k$ over a time $T$ has the variance
$8Dk^\beta E(k)\,T$, which for $T=100$ gives a standard deviation of $\val{dns_fd4.injstd}\,\%$ for the
total injection and of $\val{dns_fd4.inj1std}\,\%$ for the first mode.

\begin{figure}[t]
\centering
\includegraphics[width=\textwidth]{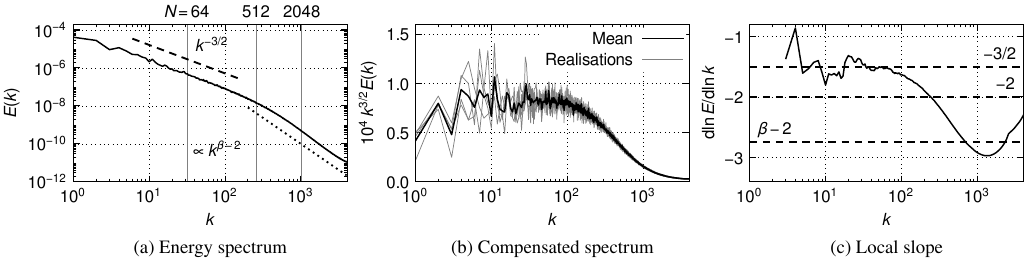}
\caption{DNS energy spectrum averaged over $100\le t\le200$: (a)~mean over the four realisations,
with the predicted slope, the slope $\beta-2$ of the balance between forcing and dissipation, and the
cut-off wavenumbers of three LES grids (vertical lines); (c)~local slope of the mean, from fits over
$0.4$ decades.}
\label{fig:dns-spectrum}
\end{figure}

\begin{figure}[t]
\centering
\includegraphics[width=\textwidth]{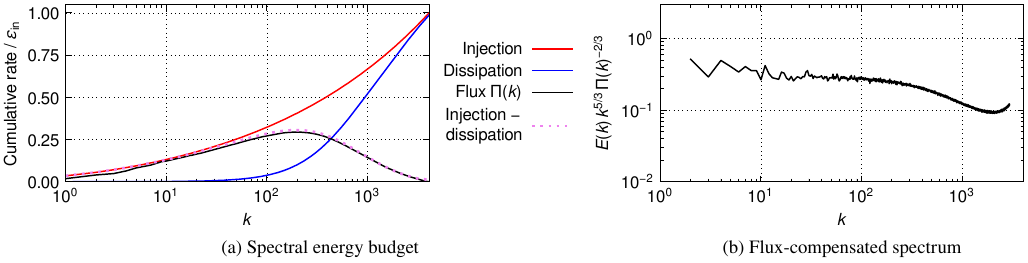}
\caption{Spectral energy budget of the DNS (mean over the realisations): (a)~cumulative injection,
cumulative viscous dissipation, their difference and the energy flux, normalised by the total injection
rate; (b)~spectrum compensated with the local flux.}
\label{fig:dns-budget}
\end{figure}

A power law fitted to the spectrum over $8\le k\le128$ (Figure~\ref{fig:dns-spectrum}) has the exponent
$\val{dns_fd4.slope8_128}\pm\val{dns_fd4.slopeerr8_128}$ for the reference realisation (standard error
of the fit) and $\val{dnsseeds.slope}\pm\val{dnsseeds.slopestd}$ on average over the realisations
(standard deviation between them), in agreement with the prediction $-3/2$. The local slope departs
from this value above $k\approx100$, falls to $-3$ near $k=1300$ and rises again beyond.
The force acts on all wavenumbers, and where the transfer becomes small the spectral
budget reduces to a balance between forcing and dissipation, $E(k)\to Dk^{\beta}/2\nu\tilde k^2$, so that the far
dissipation range is algebraic. Here, $\tilde k^2$ is the symbol of the discrete viscous operator. In the
continuum, $\tilde k^2=k^2$ and the slope is $\beta-2$. The measured spectrum is $\val{dnshighk.1024}$,
$\val{dnshighk.2048}$, $\val{dnshighk.3072}$ and $\val{dnshighk.4000}$ times this limit at $k=1024$,
$2048$, $3072$ and $4000$.

The flux computed from the nonlinear term agrees with \eqref{eq:flux} to within
$\val{dnsens.budgetres}\,\%$ of $\epsin$ at all wavenumbers (Figure~\ref{fig:dns-budget}). There is no range of constant flux, since $\Pi(k)$ increases with $k$ where the dissipation is negligible, reaches its maximum of $\val{dnsens.fluxmax}\,\%$ of the total injection at $k\approx\val{dnsens.fluxmaxk}$ and
decreases beyond. However, the Kolmogorov estimate that gives \eqref{eq:spectrum-law} holds, with
$E(k)\,k^{5/3}\,\Pi(k)^{-2/3}$ constant over $16\le k\le128$ within the scatter, at
$\val{dnsens.fluxconst}\pm\val{dnsens.fluxconststd}$ (twice this for a one-sided
spectral density that integrates to $K$).

\subsection{Structure functions and probability densities}
\label{sec:dns-structure}

\begin{figure}[t]
\centering
\includegraphics[width=\textwidth]{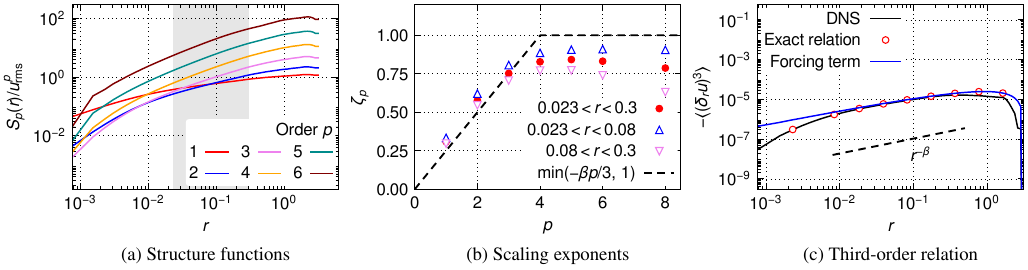}
\caption{Structure functions of the DNS (mean over the realisations): (a)~$S_p(r)=\avg{|\delta u|^p}$,
the shaded band being the range of the fits; (b)~exponents fitted over the band and over its lower and
upper parts; (c)~$-S_3^{\pm}(r)$, the exact relation \eqref{eq:khm} evaluated with the measured spectrum,
and its forcing term alone.}
\label{fig:dns-structure}
\end{figure}

Exponents fitted over $\val{dnsens.zetarlo}\le r\le\val{dnsens.zetarhi}$, from $30h$ to about two
thirds of the integral scale, are $\zeta_1=\val{dnsens.zeta.1}$, $\zeta_2=\val{dnsens.zeta.2}$,
$\zeta_3=\val{dnsens.zeta.3}$, $\zeta_4=\val{dnsens.zeta.4}$, $\zeta_6=\val{dnsens.zeta.6}$ and
$\zeta_8=\val{dnsens.zeta.8}$ (Figure~\ref{fig:dns-structure}). They show the two regimes of bifractal scaling, although their values differ from $\min(p/4,1)$. The low-order exponents are larger, the high-order
ones level off below one, and all depend on the range of the fit. In its lower part, for example, the
high-order exponents are close to $\val{dnsens.zetalo.6}$. Such deviations are to be expected with
little more than one decade of scaling range \citep{Mitra2005}. For the signed third-order structure
function, whose exponent should be $-\beta$, the deviation can be explained. Within the range of the
fits, the DNS satisfies
the exact relation \eqref{eq:khm} to within $\val{dnsens.khmerr01}\,\%$ for $r<0.1$ and
$\val{dnsens.khmerr03}\,\%$ for $r<0.3$. A power law fitted to $-S_3^{\pm}$ over the same range has
the exponent $\val{dnsens.zeta3}$ instead of $-\beta=0.75$, and the same fit applied to the right-hand
side of \eqref{eq:khm} gives $\val{dnsens.zeta3exact}$. Thus, the measured exponent is close to the exact finite-range value. By the expansion in \eqref{eq:khm}, the local exponent of the forcing term is
$0.56$ at $r=0.1$ and $0.67$ at $r=0.01$, the correction being of relative size $0.77\,r^{1/4}$. For
$r>0.3$, the relation is not satisfied by the present sample, because it involves the injection into
the first few modes, whose realised value over the window differs from its expectation by a relative
amount of order one.

\begin{figure}[t]
\centering
\includegraphics[width=\textwidth]{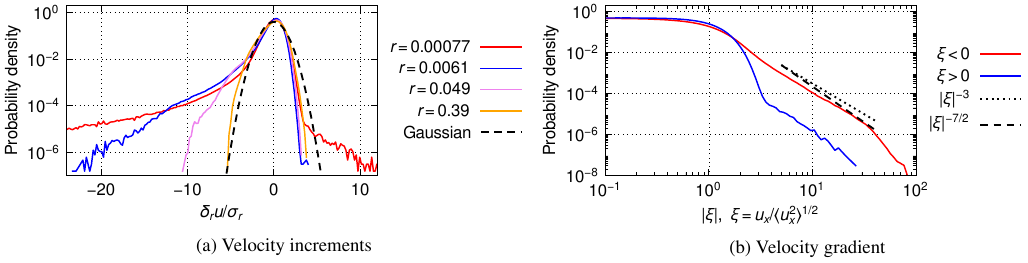}
\caption{Probability densities in the DNS (mean over the realisations): (a)~velocity increments
normalised by their standard deviation $\sigma_r$; (b)~velocity gradient in units of its standard
deviation, for negative and positive values separately.}
\label{fig:dns-pdfs}
\end{figure}

The PDFs of the velocity increments are skewed (Figure~\ref{fig:dns-pdfs}a). Negative
increments, produced by shocks, have a wide tail at small separations, and positive ones are
sub-Gaussian except at the smallest separation. The left tail of the PDF of the velocity gradient is algebraic over about a decade, with
a fitted exponent of $-\val{dnsens.tailexp}$ for $4\le|\xi|\le30$, where $\xi$ is the gradient divided by
its standard deviation. It falls off more steeply beyond $|\xi|\approx40$, where viscosity limits the
compression rate inside the strongest shocks ($|\xi|=\val{dns_fd4.gradminsig}$ at most in the reference realisation, Figure~\ref{fig:dns-pdfs}b). At a
finite Reynolds number and with a force at all scales, the simulation cannot discriminate
between the exponents proposed for the inviscid limit \citep{Polyakov1995,E1997,Gotoh1998,E1999,E2000b}.

\subsection{Implications for large-eddy simulation}
\label{sec:dns-les}

\begin{table}[t]
\centering
\caption{Energy budget of the reference DNS below the cut-off $k_c=N/2-1$ of an LES on $N$ points: share
of the energy and of the total injection at $k\le k_c$ and, relative to that resolved injection, the
flux through $k_c$, computed from the nonlinear term, and the viscous dissipation at $k\le k_c$; their
sum differs from $100\,\%$ because the window is finite.}
\label{tab:dns-cutoff}
\footnotesize
\begin{tabular}{rrccccc}
\toprule
 & & resolved & injection & \multicolumn{3}{c}{share of the resolved injection (\%)} \\
\cmidrule(lr){5-7}
$N$ & $k_c$ & energy (\%) & below $k_c$ (\%) & flux $\Pi(k_c)$ & viscous dissipation & sum \\
\midrule
64 & 31 & 88.0 & 21 & 94 & 3 & 97 \\
128 & 63 & 92.9 & 27 & 91 & 7 & 98 \\
256 & 127 & 96.3 & 35 & 82 & 15 & 97 \\
512 & 255 & 98.4 & 44 & 67 & 31 & 98 \\
1024 & 511 & 99.5 & 55 & 44 & 55 & 99 \\
2048 & 1023 & 99.9 & 67 & 21 & 79 & 100 \\
\bottomrule
\end{tabular}

\end{table}

Table~\ref{tab:dns-cutoff} gives the terms of \eqref{eq:flux} at the cut-off wavenumbers of the LES
grids. An LES
resolves almost all of the kinetic energy ($\val{dnsflux.512.kefrac}\,\%$ on $512$ points) but
receives only part of the injection ($\val{dnsflux.512.cumin}\,\%$). The energy that a closure has to remove is the flux $\Pi(k_c)$,
which on $512$ points is $\val{dnsflux.512.fluxfrac}\,\%$ of the resolved injection. Most of the
remainder is dissipated by the molecular viscosity at resolved scales. The viscous share grows from $\val{dnsflux.64.dissfrac}\,\%$ on $64$ points to $\val{dnsflux.2048.dissfrac}\,\%$ on $2048$ points,
where the LES is a coarse DNS.

\section{A priori analysis}
\label{sec:apriori}

\subsection{Procedure}
\label{sec:apriori-procedure}

The analysis uses \val{ap.nsnap} fields of the reference DNS, one every $0.5$ time units over $100\le t\le200$. The fields are filtered and
sampled on $N=64,\dots,2048$ points with the box filter of width $h=L/N$, i.e.\ the cell average, or
with the sharp cut-off that retains $|k|<N/2$. The cut-off is a projection, and its stress is defined
as the projection of $u^2-\ub^{\,2}$, so that its mean transfer equals the flux \eqref{eq:flux}. The gradient $S$, the SGS force and the transfer
$\Pi_\Delta=-\tfrac12\tau S$ are evaluated at the nodes of the LES grid with the differences of the LES,
of fourth order unless stated otherwise (spectral derivatives for the cut-off), with $\Delta=h$. The
Smagorinsky, Wong--Lilly and gradient ($c_g=1/12$) models are assessed by the
correlation coefficients between modelled and exact stress, force and transfer. The same is done for
the mixed model \eqref{eq:mixed}, with the coefficient of its Smagorinsky part chosen to reproduce the
mean transfer. The \emph{dissipation-matched} value of a coefficient reproduces the mean transfer as it is evaluated on the LES grid, e.g.\
$\Cs^2=\avg{\Pi_\Delta}/\avg{\Delta^2|S|^3}$. A second value is that returned by the dynamic procedure \eqref{eq:dyn} for the filtered DNS field,
and a third, flux-matched value is introduced below.

\subsection{The exact stress and the energy transfer}
\label{sec:apriori-stress}

\begin{figure}[t]
\centering
\includegraphics[width=\textwidth]{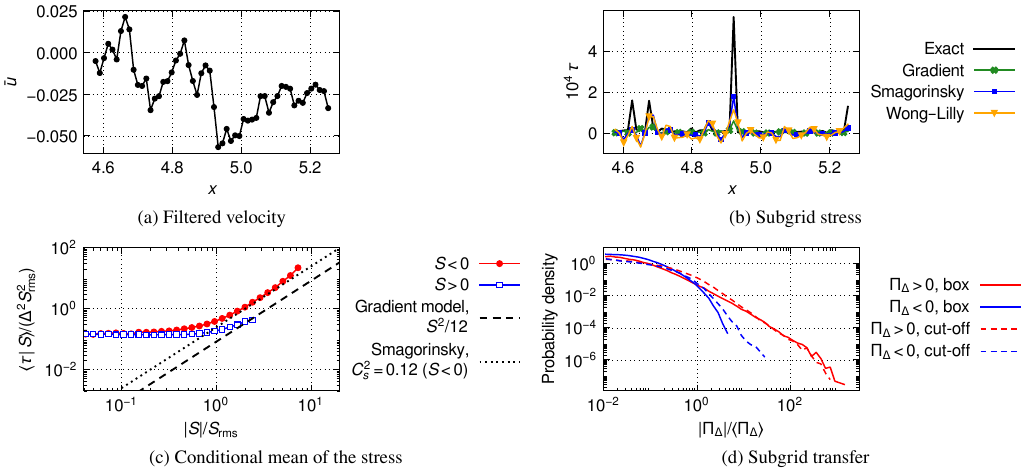}
\caption{Exact SGS stress of the box-filtered DNS for $N=512$: (a,b)~a window of 56 grid points at
$t=200$, with the stresses of the gradient model and of the Smagorinsky and Wong--Lilly models with
dissipation-matched coefficients; (c)~mean stress conditioned on the resolved gradient; (d)~PDF of the
transfer normalised by its mean, for both filters.}
\label{fig:apriori-fields}
\end{figure}

The exact stress is a sequence of isolated spikes, one at each shock, on a low background
(Figure~\ref{fig:apriori-fields}a,b). Its standard deviation is \val{ap.taucv} times its mean. The modelled stresses have their maxima at the same points, but with dissipation-matched coefficients they underestimate the largest spike shown by factors of \val{ap.sample.smagratio} (Smagorinsky),
\val{ap.sample.wlratio} (Wong--Lilly) and \val{ap.sample.gradratio} (gradient). The exact stress of a thin shock is confined to the cell that contains it, whereas a finite-difference gradient is spread
over the neighbouring nodes. The eddy-viscosity stresses are negative where the flow expands, which the exact stress of the box
filter never is.

The mean stress conditioned on the gradient shows two regimes (Figure~\ref{fig:apriori-fields}c). For
gradients weaker than about $0.3$ times the root-mean-square gradient $S_{\rm rms}$, it hardly depends on
$S$ and is nearly the same in compression and expansion,
$\avg{\tau\,|\,S}\approx\val{ap.cond.plateauneg}$ and $\val{ap.cond.plateaupos}\,\Delta^2S_{\rm rms}^2$, or
\val{ap.cond.plateaufracneg} and $\val{ap.cond.plateaufrac}\,\%$ of the unconditional mean. This is the SGS energy of the rough field
between the shocks, which the forcing maintains at all scales. No closure based on the local gradient represents it. In compression stronger than about $2S_{\rm rms}$, the stress grows as $S^2$, the Smagorinsky form $2\Cs^2\Delta^2S^2$. The coefficient is
$\Cs^2\approx\val{ap.cond.cs2mid}$ for $2\le|S|/S_{\rm rms}\le4.5$ and rises to \val{ap.cond.cs2max}
at the strongest compressions found
($|S|\approx\val{ap.cond.smax}S_{\rm rms}$). The gradient model, which has the same form with
$\Cs^2=1/24$, is a factor of three or more too small. Expansions stronger than about
$\val{ap.cond.sposmax}S_{\rm rms}$ hardly occur, because the ramps flatten.

The transfer is even more intermittent (Figure~\ref{fig:apriori-fields}d). For the box filter, the one
per cent of the grid points with the strongest compression provide $\val{ap.box.diss1}\,\%$ of the net
transfer, and the five per cent with the strongest compression provide $\val{ap.box.diss5}\,\%$.
Backscatter is frequent and weak, and it occurs exactly where the resolved flow expands, at
$\val{ap.box_fd4.512.backfrac}\,\%$ of all points, which together return
$\val{ap.box_fd4.512.backratio}\,\%$ of the forward transfer (for the cut-off filter,
$\val{ap.cut_spec.512.backfrac}\,\%$ and $\val{ap.cut_spec.512.backratio}\,\%$). An eddy viscosity cannot
represent this return of energy, whereas the gradient model does so at the correct points in one
dimension, because its transfer $-\tfrac1{24}\Delta^2S^3$ also has the sign of $-S$.

\subsection{Correlations}
\label{sec:apriori-corr}

\begin{table}[t]
\centering
\caption{Correlation coefficients between modelled and exact SGS quantities for $N=512$, from
\val{ap.nsnap} DNS fields (box filter: fourth-order differences; cut-off filter: spectral
derivatives).}
\label{tab:apriori}
\footnotesize
\begin{tabular}{llcccc}
\toprule
Filter & Quantity & Smagorinsky & Wong--Lilly & Gradient & Mixed \\
\midrule
Box & stress $\tau$ & 0.71 & 0.45 & 0.73 & 0.73 \\
 & force $-\tfrac12\partial_x\tau$ & 0.71 & 0.44 & 0.73 & 0.73 \\
 & transfer $\Pi_\Delta$ & 0.80 & 0.71 & 0.80 & 0.80 \\
\midrule
Cut-off & stress $\tau$ & 0.73 & 0.54 & 0.64 & 0.70 \\
 & force $-\tfrac12\partial_x\tau$ & 0.70 & 0.52 & 0.60 & 0.68 \\
 & transfer $\Pi_\Delta$ & 0.96 & 0.86 & 0.95 & 0.95 \\
\bottomrule
\end{tabular}

\end{table}

\begin{figure}[t]
\centering
\includegraphics[width=\textwidth]{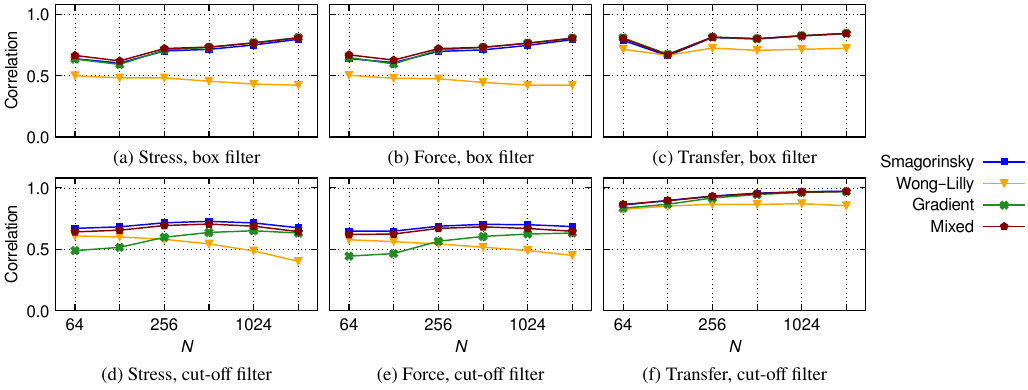}
\caption{Correlation coefficients between modelled and exact stress, force and transfer as functions of
the LES resolution.}
\label{fig:apriori-correlations}
\end{figure}

With the box filter, the Smagorinsky, gradient and mixed models correlate equally well with the exact
stress and force, and even better with the transfer (Table~\ref{tab:apriori},
Figure~\ref{fig:apriori-correlations}). This is expected from relation (i) of Section~\ref{sec:exact}, since the flow is compressive where the stress is large, and there the gradient model is a Smagorinsky model. The Wong--Lilly model correlates less well,
because a stress proportional to $S$ gives too little weight to the shocks and has the wrong sign in
the expansions. For the Smagorinsky model, these values are far above those of three-dimensional turbulence \citep{Clark1979,Bardina1980,Liu1994,Meneveau2000}, where the low
correlation is caused by the misalignment of the stress and strain-rate tensors. Here, both are
scalars, the stress is positive, and its magnitude follows that of the gradient at the shocks.
\citet{Li2016} reported little correlation for the Smagorinsky models in their a priori test of
the Burgers equation, with a different discretisation, filter and flow. With the box filter, the
stress correlations of the Smagorinsky and gradient models rise, though not monotonically, from
\val{ap.box_fd4.64.corr.stress.smag} and \val{ap.box_fd4.64.corr.stress.grad} at $N=64$ to
\val{ap.box_fd4.2048.corr.stress.smag} and \val{ap.box_fd4.2048.corr.stress.grad} at $N=2048$,
whereas that of the Wong--Lilly model falls from \val{ap.box_fd4.64.corr.stress.wl} to
\val{ap.box_fd4.2048.corr.stress.wl}. With the cut-off filter, the stress shows Gibbs oscillations around each shock. The stress correlation of the Smagorinsky model then remains between
\val{ap.cut_spec.64.corr.stress.smag} and \val{ap.cut_spec.512.corr.stress.smag}, and the gradient
model, derived for smooth positive filters, has a lower one than the Smagorinsky and mixed models.
However, the transfer correlation of the Smagorinsky model is \val{ap.cut_spec.64.corr.transfer.smag} to \val{ap.cut_spec.2048.corr.transfer.smag}, because the energy that crosses the cut-off does
so at the shocks, in proportion to the cube of their amplitude, and $|S|^3$ is concentrated in the same
events.

\subsection{Coefficients}
\label{sec:apriori-coef}

\begin{figure}[t]
\centering
\includegraphics[width=\textwidth]{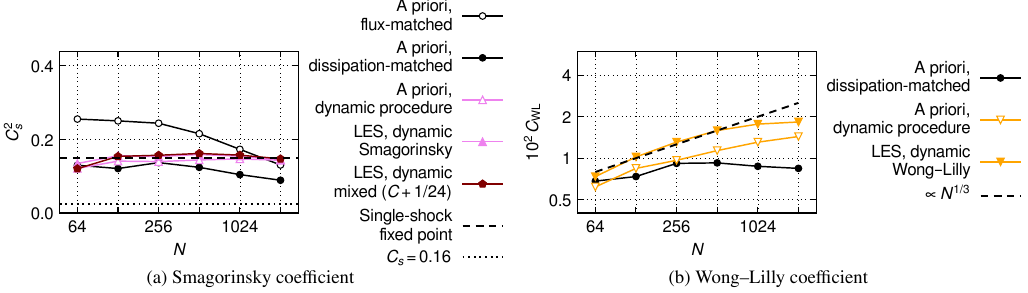}
\caption{Model coefficients as functions of the resolution. A priori values are from the box-filtered
DNS with fourth-order differences; for the dynamic mixed model $C+1/24$ is shown (relation (ii) of
Section~\ref{sec:exact}); the fixed point is that of Section~\ref{sec:dyn-shock} and the scaling
$N^{1/3}$ that of Section~\ref{sec:wl-shock}.}
\label{fig:coefficients}
\end{figure}

\begin{table}[t]
\centering
\caption{Smagorinsky coefficient $\Cs^2$ obtained a priori with the box filter of width $\Delta=h$, for
one isolated thin shock at a random position relative to the grid (Appendix~\ref{app:step}) and from
the filtered DNS at $N=512$. Dissipation-matched: the model reproduces the transfer $-\tfrac12\tau S$
evaluated in the stated way; flux-matched: the model, evaluated at the nodes, dissipates the exact
transfer.}
\label{tab:apriori-step}
\footnotesize
\begin{tabular}{llccc}
\toprule
Coefficient & Evaluation & Isolated shock & Filtered DNS & Ratio \\
\midrule
Dissipation-matched & exact derivative, no sampling & $1/12=0.083$ & 0.061 & 0.73 \\
 & nodal, second order & 0.222 & 0.172 & 0.77 \\
 & nodal, fourth order & 0.170 & 0.124 & 0.73 \\
\midrule
Flux-matched & nodal, second order & 0.444 & 0.353 & 0.79 \\
 & nodal, fourth order & 0.292 & 0.215 & 0.74 \\
\midrule
Dynamic procedure & second order, trapezoidal, $\alpha=2$ & 0.192 & 0.172 & 0.90 \\
 & second order, Simpson, $\alpha=2$ & 0.110 & 0.099 & 0.90 \\
 & second order, trapezoidal, $\alpha=\sqrt6$ & 0.111 & 0.100 & 0.90 \\
 & fourth order, trapezoidal, $\alpha=2$ & 0.163 & 0.144 & 0.88 \\
 & fourth order, Simpson, $\alpha=2$ & 0.089 & 0.079 & 0.89 \\
 & fourth order, trapezoidal, $\alpha=\sqrt6$ & 0.093 & 0.083 & 0.89 \\
\bottomrule
\end{tabular}

\end{table}

\paragraph{Matched Smagorinsky coefficients.}
On the baseline grid, the dissipation of the Smagorinsky model equals the mean transfer of the
box-filtered DNS for $\Cs^2=\val{ap.box_fd4.512.cs2diss}$, i.e.\ $\Cs=\val{ap.box_fd4.512.csdiss}$, when both are evaluated at the nodes with fourth-order differences (Figure~\ref{fig:coefficients}a). A least-squares fit of the force gives
$\Cs^2=\val{ap.box_fd4.512.cs2ls}$. With $\Cs=0.16$, the model would extract only
$\val{ap.box_fd4.512.classic}\,\%$ of this transfer. The dissipation-matched value also depends on the discretisation, as it changes to \val{ap.box_fd2.512.cs2diss} with second-order differences and to \val{apc.512.cs2} when the
filtered field is not sampled and its derivative is exact (from every second field). All three values follow from the geometry
of one thin shock (Appendix~\ref{app:step}, Table~\ref{tab:apriori-step}). After box filtering, the shock is a
ramp of width $\Delta$, whose transfer integrates to $a^3/12$, the dissipation of the shock. The
Smagorinsky model reproduces this value for $\Cs^2=1/12$. On the LES grid, the ramp occupies a single
cell, at
whose node the difference formula gives the gradient $-\sigma a/h$ instead of $-a/h$, with
$\sigma=\tfrac12$, $\tfrac7{12}$ and $\tfrac{37}{60}$ for order two, four and six. The nodal product
$-\tfrac12\tau S$ then captures only the fraction $\sigma$ of the transfer, and the matched coefficient
becomes $2/9$ and \val{apstep.fd4_trap.cs2diss} for second- and fourth-order differences. In the DNS, the fraction of the transfer that remains after the nodal evaluation is
$\val{apstep.fd2_trap.dns.frac}\,\%$ and $\val{apstep.fd4_trap.dns.frac}\,\%$ for the two orders. The gradient model supplies $\val{apstep.fd2_trap.dns.grad}\,\%$ and $\val{apstep.fd4_trap.dns.grad}\,\%$ of the
transfer, against $\val{apstep.fd2_trap.grad}\,\%$ and $\val{apstep.fd4_trap.grad}\,\%$ for one shock. The
DNS coefficients are \val{apstep.fd4_trap.dissratio} to \val{apstep.fd2_trap.dissratio} of the
isolated-shock values because of the flow between the shocks. In the unsampled fields, the ratio of
exact transfer to Smagorinsky dissipation restricted to the compressive points is
\val{apc.512.cs2comp}, close to $1/12=0.083$. However, the backscatter in the expansions removes
$\val{apc.512.backratio}\,\%$ of the forward transfer, and $\val{apc.512.smagexp}\,\%$ of the dissipation of
the model is produced at expanding points. The dissipation-matched coefficient decreases for
$N\ge1024$, to \val{ap.box_fd4.2048.cs2diss} at $N=2048$, where the shocks are no longer thin compared
with the cell.

Because of the factor $\sigma$, the transfer evaluated on the grid is itself too small. The exact
stress, inserted into the difference equations, would remove only about half of the energy crossing the filter scale. A closure that removes all of this energy from the sampled field
needs a coefficient larger by the factor $1/\sigma$, called \emph{flux-matched} here. For one
shock, it is $\Cs^2=4/9$ with second-order and \val{apstep.fd4_trap.cs2flux} with fourth-order differences
($\Cs=\val{apstep.fd2_trap.csflux}$ and \val{apstep.fd4_trap.csflux}). In the DNS, it is
\val{apstep.fd2_trap.dns.cs2flux} and \val{apstep.fd4_trap.dns.cs2flux}, i.e.\
$\Cs=\val{apstep.fd2_trap.dns.csflux}$ and \val{apstep.fd4_trap.dns.csflux}. Against this requirement,
the standard constant removes $\val{ap.box_fd4.512.classicflux}\,\%$ of the energy. Which matched coefficient is relevant cannot be decided a priori, because the shock profile of an LES differs from that of the filtered DNS (Section~\ref{sec:constants}).

\paragraph{Dynamic procedure.}
Applied to the same filtered fields with the trapezoidal test filter and $\alpha=2$, the dynamic
procedure returns $\Cs^2=\val{ap.box_fd4.512.cs2dyn}\pm\val{ap.box_fd4.512.cs2dynstd}$ (mean and
standard deviation over the fields). This is \val{ap.box_fd4.512.dynoverdiss} times the
dissipation-matched and \val{ap.box_fd4.512.dynoverflux} times the flux-matched value. Thus, a priori,
the procedure returns a coefficient of the magnitude that the transfer requires. The value hardly changes with
resolution (\val{ap.box_fd4.cs2dynmin} to \val{ap.box_fd4.cs2dynmax} for $128\le N\le2048$), as
expected for a quantity determined by discontinuities, which have no scale. It does
not follow the decrease of the matched coefficients on the finest grids. At $N=2048$, it exceeds the
dissipation-matched value by a factor of \val{ap.box_fd4.2048.dynoverdiss} and the flux-matched one
by \val{ap.box_fd4.2048.dynoverflux}. The dynamic value is again a property of a filtered shock on the
grid. For an isolated shock, the procedure gives \val{apstep.fd4_trap.cs2dyn} with fourth-order and
\val{apstep.fd2_trap.cs2dyn} with second-order differences, and the DNS values are
\val{apstep.fd4_trap.dynratio} to \val{apstep.fd2_trap.dynratio} of these. The Simpson filter and the
trapezoidal filter with $\alpha=\sqrt6$ lower the coefficient to \val{ap.box_fd4.512.cs2dynsimp} and
\val{ap.box_fd4.512.cs2dyntrap6}, little more than half the baseline value and below the
dissipation-matched value. Hence, the test filter and its nominal width change the coefficient by a factor of almost two. Their influence in three-dimensional flows was examined by \citet{Najjar1996} and \citet{Lund1997}. For the mixed model, the procedure returns
\val{ap.box_fd4.512.cmixdyn}, below the dynamic Smagorinsky coefficient by \val{ap.mixdiff}.
Relation \eqref{eq:mixed-identity}, for compression everywhere, gives $1/24=0.042$.

\paragraph{Wong--Lilly coefficient.}
The dissipation-matched coefficient is $\Cwl=\val{ap.box_fd4.512.cwldiss}\times10^{-2}$ at $N=512$
(the flux-matched value is $\val{ap.box_fd4.512.cwlflux}\times10^{-2}$), and the dynamic procedure returns
$(\val{ap.box_fd4.512.cwldyn}\pm\val{ap.box_fd4.512.cwldynstd})\times10^{-2}$
(Figure~\ref{fig:coefficients}b). The closure was designed so that its coefficient does not depend on
the filter width in an inertial range with Kolmogorov scaling \citep{Wong1994}. In the present flow, the dynamic
coefficient grows by a factor of \val{ap.box_fd4.cwlgrowth} between $N=64$ and $N=2048$, on average as
$N^{\val{ap.box_fd4.cwlslope}}$. An eddy viscosity that is uniform across a shock of amplitude $a$ must
be of order $a\Delta$ to dissipate $a^3/12$ (the value $a\Delta/12$ is exact for the unsampled filtered
shock). Writing it as $\Cwl\Delta^{4/3}$ makes the coefficient proportional to $a\Delta^{-1/3}$
(Section~\ref{sec:wl-shock}).

\label{sec:apriori-summary}In summary, the term to be modelled is concentrated at the shocks, where
the transfer has one sign and the exact stress has the Smagorinsky form with a coefficient several
times the standard $\Cs^2=0.0256$. A single filtered shock reproduces the dependence of this
coefficient on the difference formula, on the evaluation of the transfer and on the test filter. The values of the DNS are \val{apstep.fd4_trap.dynratio} to \val{apstep.fd2_trap.dynratio} of those of the shock for the dynamic and \val{apstep.fd4_trap.dissratio} to \val{apstep.fd2_trap.fluxratio} for the matched coefficients.

\section{A posteriori results: the baseline cases}
\label{sec:aposteriori}

The two baseline configurations on $N=512$ points are FC2 with AB2 and FC4 with RK4. Each is run without a
closure and with the Smagorinsky ($\Cs=0.16$), dynamic Smagorinsky, dynamic Wong--Lilly, Deardorff and
dynamic mixed models, and is driven by the force of the reference DNS truncated to the LES grid. All twelve runs remain stable to $t=200$
(Table~\ref{tab:les-baseline}).

\begin{table}[t]
\centering
\caption{Baseline LES ($N=512$) compared with the filtered DNS over $100\le t\le200$: energy ratio,
pointwise error $e_u$, correlation $\rho$, spectral error $e_E$, SGS dissipation $\epssgs$ and resolved
viscous dissipation $\epsnu$ as fractions of the resolved injection, skewness $\mathrm{Sk}$ of the
resolved gradient (filtered DNS: \val{les.ref.skew}), and coefficient (dynamic models: mean and
standard deviation in time of $\Cs^2$, $\Cwl$ and $C$ of \eqref{eq:mixed}).}
\label{tab:les-baseline}
\footnotesize
\setlength{\tabcolsep}{4pt}
\begin{tabular}{llcccccccc}
\toprule
Scheme & Closure & $K^R/K^R_{\rm DNS}$ & $e_u$ & $\rho$ & $e_E$ & $\varepsilon_{\rm sgs}$ & $\varepsilon_\nu$ & $\mathrm{Sk}$ & Coefficient \\
\midrule
FC2, AB2 & No closure & 1.134 & 0.583 & 0.842 & 0.613 & $0\,\%$ & $97\,\%$ & \ensuremath{-}0.33 & -- \\
 & Smagorinsky & 1.104 & 0.485 & 0.889 & 0.541 & $19\,\%$ & $80\,\%$ & \ensuremath{-}0.49 & $C_s=0.16$ \\
 & Dynamic Smagorinsky & 1.027 & 0.295 & 0.957 & 0.285 & $57\,\%$ & $40\,\%$ & \ensuremath{-}0.73 & $0.193\pm0.046$ \\
 & Dynamic Wong--Lilly & 1.004 & 0.287 & 0.959 & 0.301 & $58\,\%$ & $39\,\%$ & \ensuremath{-}0.89 & $(1.74\pm0.75)\times10^{-2}$ \\
 & Deardorff & 1.094 & 0.462 & 0.898 & 0.504 & $24\,\%$ & $73\,\%$ & \ensuremath{-}0.48 & $C_k=0.1$ \\
 & Dynamic mixed & 1.035 & 0.309 & 0.953 & 0.299 & $55\,\%$ & $43\,\%$ & \ensuremath{-}0.68 & $0.153\pm0.044$ \\
\midrule
FC4, RK4 & No closure & 1.098 & 0.447 & 0.905 & 0.540 & $0\,\%$ & $98\,\%$ & \ensuremath{-}0.52 & -- \\
 & Smagorinsky & 1.068 & 0.352 & 0.940 & 0.440 & $24\,\%$ & $74\,\%$ & \ensuremath{-}0.70 & $C_s=0.16$ \\
 & Dynamic Smagorinsky & 1.004 & 0.195 & 0.981 & 0.182 & $62\,\%$ & $36\,\%$ & \ensuremath{-}1.01 & $0.159\pm0.026$ \\
 & Dynamic Wong--Lilly & 0.985 & 0.211 & 0.977 & 0.239 & $63\,\%$ & $35\,\%$ & \ensuremath{-}1.30 & $(1.59\pm0.58)\times10^{-2}$ \\
 & Deardorff & 1.059 & 0.333 & 0.946 & 0.388 & $33\,\%$ & $65\,\%$ & \ensuremath{-}0.71 & $C_k=0.1$ \\
 & Dynamic mixed & 1.011 & 0.210 & 0.978 & 0.194 & $60\,\%$ & $38\,\%$ & \ensuremath{-}0.92 & $0.120\pm0.025$ \\
\bottomrule
\end{tabular}

\end{table}

\subsection{Velocity fields}
\label{sec:les-fields}

\begin{figure}[t]
\centering
\includegraphics[width=\textwidth]{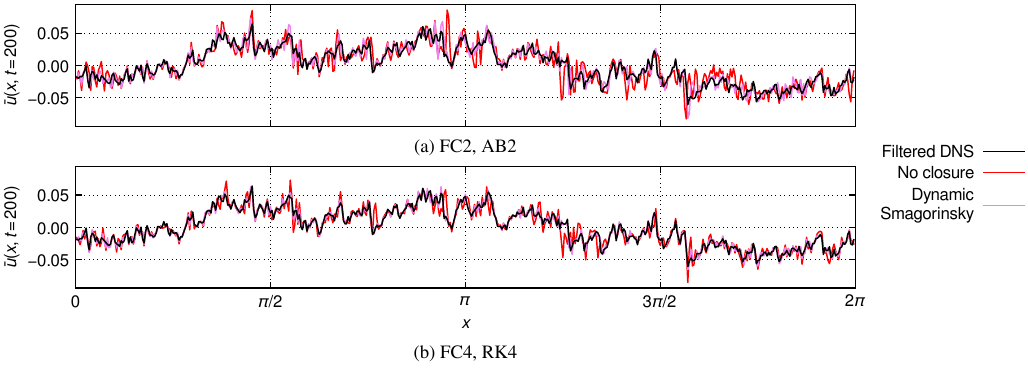}
\caption{Resolved velocity at $t=200$ in the LES and in the filtered DNS.}
\label{fig:les-fields}
\end{figure}

\begin{figure}[t]
\centering
\includegraphics[width=\textwidth]{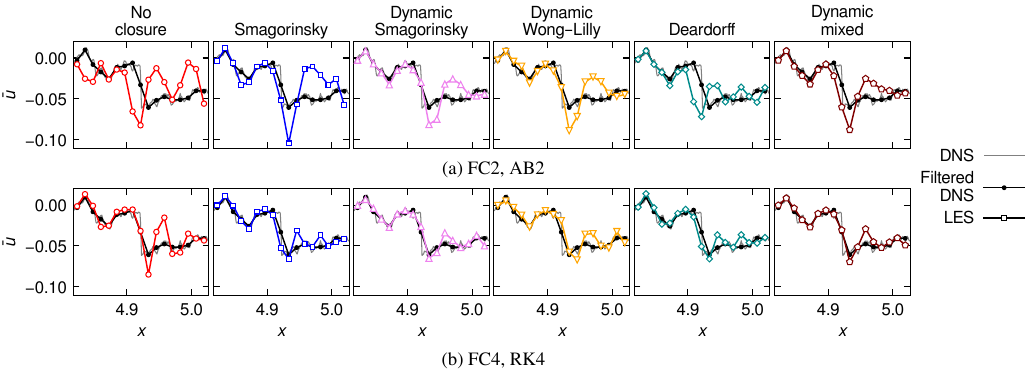}
\caption{The neighbourhood of the strongest shock at $t=200$ (17 points of the LES grid) in the six
baseline runs with each scheme.}
\label{fig:les-zoom}
\end{figure}

After $2\times10^6$ time steps, every LES still follows the DNS in its large-scale features, including
the positions of the shocks (Figure~\ref{fig:les-fields}), and the differences are at small scales.
Without a closure, the solution contains grid-scale oscillations, most of which the dynamic Smagorinsky model removes. The close-up of the
strongest shock shows where the remaining error is located (Figure~\ref{fig:les-zoom}). In the filtered
DNS, the shock occupies one to two cells. Without a closure, it is surrounded by oscillations that in the
FC2 run are as large as the shock itself, and with the Smagorinsky model at its standard constant the
undershoot behind it is nearly as large. The Deardorff model and the three dynamic models capture the
shock over one to two cells, with a smaller undershoot behind it and a damped oscillation that extends
over a few grid spacings, and FC4 reduces both
(Section~\ref{sec:wave-train}).

In all measures of the velocity field and for both schemes, the closures fall into two groups
(Table~\ref{tab:les-baseline}). The three dynamic models halve the pointwise error of the run without a
closure, with a ranking that differs between the two schemes, whereas the two closures with fixed
constants remove a sixth to a quarter of it. Replacing FC2 by FC4 lowers the error of every
run by a quarter to a third. The order of the scheme is therefore the second most important choice, after
that between a fixed and a dynamic coefficient. The error with respect to the box-filtered DNS differs in
the third digit only (\val{les512_fd4rk4_dsmag.errbox} instead of \val{les512_fd4rk4_dsmag.err} for the
dynamic Smagorinsky model).

\subsection{Resolved energy and spectra}
\label{sec:les-energy}

\begin{figure}[t]
\centering
\includegraphics[width=\textwidth]{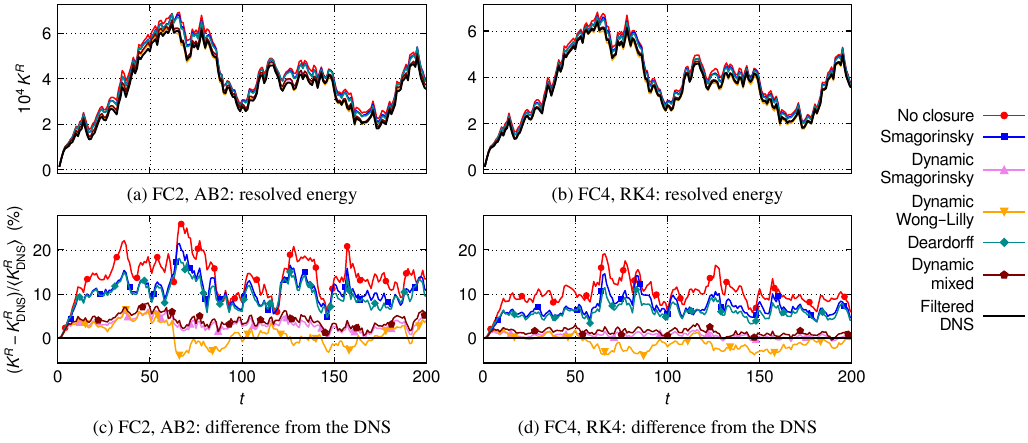}
\caption{Resolved kinetic energy (averages over one time unit) and its difference from that of the
filtered DNS, in per cent of the time mean of the latter.}
\label{fig:les-energy}
\end{figure}

\begin{figure}[t]
\centering
\includegraphics[width=\textwidth]{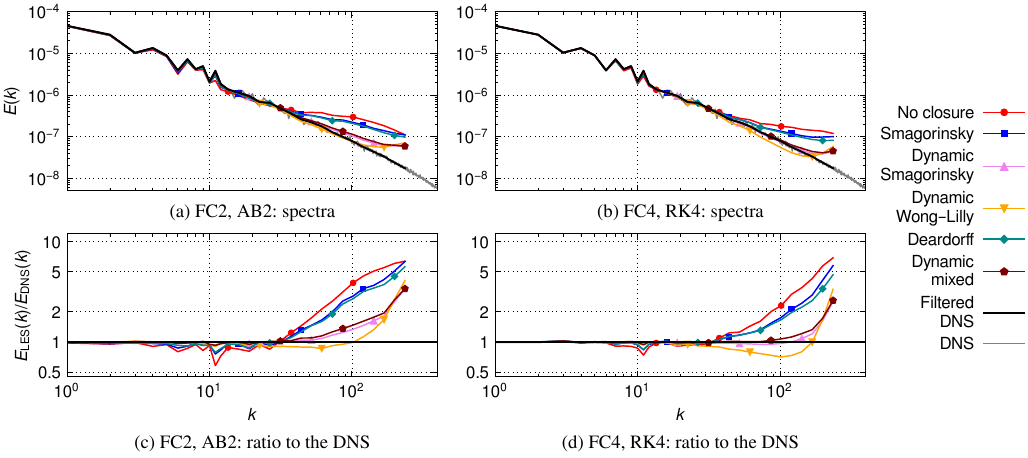}
\caption{Energy spectra averaged over $100\le t\le200$ and their ratio to that of the DNS
(for $k>12$ averaged over logarithmic bands).}
\label{fig:les-spectra}
\end{figure}

All runs reproduce the slow variations of the energy, which are imposed by the forcing of the largest
scales (Figure~\ref{fig:les-energy}). Without a closure, the energy is too high throughout, on average
by $\val{les512_fd4rk4_none.kepct}\,\%$ (FC4) and $\val{les512_fd2ab2_none.kepct}\,\%$ (FC2), because energy that should leave through the cut-off
accumulates in the smallest resolved scales until
the molecular viscosity can remove it. The Smagorinsky and Deardorff models reduce the excess by a
fifth to two fifths. With the dynamic Smagorinsky and dynamic mixed models, the mean energy is within about one per cent of that of
the filtered DNS with FC4 and three to four per cent above it with FC2. For these two models, the unit-interval averages differ from those of the filtered DNS by $\val{les512_fd4rk4_dsmag.keblock}\,\%$ and $\val{les512_fd4rk4_dgrad.keblock}\,\%$ of its mean (root mean square over the whole run, FC4). The dynamic Wong--Lilly model is the only
closure that removes too much energy. With FC4, its resolved energy is below the reference on average, and from $t\approx53$ on almost without interruption.

\label{sec:les-spectra}The spectra show where the excess energy is located (Figure~\ref{fig:les-spectra}). Up to
$k\approx20$, the runs with dynamic closures stay within some $10\,\%$ of the DNS. Without a closure,
the energy of individual low wavenumbers falls to \val{les512_fd2ab2_none.spec.rlowmin} (FC2) and
\val{les512_fd4rk4_none.spec.rlowmin} (FC4) of that of the DNS, and with the fixed constants to between \val{les512_fd2ab2_smag.spec.rlowmin} and \val{les512_fd2ab2_tke.spec.rlowmin} (FC2) and to \val{les512_fd4rk4_smag.spec.rlowmin} (FC4). Thus, the error of the small scales also affects the large ones. Beyond $k\approx30$, the spectra of the runs without a closure and with fixed constants
leave the $k^{-3/2}$ range and flatten. At half the cut-off wavenumber ($k=128$), the FC4 spectrum is
too high by factors of \val{les512_fd4rk4_none.spec.rhalf} (no closure),
\val{les512_fd4rk4_smag.spec.rhalf} (Smagorinsky) and \val{les512_fd4rk4_tke.spec.rhalf} (Deardorff),
and at the last resolved wavenumber by \val{les512_fd4rk4_none.spec.rkc},
\val{les512_fd4rk4_smag.spec.rkc} and \val{les512_fd4rk4_tke.spec.rkc}. Since the convective scheme
conserves energy, the nonlinear term cannot remove the energy that the closure does not remove. With
the dynamic Smagorinsky model and FC4, the spectrum stays within $25\,\%$ of that of the DNS up to
$k=\val{les512_fd4rk4_dsmag.spec.k25}$, nearly two thirds of the resolved range, and exceeds it by a
factor of \val{les512_fd4rk4_dsmag.spec.rkc} at the cut-off. Its spectral error is $e_E=\val{les512_fd4rk4_dsmag.speclow}$ over the lower half of the wavenumbers and \val{les512_fd4rk4_dsmag.spechigh} over the upper half. With FC2, the spectrum stays within $25\,\%$ only up to $k=\val{les512_fd2ab2_dsmag.spec.k25}$. The dynamic mixed model gives
nearly the same spectrum. The spectrum of the dynamic Wong--Lilly model falls below that of the DNS at intermediate wavenumbers, to \val{les512_fd4rk4_dwl.spec.rmin} of the DNS value at
$k\approx\val{les512_fd4rk4_dwl.spec.kmin}$ with FC4, and rises above it only over the last third of the
resolved wavenumbers. This shape is characteristic of an eddy viscosity that is uniform in space (Section~\ref{sec:wl-shock}). A
pile-up of energy near the cut-off remains in all runs. It corresponds to the oscillations behind the
shocks and is the reason why the pointwise error of the best runs is still about $20\,\%$.

\subsection{Energy budget and gradient statistics}
\label{sec:les-budget}

In the DNS, $\val{dnsflux.512.fluxfrac}\,\%$ of the energy injected into the resolved scales crosses the
cut-off of the baseline grid and $\val{dnsflux.512.dissfrac}\,\%$ is dissipated by viscosity in the
resolved range (Table~\ref{tab:dns-cutoff}). The dynamic models come close to this division, whereas
the Smagorinsky model with $\Cs=0.16$ and the Deardorff model supply a third to a half of what is
required with FC4 and less with FC2 (Table~\ref{tab:les-baseline}). In each run, the sum of the SGS and viscous fractions is $0.97$ to $0.99$ (\val{les512_fd4rk4_dsmag.budget} for the dynamic Smagorinsky model with FC4). It differs from one because the injection realised in the window and the change of the energy over the
window each differ from their expectation by a few per cent. The gradient model without an
eddy-viscosity part, run with FC4 only, dissipates $\val{les512_fd4rk4_grad.sgsfrac}\,\%$ of the injection,
and its error, $e_u=\val{les512_fd4rk4_grad.err}$, is hardly smaller than that of the run without a
closure.

The energy that the closure does not dissipate must be dissipated by the molecular viscosity, which requires
larger resolved gradients. The variance of the resolved gradient, relative to that of the filtered
DNS, is \val{les512_fd4rk4_none.gradvar} without a closure, \val{les512_fd4rk4_smag.gradvar} with the
Smagorinsky model, \val{les512_fd4rk4_tke.gradvar} with the Deardorff model and
\val{les512_fd4rk4_dwl.gradvar} to \val{les512_fd4rk4_dgrad.gradvar} with the dynamic models (FC4).
The total variation of the velocity exceeds that of the filtered DNS by factors of
\val{les512_fd4rk4_none.tv}, \val{les512_fd4rk4_smag.tv}, \val{les512_fd4rk4_tke.tv} and
\val{les512_fd4rk4_dwl.tv} to \val{les512_fd4rk4_dgrad.tv} in the same order. Thus, an under-dissipative
closure on a non-dissipative scheme does not produce sharper shocks but grid-scale oscillations, whose
gradients supply the missing dissipation. The oscillations add gradients of both
signs, so that the skewness of the resolved gradient is too small in magnitude in every run
(Table~\ref{tab:les-baseline}). The dynamic Wong--Lilly model, which damps the weak fluctuations most
strongly, comes closest in skewness, but its flatness is \val{les512_fd4rk4_dwl.flat}, against \val{les.ref.flat} in the filtered DNS.

\subsection{The dynamic coefficients}
\label{sec:les-coefficients}

\begin{figure}[t]
\centering
\includegraphics[width=\textwidth]{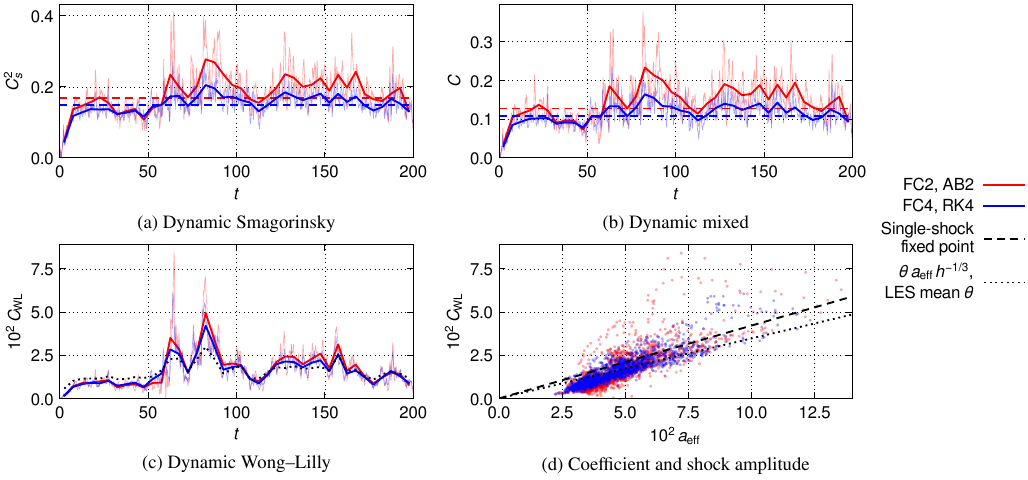}
\caption{Dynamic coefficients in the baseline LES: (a--c)~averages over $0.1$ (thin lines) and five time units (thick lines), in (a,b) with the single-shock fixed points of
Section~\ref{sec:dyn-shock} (dashed) and in (c) with $\theta\,a_{\rm eff}h^{-1/3}$ for the effective
amplitude \eqref{eq:aeff} of the FC4 run and its mean $\theta=\val{les512_fd4rk4_dwl.theta}$ (dotted);
(d)~$\Cwl$ against $a_{\rm eff}$ in all fields with $t\ge5$, with the same relation for the fixed point
$\theta^*=\val{shock.fd4_trap.theta}$ (dashed) and for the mean $\theta$ (dotted).}
\label{fig:les-coefficients}
\end{figure}

Figure~\ref{fig:les-coefficients} shows the histories of the three dynamic coefficients
(Table~\ref{tab:les-baseline}), whose behaviour is explained in Section~\ref{sec:shock}. After a transient of about ten time units, the Smagorinsky coefficient varies slowly. Its mean over the statistics window is $\Cs=\val{les512_fd4rk4_dsmag.cs}$
with FC4 and \val{les512_fd2ab2_dsmag.cs} with FC2, i.e.\ an eddy viscosity \val{les512_fd4rk4_dsmag.nutfac} and \val{les512_fd2ab2_dsmag.nutfac} times that of $\Cs=0.16$. A priori, the dynamic procedure returns $\Cs=\val{ap.box_fd4.512.csdyn}$ and \val{ap.box_fd2.512.csdyn} ($\Cs^2=\val{ap.box_fd4.512.cs2dyn}$ and \val{ap.box_fd2.512.cs2dyn}). After the first time unit, the coefficient is never negative, so that the clipping is not active. With FC2, $\Cs^2$ is \val{les.dsmag.orderratio} times that with FC4, although the flow, the grid, the filter
width and the test filter are the same. The mixed model returns a smaller coefficient and
the same solution. The coefficient of its Smagorinsky part is lower than that of the dynamic
Smagorinsky model by \val{les.mixdiff.fd4} (FC4) and \val{les.mixdiff.fd2} (FC2), close to the
$1/24=0.042$ of \eqref{eq:mixed-identity}. Its history is a shifted copy of that of the Smagorinsky
coefficient, and the solutions of the two models are correspondingly close in every measure. In
the compressions, the gradient term is thus compensated by the dynamic procedure. In the expansions, where
it acts as a negative eddy viscosity with $\Cs^2=-1/24$, the sum of the two parts corresponds to
$\Cs^2\approx\val{les.mixexp.fd4}$. The mixed model as used here therefore does not return energy to
the resolved scales. Where the flow expands, it is about half as dissipative as the dynamic
Smagorinsky model. The Wong--Lilly coefficient has a standard deviation in time of $\val{les512_fd4rk4_dwl.coefcv}\,\%$ of its mean, against $\val{les512_fd4rk4_dsmag.coefcv}\,\%$ for
the Smagorinsky coefficient, and varies between $\val{les512_fd4rk4_dwl.coefpmin}\times10^{-2}$ and $\val{les512_fd4rk4_dwl.coefpmax}\times10^{-2}$ within the statistics window. The variations follow the effective amplitude $a_{\rm eff}=\sum_ja_j^3/\sum_ja_j^2$ of the shocks present, which is derived as \eqref{eq:aeff} in Section~\ref{sec:wl-shock} and evaluated here from the velocity jumps over two cells of the LES field. Its correlation with $\Cwl(t)$ is \val{les512_fd4rk4_dwl.corramp} with FC4 and \val{les512_fd2ab2_dwl.corramp}
with FC2, against \val{les512_fd4rk4_dsmag.corramp} for the Smagorinsky coefficient. The instantaneous
ratio $\theta=\Cwl h^{1/3}/a_{\rm eff}$ is
$\val{les512_fd4rk4_dwl.thetaeff}\pm\val{les512_fd4rk4_dwl.thetaeffstd}$ (\val{les512_fd4rk4_dwl.theta}
from the mean values, as in the tables), against
$\theta^*=\val{shock.fd4_trap.theta}$ for one shock (Section~\ref{sec:wl-shock}). The highest values
of the coefficient, near $t=64$ and $t=82$, coincide with the maxima of the effective amplitude, and
the deficit of resolved energy of this model follows the coefficient (the correlation of the energy ratio with it over unit intervals is $\val{les512_fd4rk4_dwl.corrke}$).

\section{Sensitivity studies}
\label{sec:sensitivity}

The choices of the baseline comparison are varied one at a time (Table~\ref{tab:campaign}), on
$N=512$ points unless stated otherwise.

\subsection{Time integration and order of accuracy}
\label{sec:time-results}

With RK4 in place of AB2, the FC2 velocity fields change over the statistics window by at most
$\val{sens.ab2rk4.diffmax}$ of their root-mean-square value, and no entry of
Table~\ref{tab:les-baseline} changes in the digits given. At a Courant number of $10^{-3}$, the
time-integration error is therefore negligible, and all further runs use RK4.

\begin{table}[t]
\centering
\caption{Effect of the discretisation on LES with $N=512$ (RK4): FC schemes with the wide and the
compact stencil of the SGS term, and the Fourier method (dynamic models with the cut-off test filter).
Without a closure the stencil of the SGS term plays no role; a dash marks a combination that was not
simulated.}
\label{tab:numerics}
\footnotesize\setlength{\tabcolsep}{4.5pt}
\begin{tabular}{@{}lcccccc@{\hspace{1.5em}}cccccc@{}}
\toprule
 & \multicolumn{6}{c}{\emph{Pointwise error $e_u$}} & \multicolumn{6}{c}{\emph{Spectral error $e_E$}} \\
\cmidrule(lr){2-7}\cmidrule(l){8-13}
 & \multicolumn{2}{c}{FC2} & \multicolumn{2}{c}{FC4} & FC6 & Fourier & \multicolumn{2}{c}{FC2} & \multicolumn{2}{c}{FC4} & FC6 & Fourier \\
Closure & wide & compact & wide & compact & wide & & wide & compact & wide & compact & wide & \\
\midrule
No closure & 0.583 &  & 0.447 &  & 0.397 & 0.519 & 0.613 &  & 0.540 &  & 0.509 & 0.421 \\
Smagorinsky & 0.485 & 0.364 & 0.352 & 0.267 & 0.295 & 0.214 & 0.541 & 0.335 & 0.440 & 0.263 & 0.401 & 0.223 \\
Dynamic Smagorinsky & 0.295 & 0.226 & 0.195 & 0.151 & 0.159 & 0.079 & 0.285 & 0.111 & 0.182 & 0.130 & 0.144 & 0.123 \\
Dynamic Wong--Lilly & 0.287 & 0.209 & 0.211 & 0.162 & 0.187 & 0.112 & 0.301 & 0.133 & 0.239 & 0.165 & 0.226 & 0.170 \\
Deardorff & 0.462 & 0.356 & 0.333 & 0.255 & 0.278 & -- & 0.504 & 0.303 & 0.388 & 0.212 & 0.340 & -- \\
Dynamic mixed & 0.309 & 0.241 & 0.210 & 0.166 & 0.169 & -- & 0.299 & 0.086 & 0.194 & 0.086 & 0.150 & -- \\
\midrule
 & \multicolumn{6}{c}{\emph{Resolved energy $K^R/K^R_{\rm DNS}$}} \\
\cmidrule(lr){2-7}
No closure & 1.134 &  & 1.098 &  & 1.080 & 1.127 \\
Smagorinsky & 1.104 & 1.064 & 1.068 & 1.038 & 1.050 & 1.024 \\
Dynamic Smagorinsky & 1.027 & 0.996 & 1.004 & 0.988 & 0.996 & 0.984 \\
Dynamic Wong--Lilly & 1.004 & 0.976 & 0.985 & 0.969 & 0.980 & 0.979 \\
Deardorff & 1.094 & 1.062 & 1.059 & 1.034 & 1.038 & -- \\
Dynamic mixed & 1.035 & 1.005 & 1.011 & 0.995 & 1.001 & -- \\
\bottomrule
\end{tabular}

\end{table}

\begin{figure}[t]
\centering
\includegraphics[width=\textwidth]{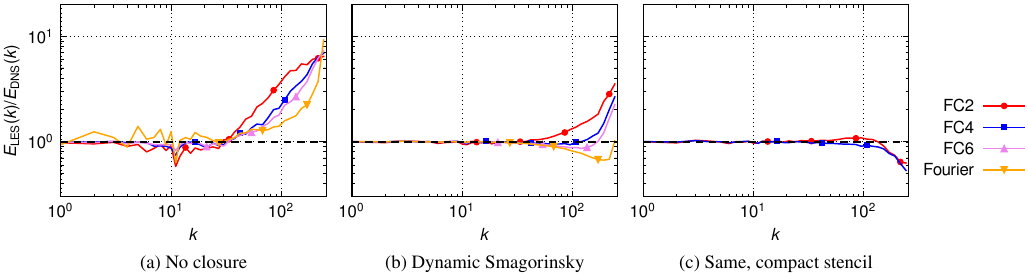}
\caption{Ratio of the LES spectrum to that of the DNS for the spatial discretisations ($N=512$, averages over
logarithmic wavenumber bands); (b) uses the wide stencil of the SGS term and (c) the compact one, which
exists for FC2 and FC4 only.}
\label{fig:les-schemes}
\end{figure}

\label{sec:order-results}Every increase of the order of the finite-difference scheme reduces the pointwise error of every
simulation
(Table~\ref{tab:numerics}, Figure~\ref{fig:les-schemes}). For the three dynamic models, the pointwise
error falls by $\val{sens.order24.min}$ to $\val{sens.order24.max}\,\%$ from FC2 to FC4 and by a
further $\val{sens.order46.min}$ to $\val{sens.order46.max}\,\%$ with FC6 (without a closure,
$\val{sens.order24.none}\,\%$ and $\val{sens.order46.none}\,\%$). The gain is at the small scales, since with the dynamic Smagorinsky model the wavenumber up to which the spectrum stays within $25\,\%$ of the
reference moves from $k=\val{les512_fd2rk4_dsmag.spec.k25hi}$ to
$\val{les512_fd4rk4_dsmag.spec.k25hi}$ and $\val{les512_fd6rk4_dsmag.spec.k25hi}$. A higher order reduces the dispersion error of central differences, which leaves a train of short waves behind every shock (Section~\ref{sec:wave-train}). The dynamic coefficient also decreases with the order, as do the fixed points of Section~\ref{sec:dyn-shock}.

By the pointwise error, the Fourier method is the most accurate discretisation with a dynamic
closure. Its error is $\val{sens.spec6.dsmag}$ (dynamic Smagorinsky) and $\val{sens.spec6.dwl}$
(Wong--Lilly) of that of FC6. With the dynamic Smagorinsky model, the skewness and flatness of the
resolved gradient,
$\val{les512_specrk4_dsmag.skew}$ and $\val{les512_specrk4_dsmag.flat}$, are close to those of the
filtered DNS, $\val{les.ref.skew}$ and $\val{les.ref.flat}$. With the Wong--Lilly model, they are
$\val{les512_specrk4_dwl.skew}$ and $\val{les512_specrk4_dwl.flat}$. However, without a closure the
pointwise error and the excess of energy of the Fourier method are larger than those of FC4 and FC6, although its spectrum is
closer to the reference over most of the resolved range. The difference lies at the two ends of the
spectrum. At the last wavenumber, the spectrum exceeds the reference by a factor of
$\val{les512_specrk4_none.spec.rkc}$, against $\val{les512_fd4rk4_none.spec.rkc}$ for FC4. This excess is the beginning of the equipartition of energy that \citet{Majda2002} found for the truncated inviscid system. Moreover, the largest
scales no longer follow the DNS. The wavenumbers $k\le7$ hold an excess of
$\val{les512_specrk4_none.spec.xlow}\,\%$ of the energy of the reference, against a deficit of
$\val{les512_fd4rk4_none.spec.xlowabs}\,\%$ with FC4, which accounts for the larger total. An accurate
convective scheme is an advantage only together with a closure that removes the energy at the
cut-off.

\subsection{Discretisation of the SGS term}
\label{sec:stencil-results}

Although the compact stencil does not change the closure, its coefficient procedure or the convective scheme, it lowers the pointwise error of the dynamic models by $\val{sens.stag.min}$ to
$\val{sens.stag.max}\,\%$ (Table~\ref{tab:numerics}), independently of the order. For the dynamic
Smagorinsky model, FC4 multiplies the error by $\val{sens.dsmag.f24}$, the compact stencil by
$\val{sens.dsmag.fstag}$ and the two together by $\val{sens.dsmag.fboth}$. The combined gain is as large as the step
from the Smagorinsky model with $\Cs=0.16$ to the dynamic model. With the wide stencil, the spectrum
exceeds the reference by a factor of $\val{les512_fd4rk4_dsmag.spec.rkc}$ at the cut-off. With the
compact stencil, the pile-up is absent and the spectrum falls to
$\val{les512_fd4rk4_dsmag_stag.spec.rkc}$ of the reference there (Figure~\ref{fig:les-schemes}c). The SGS dissipation rises from $\val{les512_fd4rk4_dsmag.sgsfrac}$ to
$\val{les512_fd4rk4_dsmag_stag.sgsfrac}\,\%$ of the injection, above the flux of
$\val{dnsflux.512.fluxfrac}\,\%$ in the DNS, and the variance of the resolved gradient falls from
$\val{les512_fd4rk4_dsmag.gradvar}$ to $\val{les512_fd4rk4_dsmag_stag.gradvar}$ times that of the
filtered DNS. The wide stencil does not act on the shortest waves of the grid
(Section~\ref{sec:wave-train}).

The dynamic Smagorinsky coefficient is lower with the compact stencil, by about the same amount as in
the single-shock problem (Section~\ref{sec:dyn-shock}), and its standard deviation in time falls
from $\val{les512_fd4rk4_dsmag.coefcv}$ to $\val{les512_fd4rk4_dsmag_stag.coefcv}\,\%$ of the mean. For
the Wong--Lilly model, the correlation between the coefficient and the effective shock amplitude
\eqref{eq:aeff} rises from $\val{les512_fd4rk4_dwl.corramp}$ to
$\val{les512_fd4rk4_dwl_stag.corramp}$. A viscosity that is uniform in space and set by the strongest shocks smears the weaker ones. The skewness and flatness of the resolved gradient become $\val{les512_fd4rk4_dwl_stag.skew}$ and $\val{les512_fd4rk4_dwl_stag.flat}$, against $\val{les.ref.skew}$ and $\val{les.ref.flat}$ in the filtered DNS, and the resolved energy is $\val{les512_fd4rk4_dwl_stag.kedef}\,\%$
too low. With the compact stencil, the closures with fixed constants improve as well (with $\Cs=0.16$, the SGS dissipation doubles, from $\val{les512_fd4rk4_smag.sgsfrac}$ to $\val{les512_fd4rk4_smag_stag.sgsfrac}\,\%$ of the injection), but they remain less accurate than the dynamic closures.

\subsection{Test filter}
\label{sec:testfilter}

\begin{table}[t]
\centering
\caption{Effect of the test filter of the dynamic procedures ($N=512$, wide stencil for the
FC runs). The coefficient is $\Cs^2$, $\Cwl$ or $C$ of the mixed model.}
\label{tab:testfilter}
\footnotesize
\begin{tabular}{lllcccc}
\toprule
Closure & Scheme & Test filter & $e_u$ & $e_E$ & $\varepsilon_{\rm sgs}/\varepsilon_{\rm in}^R$ & Coefficient \\
\midrule
Dynamic Smagorinsky & FC4 & trapezoidal, $\alpha=2$ & 0.195 & 0.182 & $62\,\%$ & 0.159 \\
 & FC4 & Simpson, $\alpha=2$ & 0.243 & 0.294 & $49\,\%$ & 0.086 \\
 & FC4 & trapezoidal, $\alpha=\sqrt6$ & 0.230 & 0.268 & $52\,\%$ & 0.100 \\
 & Fourier & trapezoidal, $\alpha=2$ & 0.085 & 0.186 & $76\,\%$ & 0.135 \\
 & Fourier & cut-off, $\alpha=2$ & 0.079 & 0.123 & $72\,\%$ & 0.100 \\
\addlinespace
Dynamic Wong--Lilly & FC4 & trapezoidal, $\alpha=2$ & 0.211 & 0.239 & $63\,\%$ & $1.59\times10^{-2}$ \\
 & FC4 & Simpson, $\alpha=2$ & 0.233 & 0.292 & $52\,\%$ & $1.03\times10^{-2}$ \\
 & FC4 & trapezoidal, $\alpha=\sqrt6$ & 0.228 & 0.285 & $53\,\%$ & $1.09\times10^{-2}$ \\
 & Fourier & cut-off, $\alpha=2$ & 0.112 & 0.170 & $71\,\%$ & $0.94\times10^{-2}$ \\
\addlinespace
Dynamic mixed & FC4 & trapezoidal, $\alpha=2$ & 0.210 & 0.194 & $60\,\%$ & 0.120 \\
 & FC4 & Simpson, $\alpha=2$ & 0.295 & 0.321 & $43\,\%$ & 0.048 \\
 & FC4 & trapezoidal, $\alpha=\sqrt6$ & 0.269 & 0.292 & $48\,\%$ & 0.061 \\
\bottomrule
\end{tabular}

\end{table}

The two consistent alternatives to the baseline test filter, the Simpson filter with $\alpha=2$ and the
trapezoidal filter with $\alpha=\sqrt6$, return $\val{sens.filter.dsmag_simp.coef}$ and
$\val{sens.filter.dsmag_trap6.coef}$ of the baseline Smagorinsky coefficient
(Table~\ref{tab:testfilter}), close to the $\val{shock.fd4_simp.cs2rel}$ and
$\val{shock.fd4_trap6.cs2rel}$ of the fixed points of Section~\ref{sec:dyn-shock}. With the wide stencil, which removes too little energy at the
cut-off, a smaller coefficient leads to a larger error. The pointwise error of the three
dynamic models increases by $\val{sens.filtererr.min}$ to $\val{sens.filtererr.max}\,\%$, and the SGS dissipation falls to about one half of the injection. The mixed model is affected most, since the constant
amount $c_g/2$ by which its coefficient is lower is then relatively larger (its coefficient
drops to $\val{sens.filter.dgrad_simp.coef}$ of the baseline with the Simpson filter).
Consistency of the nominal filter width is thus no advantage here. The customary inconsistent
choice performs best because it gives the largest eddy viscosity.

In the Fourier solver, the trapezoidal filter also gives a larger coefficient than the cut-off
test filter, but there it is the worse choice. The pointwise and spectral errors rise, and the resolved
energy falls from $\val{les512_specrk4_dsmag.keratio}$ to $\val{les512_specrk4_dsmag_trap.keratio}$ of
the reference. The Fourier discretisation of the SGS term acts fully on the highest wavenumbers, like
the compact stencil, and needs less eddy viscosity.

\subsection{Form of the convective term}
\label{sec:form-results}

\begin{figure}[t]
\centering
\includegraphics[width=\textwidth]{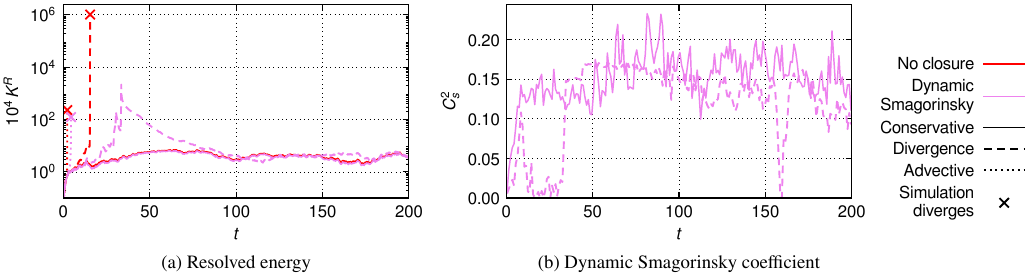}
\caption{Effect of the form of the convective term (fourth-order stencils, $N=512$); the coefficient in
(b) is averaged over intervals of unit length.}
\label{fig:les-forms}
\end{figure}

With the FC4 stencils in divergence or advective form (Figure~\ref{fig:les-forms}), the simulations
without a closure blow up, at $t=\val{les512_fd4rk4_none_adv.tdiv}$ (advective) and
$t=\val{les512_fd4rk4_none_div.tdiv}$ (divergence). The dynamic Smagorinsky model does not stabilise
the advective form, which blows up at $t=\val{les512_fd4rk4_dsmag_adv.tdiv}$. With the divergence
form, the simulation with the dynamic model runs to the end, but its solution is of no use. The energy
departs from that of the conservative simulation at
$t\approx\val{sens.div.dsmag.tclip}$, reaches $\val{sens.div.dsmag.kemax}$ times the mean energy of the reference at $t=\val{sens.div.dsmag.tkemax}$ and takes some fifty time units to return to it. The velocities reach $\val{sens.div.dsmag.umax}$, against $\urms=\val{dns_fd4.urms}$ in the DNS. A second, milder episode falls within the statistics window, over which
$e_u=\val{les512_fd4rk4_dsmag_div.err}$.

A convective term that does not conserve energy
produces steep positive jumps of the velocity at the smallest resolved scales, which an entropy solution does not contain. In the Germano identity, $\mathcal L$, a filtered variance, is never negative, whereas $M$ changes sign with the velocity gradient, so that
every expansion contributes negatively to the numerator $\avg{\mathcal LM}$ of \eqref{eq:dyn}. In the
conservative simulation, these contributions amount to $\val{sens.cons.dsmag.lmneg}\,\%$ of the
positive ones over the statistics window and to $\val{sens.cons.dsmag.lmnegearly}\,\%$ for
$5\le t\le12$. With the divergence form, they amount to $\val{sens.div.dsmag.lmnegearly}\,\%$ in the
latter interval, in which the coefficient is $\val{sens.div.dsmag.coefearly}$ instead of
$\val{sens.cons.dsmag.coefearly}$, and outweigh the positive ones for most of the time between
$t\approx\val{sens.div.dsmag.tclip}$ and $33$. The coefficient is then clipped at zero and the closure
switched off while the instability grows. In the dynamic procedure, the numerical artefact has the effect of backscatter. A closure, in particular a dynamic one, cannot be expected to stabilise a scheme that
does not conserve energy.

\subsection{Model constants}
\label{sec:constants}

\begin{figure}[t]
\centering
\includegraphics[width=\textwidth]{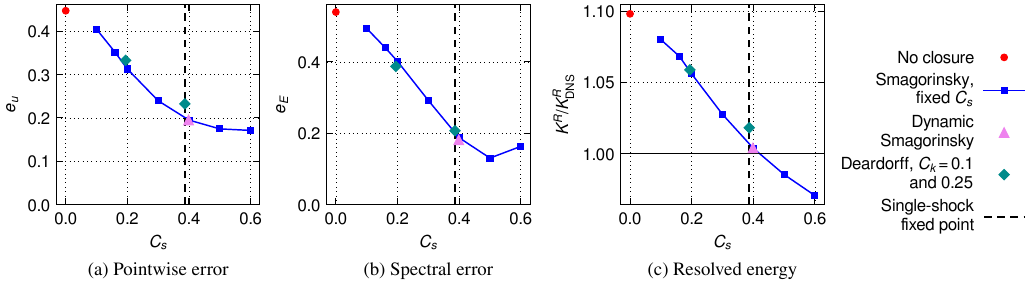}
\caption{Effect of the model constant ($N=512$, FC4, wide stencil). The dynamic Smagorinsky model is
plotted at the square root of its mean coefficient and the Deardorff model at the constant
\eqref{eq:tke-equilibrium} of local equilibrium.}
\label{fig:les-cs-sweep}
\end{figure}

The results of the Smagorinsky model depend strongly and smoothly on the constant
(Figure~\ref{fig:les-cs-sweep}). From $\Cs=0.1$ to $0.5$, the pointwise error falls from
$\val{les512_fd4rk4_smag_cs010.err}$ to $\val{les512_fd4rk4_smag_cs050.err}$ and the spectral error
from $\val{les512_fd4rk4_smag_cs010.spec}$ to $\val{les512_fd4rk4_smag_cs050.spec}$. The excess of
resolved energy, $\val{les512_fd4rk4_smag_cs010.kepct}\,\%$ at $\Cs=0.1$, vanishes near $\Cs=0.4$.
The dynamic model is equivalent to the static model with a constant
equal to the square root of its mean coefficient, $\Cs=\val{les512_fd4rk4_dsmag.cs}$. With $\Cs=0.4$, the static model
gives $e_u=\val{les512_fd4rk4_smag_cs040.err}$ and $e_E=\val{les512_fd4rk4_smag_cs040.spec}$, against
$\val{les512_fd4rk4_dsmag.err}$ and $\val{les512_fd4rk4_dsmag.spec}$ for the dynamic model, with the same resolved energy and SGS dissipation. These measures therefore depend only on the mean value of the dynamic coefficient.

This value is not an optimum, since the pointwise error keeps falling beyond it, to
$\val{les512_fd4rk4_smag_cs060.err}$ at $\Cs=0.6$, and the spectral error is smallest at $\Cs=0.5$.
There, a coefficient $\val{sens.cs.050.coefratio}$ times that of the dynamic model gives a pointwise
error $\val{sens.cs.050.gainerr}\,\%$ and a spectral error $\val{sens.cs.050.gainspec}\,\%$ below those of that model. Only the resolved energy is best at $\Cs=0.4$, and at $0.6$ it is
$\val{les512_fd4rk4_smag_cs060.kedef}\,\%$ too low. The value that the procedure returns is close to the fixed point of Section~\ref{sec:dyn-shock}. It follows from the shape of a shock on the grid, without any optimisation. In the energy budget, the SGS dissipation of the static model
rises
from $\val{sens.cs.fluxmatchlosgs}\,\%$ of the injection at $\Cs=\val{sens.cs.fluxmatchlo}$ to
$\val{sens.cs.fluxmatchhisgs}\,\%$ at $\Cs=\val{sens.cs.fluxmatchhi}$. It equals the share that crosses
the cut-off in the DNS for $\Cs\approx\val{sens.cs.fluxmatch}$, close to the flux-matched constant
$\val{apstep.fd4_trap.dns.csflux}$ found a priori, whereas the dynamic model supplies
$\val{les512_fd4rk4_dsmag.sgsfrac}\,\%$.

The Deardorff model depends on its constant in the same way. With its standard constants, its
errors, SGS dissipation and resolved energy are those of the Smagorinsky model with
$\Cs=\val{sens.tke.cseq.central.min}$ to $\val{sens.tke.cseq.central.max}$, around the $0.19$ of
\eqref{eq:tke-equilibrium}. Part of this dissipation is due to the limiter of $k_s$, without which the
equivalent constant is $\val{sens.tke.cseq.upwind.min}$ to $\val{sens.tke.cseq.upwind.max}$
(Appendix~\ref{app:deardorff}). With $C_k=0.25$ ($\Cs=0.39$), the pointwise error falls from
$\val{les512_fd4rk4_tke.err}$ to $\val{les512_fd4rk4_tke_ck025.err}$, still above the
$\val{les512_fd4rk4_smag_cs040.err}$ of the Smagorinsky model with $\Cs=0.4$. With $C_k=0.25$ and the compact
stencil, it falls to $\val{les512_fd4rk4_tke_stag_ck025.err}$, close to the dynamic models with that stencil
($\val{les512_fd4rk4_dsmag_stag.err}$ to $\val{les512_fd4rk4_dgrad_stag.err}$). The transport equation
for $k_s$ gives no advantage in this flow. Thus, the standard constant of the
Smagorinsky model is too small for this problem by a factor of $2.5$ to $3$, or $6$ to $10$ in
terms of the eddy viscosity. For the Deardorff model with its standard constants, which correspond to
$\Cs=0.19$ in local equilibrium, the factor is $2$ to $2.6$, or $4$ to $7$.

\subsection{Resolution and implicit LES}
\label{sec:resolution}

\begin{table}[t]
\centering
\caption{Resolution study with FC4, RK4 and the wide stencil (dynamic Smagorinsky model: also with the
compact stencil), and with the WENO scheme without closure,
relative to the filtered DNS on the same grid; mean coefficients of the dynamic Smagorinsky (DS),
dynamic mixed (DM) and dynamic Wong--Lilly (DWL) models, with the effective shock amplitude
\eqref{eq:aeff} and $\theta=\Cwl h^{1/3}/a_{\rm eff}$ of the DWL runs.}
\label{tab:sweep}
\footnotesize\setlength{\tabcolsep}{4.5pt}
\begin{tabular}{@{}lcccccc@{\hspace{1.5em}}lcccccc@{}}
\toprule
$N$ & 64 & 128 & 256 & 512 & 1024 & 2048 & & 64 & 128 & 256 & 512 & 1024 & 2048 \\
\midrule
\multicolumn{7}{@{}l}{\emph{Pointwise error $e_u$}} & & \multicolumn{6}{l@{}}{\emph{Spectral error $e_E$}} \\
No closure & 2.602 & 1.673 & 0.908 & 0.447 & 0.194 & 0.063 & & 1.273 & 1.059 & 0.811 & 0.540 & 0.344 & 0.212 \\
Smagorinsky & 1.244 & 0.929 & 0.617 & 0.352 & 0.163 & 0.059 & & 0.800 & 0.749 & 0.612 & 0.440 & 0.284 & 0.170 \\
Dynamic Smagorinsky & 0.497 & 0.416 & 0.293 & 0.195 & 0.111 & 0.051 & & 0.364 & 0.373 & 0.280 & 0.182 & 0.089 & 0.054 \\
\quad compact stencil & 0.255 & 0.230 & 0.198 & 0.151 & 0.097 & 0.048 & & 0.161 & 0.123 & 0.122 & 0.130 & 0.120 & 0.082 \\
Dynamic Wong--Lilly & 0.560 & 0.590 & 0.315 & 0.211 & 0.135 & 0.075 & & 0.428 & 0.469 & 0.334 & 0.239 & 0.171 & 0.130 \\
Deardorff & 1.055 & 0.896 & 0.556 & 0.333 & 0.157 & 0.056 & & 0.687 & 0.684 & 0.545 & 0.388 & 0.236 & 0.133 \\
Dynamic mixed & 0.629 & 0.474 & 0.320 & 0.210 & 0.115 & 0.050 & & 0.455 & 0.407 & 0.298 & 0.194 & 0.090 & 0.050 \\
WENO5 (implicit) & 0.297 & 0.263 & 0.234 & 0.199 & 0.158 & 0.114 & & 0.563 & 0.632 & 0.700 & 0.746 & 0.728 & 0.617 \\
\midrule
\multicolumn{7}{@{}l}{\emph{Resolved energy $K^R/K^R_{\rm DNS}$}} & \multicolumn{7}{l@{}}{\emph{Dynamic coefficients}} \\
No closure & 6.147 & 2.635 & 1.444 & 1.098 & 1.023 & 1.004 & $C_s^2$ (DS) & 0.135 & 0.155 & 0.154 & 0.159 & 0.154 & 0.145 \\
Smagorinsky & 2.226 & 1.676 & 1.251 & 1.068 & 1.016 & 1.003 & \quad compact stencil & 0.118 & 0.131 & 0.133 & 0.135 & 0.135 & 0.131 \\
Dynamic Smagorinsky & 1.169 & 1.089 & 1.026 & 1.004 & 0.996 & 0.996 & $C$ (DM) & 0.079 & 0.112 & 0.115 & 0.120 & 0.116 & 0.105 \\
\quad compact stencil & 0.984 & 0.981 & 0.981 & 0.988 & 0.991 & 0.995 & $10^2\,C_{\rm WL}$ (DWL) & 0.73 & 1.02 & 1.31 & 1.59 & 1.77 & 1.83 \\
Dynamic Wong--Lilly & 1.227 & 1.210 & 1.018 & 0.985 & 0.982 & 0.988 & $10^2\,a_{\rm eff}$ (DWL) & 5.68 & 5.59 & 5.03 & 4.58 & 4.11 & 3.58 \\
Deardorff & 1.694 & 1.604 & 1.186 & 1.059 & 1.013 & 1.002 & $\theta$ (DWL) & 0.060 & 0.067 & 0.076 & 0.080 & 0.079 & 0.074 \\
Dynamic mixed & 1.338 & 1.133 & 1.037 & 1.011 & 0.998 & 0.997 \\
WENO5 (implicit) & 0.849 & 0.887 & 0.907 & 0.932 & 0.952 & 0.971 \\
\bottomrule
\end{tabular}

\end{table}

\begin{figure}[t]
\centering
\includegraphics[width=\textwidth]{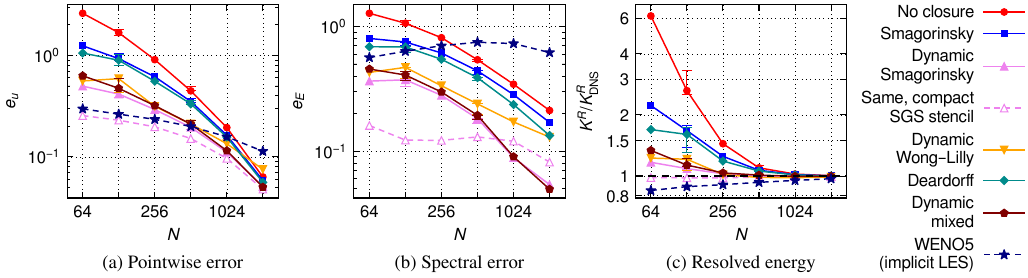}
\caption{Resolution study (FC4, wide stencil; open symbols: compact stencil; WENO scheme without
closure), relative to the filtered DNS on the same grid. The bars at $N=128$ and $512$ span the four realisations of the force
(Section~\ref{sec:seeds}).}
\label{fig:les-sweep}
\end{figure}

\begin{figure}[t]
\centering
\includegraphics[width=\textwidth]{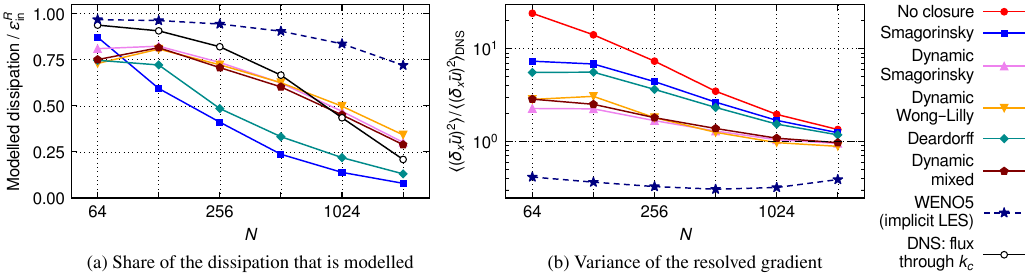}
\caption{Resolution study: (a)~dissipation by the closure, or by the WENO scheme, as a fraction of the
energy injected into the resolved scales, and the flux through the cut-off in the DNS; (b)~variance
of the resolved gradient relative to that of the filtered DNS.}
\label{fig:les-budget}
\end{figure}

The comparison was repeated on $64$ to $2048$ points, with FC4 and the wide stencil for the six
baseline cases, with the compact stencil for the dynamic Smagorinsky model, and with the WENO scheme as
an implicit LES (Table~\ref{tab:sweep},
Figures~\ref{fig:les-sweep} and~\ref{fig:les-budget}). Over this range, the grid spacing decreases from
$\val{les.hthick64}$ to $\val{les.hthick2048}$ times the thickness of the strongest shock, and the
share of the resolved injection that crosses the cut-off in the DNS from
$\val{dnsflux.64.fluxfrac}$ to $\val{dnsflux.2048.fluxfrac}\,\%$.

\paragraph{Dynamic closures.} All measures converge, although not monotonically on the two coarsest
grids. The pointwise error of the dynamic Smagorinsky model decreases as
$N^{-\val{sweep.dsmag.ratecoarse}}$ between $128$ and $512$ points and as
$N^{-\val{sweep.dsmag.ratefine}}$ between $512$ and $2048$. An error of the order of the jump in a fixed number of cells around each shock decreases as $h^{1/2}$, close to the first rate. The rate rises when the grid begins to resolve the shocks. The dynamic mixed
model behaves in the same way. With the compact stencil, the error is smaller on every grid, by
$\val{sweep.stag.gain.max}\,\%$ on $64$ points and by $\val{sweep.stag.gain.min}\,\%$ on $2048$
(rates $N^{-\val{sweep.dsmagstag.ratecoarse}}$ and $N^{-\val{sweep.dsmagstag.ratefine}}$). The resolved energy is then
$\val{sweep.stag.kedef.min}$ to $\val{sweep.stag.kedef.max}\,\%$ too low throughout, and the spectral
error is smaller up to $\val{sweep.stag.specbetter.nmax}$ points. With FC2, the pointwise error
of the dynamic Smagorinsky model is $\val{sweep.fc2.ratio.min}$ to $\val{sweep.fc2.ratio.max}$ times
that with FC4 on every grid. The dynamic Wong--Lilly model
shows no such rise (\val{sweep.dwl.rates}) and is the least accurate of the three on the
fine grids. On $2048$ points, its pointwise error exceeds that of the simulation without a closure. The clipping of the coefficients is active on the two
coarsest grids only. On $64$ points, it is active in $\val{les64_fd4rk4_dsmag.clip}\,\%$ (dynamic Smagorinsky),
$\val{les64_fd4rk4_dwl.clip}\,\%$ (Wong--Lilly) and $\val{les64_fd4rk4_dgrad.clip}\,\%$ (mixed) of the
steps of the statistics window, and on $128$ points in $\val{les128_fd4rk4_dwl.clip}\,\%$ for the
Wong--Lilly model. With the compact stencil, the coefficient is never clipped.

\paragraph{Fixed constants and no closure.} On $64$ points, the simulations with fixed constants or without a closure have a resolved energy of $\val{les64_fd4rk4_tke.keratio}$ to
$\val{les64_fd4rk4_none.keratio}$ times that of the filtered DNS and $e_u>1$. On this grid, the simulation
without a closure has not reached a statistically steady state after $200$ time units, and its
viscous dissipation balances only $\val{les64_fd4rk4_none.viscfrac}\,\%$ of the injection. These
simulations improve as the molecular viscosity dissipates a growing share of the energy. On $2048$ points, where
$\val{dnsflux.2048.dissfrac}\,\%$ of the energy is dissipated at resolved scales in the DNS, the
pointwise errors of the \val{sweep.finest.nfc4word} FC4 simulations lie within a factor of $\val{sweep.finest.errspread}$ of each other, and only the
spectral error separates the closures.

\paragraph{Implicit LES.} On the three coarsest grids, the WENO scheme has a smaller pointwise error
than every closure with the wide stencil, because its upwind-biased reconstruction captures a shock
without the oscillations that a central scheme leaves behind and the wide stencil hardly
damps (Section~\ref{sec:wave-train}). However, its error decreases slowly, as
$N^{-\val{sweep.weno5.ratecoarse}}$ to $N^{-\val{sweep.weno5.ratefine}}$. The dynamic Smagorinsky model
with the wide stencil is as accurate on $\val{sweep.cross.eu}$ points and more accurate beyond. On
$2048$ points, the WENO simulation is the least accurate of Table~\ref{tab:sweep}, with nearly twice the
error of the central scheme without a closure. With the compact stencil, the dynamic Smagorinsky model
is the more accurate on every grid, by $\val{sweep.stag.belowweno.coarse}$ to
$\val{sweep.stag.belowweno.coarsemax}\,\%$ on the three coarsest and
$\val{sweep.stag.belowweno.max}\,\%$ on the finest. The WENO scheme dissipates the smallest resolved scales whether or not they belong to a shock. Its
numerical dissipation amounts to $\val{les64_weno5_none.convfrac}\,\%$ of
the injection on $64$ points and $\val{les2048_weno5_none.convfrac}\,\%$ on $2048$ points, where it is $\val{sweep.2048.weno5.numoverflux}$ times the flux through the cut-off in the DNS. The resolved
energy is $\val{les64_weno5_none.kedef}\,\%$ too low on the coarsest grid and
$\val{les2048_weno5_none.kedef}\,\%$ on the finest. The variance of the resolved gradient is
$\val{les512_weno5_none.gradvar}$ to $\val{les64_weno5_none.gradvar}$ of that of the filtered DNS at
all resolutions, and the spectral error remains between $\val{les64_weno5_none.spec}$ and
$\val{les512_weno5_none.spec}$. At half the cut-off wavenumber, the spectrum on $512$ points has
$\val{les512_weno5_none.spec.rhalf}$ of the DNS energy. The pointwise error, dominated by the shocks, does not show this loss on coarse grids.

\paragraph{Energy budget and coefficients.} For $N\le512$, the dynamic Smagorinsky model supplies
$\val{sweep.64.dsmag.sgsoverflux}$ to $\val{sweep.512.dsmag.sgsoverflux}$ of the flux through the
cut-off in the DNS (Figure~\ref{fig:les-budget}a). The remainder is dissipated by the molecular
viscosity on gradients that are too large (the variance of the resolved gradient is
$\val{les64_fd4rk4_dsmag.gradvar}$ times that of the filtered DNS on $64$ points and
$\val{les512_fd4rk4_dsmag.gradvar}$ times on $512$). On the finer grids, the closure dissipates more than the flux, $\val{sweep.1024.dsmag.sgsoverflux}$ times on $1024$ and
$\val{sweep.2048.dsmag.sgsoverflux}$ times on $2048$ points, where the gradient variance falls below
that of the reference. With the compact stencil, the closure supplies
$\val{sweep.64.dsmagstag.sgsoverflux}$ to
$\val{sweep.512.dsmagstag.sgsoverflux}$ of the flux for $N\le512$, and
$\val{sweep.1024.dsmagstag.sgsoverflux}$ and $\val{sweep.2048.dsmagstag.sgsoverflux}$ times the flux
beyond. The coefficient is set by the shape of a shock on the grid
(Section~\ref{sec:dyn-shock}), whatever the amount of energy to be removed, so that it keeps its value while the dissipation shifts to the molecular viscosity. The Smagorinsky and Deardorff models
with their standard constants supply $\val{sweep.1024.smag.sgsoverflux}$ to
$\val{sweep.128.smag.sgsoverflux}$ and $\val{sweep.512.tke.sgsoverflux}$ to
$\val{sweep.128.tke.sgsoverflux}$ of the flux for $N\ge128$.

The coefficients depend on the resolution as the single-shock analysis predicts
(Table~\ref{tab:sweep}). The Smagorinsky coefficient lies between $\val{sweep.cs2.min}$ and
$\val{sweep.cs2.max}$ for a 32-fold change of the grid spacing, around the fixed point
$\val{shock.fd4_trap.cs2}$ ($\val{sweep.cs2stag.min}$ to $\val{sweep.cs2stag.max}$ with the compact
stencil and $\val{sweep.cs2fc2.min}$ to $\val{sweep.cs2fc2.max}$ with FC2). The coefficient of the mixed model stays below that of the dynamic
Smagorinsky model by $\val{sweep.mixdiff.min}$ to $\val{sweep.mixdiff.max}$, near $c_g/2=0.042$. The Wong--Lilly coefficient
increases by a factor of $\val{sweep.cwl.growth}$. This factor is less than the $32^{1/3}=\val{sweep.cwl.third}$ of
\eqref{eq:cwl-shock}, because the effective amplitude \eqref{eq:aeff} decreases by
$\val{sweep.aeff.drop}\,\%$ as the grid is refined and weaker compressions are counted. The ratio
$\theta=\Cwl h^{1/3}/a_{\rm eff}$, which removes both dependences, still rises from
$\val{sweep.theta.min}$ on $64$ points to $\val{sweep.theta.max}$ on $512$ and decreases slightly
beyond (for a single shock, $\theta^*=\val{shock.fd4_trap.theta}$).

There are thus three regimes. Where the grid spacing is some eighty shock thicknesses or
more ($N\le256$ here), a central scheme needs a closure of the right strength that acts at the cut-off.
With the wide stencil, its pointwise error exceeds that of a shock-capturing scheme, but not with the compact one.
With $\val{les.hthick1024}$ to $\val{les.hthick512}$ shock
thicknesses per grid spacing ($N=1024$ and $512$), a dynamic closure on a central scheme is the most
accurate. Where the grid spacing
approaches ten shock thicknesses, the closure has little effect, the dynamic procedure dissipates more
than the flux, and a dissipative scheme increases the error.

\subsection{Realisation of the forcing and initial condition}
\label{sec:seeds}

\begin{table}[t]
\centering
\caption{Smallest and largest values of the pointwise error and of the energy ratio among the
\val{dnsseeds.nword} realisations of the force (FC4, wide stencil); each LES is compared with the DNS of
its own realisation.}
\label{tab:seeds}
\footnotesize
\begin{tabular}{lcccc}
\toprule
 & \multicolumn{2}{c}{$N=128$} & \multicolumn{2}{c}{$N=512$} \\
\cmidrule(lr){2-3}\cmidrule(lr){4-5}
Closure & $e_u$ & $K^R/K^R_{\rm DNS}$ & $e_u$ & $K^R/K^R_{\rm DNS}$ \\
\midrule
No closure & 1.579--1.816 & 2.534--3.304 & 0.447--0.496 & 1.088--1.129 \\
Smagorinsky & 0.895--1.045 & 1.384--1.784 & 0.347--0.374 & 1.063--1.079 \\
Dynamic Smagorinsky & 0.385--0.455 & 1.078--1.127 & 0.188--0.210 & 1.004--1.006 \\
Dynamic Wong--Lilly & 0.427--0.590 & 1.064--1.210 & 0.203--0.230 & 0.984--0.989 \\
Deardorff & 0.788--1.019 & 1.301--1.728 & 0.332--0.358 & 1.051--1.066 \\
Dynamic mixed & 0.446--0.590 & 1.112--1.226 & 0.204--0.228 & 1.011--1.015 \\
\bottomrule
\end{tabular}

\end{table}

The reference DNS was repeated with three other realisations of the force, and the
six FC4 simulations on $512$ and on $128$ points were repeated with each of them (Table~\ref{tab:seeds}).
The flow differs between
realisations (the window mean of the DNS energy has a standard deviation of
$\val{dnsseeds.kecv}\,\%$). However, the measures of the LES, each taken with respect to the DNS of the
same realisation, vary much less. On $512$ points, the coefficient of the dynamic Smagorinsky model
lies between $\val{seeds.512.dsmag.coefmin}$ and $\val{seeds.512.dsmag.coefmax}$, and for each of the
three dynamic models the energy ratios of the four realisations agree to within
$\val{seeds.512.dynkespread}$ percentage points. On this grid, the resolved energy of the dynamic Smagorinsky and dynamic mixed models is too high in every realisation and that of the dynamic Wong--Lilly model is too low. Biases
of one per cent are therefore properties of the closures, although they are a tenth of the differences of the energy between the realisations. The ranking of the closures
also changes little between the realisations. In every realisation and at both resolutions, the largest
error among the dynamic models is below the smallest error among the other runs, and the dynamic
Smagorinsky model has the smallest error of all. In every case, the error of the Deardorff model is slightly smaller than that of the
Smagorinsky model with $\Cs=0.16$, mostly owing to the limiter of $k_s$
(Appendix~\ref{app:deardorff}). Only the ranking of the dynamic Wong--Lilly and dynamic mixed models
changes with the realisation.

\begin{figure}[t]
\centering
\includegraphics[width=4.2in]{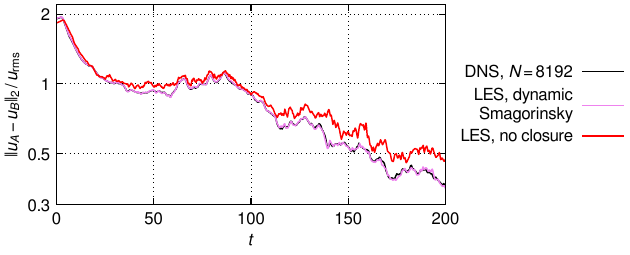}
\caption{Distance between two solutions driven by the same realisation of the force from different
initial conditions ($u=0$ and a smooth random field with a root-mean-square value of $0.05$), normalised by
the root-mean-square velocity of the developed flow; LES on $512$ points.}
\label{fig:sync}
\end{figure}

\paragraph{Initial condition.} The pointwise comparison presupposes that the solution is determined by
the force. To measure how quickly the influence of the initial condition decays, the reference DNS and two LES on
$512$ points were repeated with the same force from a smooth random field with a root-mean-square value of
$0.05$, about twice that of the developed flow (Figure~\ref{fig:sync}). The two DNS solutions approach
each other, as the theory of \citet{E2000a} requires, but they do so slowly. Their distance,
$\val{sync.dns.initialf}\,\urms$ at the start, falls to about $\urms$ within $30$ time units, stays
near that value until $t\approx100$, and then decreases with an e-folding time of about
$\val{sync.dns.efold}$ time units, to $\val{sync.dns.finalf}\,\urms$ at $t=200$. The LES with the
dynamic Smagorinsky model follows the same history ($\val{sync.les_dsmag.finalf}\,\urms$ at $t=200$),
and without a closure the approach is slower ($\val{sync.les_none.finalf}\,\urms$). The pointwise
comparisons of this paper therefore depend on the common initial condition as well as on the common force. Nevertheless, a
perturbation of the size of the solution itself decays, whereas in a chaotic
system any perturbation would grow to that level. Here, the error of an LES is caused by the closure and
the discretisation, and the divergence of trajectories does not contribute to it.

\subsection{Forcing exponent}
\label{sec:beta}

\begin{table}[t]
\centering
\caption{Effect of the forcing exponent (DNS on $8192$ points, LES with FC4 on $512$ points): predicted
and measured slope of the spectrum (fit over $8\le k\le128$), injection rate of the DNS, pointwise
error of the LES without closure (N) and with the dynamic Smagorinsky (DS) and dynamic Wong--Lilly
(DWL) models, mean $\Cs^2$ of DS, ratio of the negative to the positive contributions to the numerator
of \eqref{eq:dyn}, and $\theta=\Cwl h^{1/3}/a_{\rm eff}$ of DWL.}
\label{tab:beta}
\footnotesize\setlength{\tabcolsep}{5pt}
\begin{tabular}{lccccccccc}
\toprule
 & \multicolumn{2}{c}{Spectral slope} & & \multicolumn{3}{c}{$e_u$} & \multicolumn{3}{c}{Dynamic coefficients} \\
\cmidrule(lr){2-3}\cmidrule(lr){5-7}\cmidrule(lr){8-10}
$\beta$ & $-1+2\beta/3$ & DNS & $10^{5}\varepsilon_{\rm in}$ & N & DS & DWL & $C_s^2$ & $\langle\mathcal LM\rangle^-/\langle\mathcal LM\rangle^+$ & $\theta$ \\
\midrule
$-0.5$ & $-1.33$ & $-1.36$ & 25.31 & 0.677 & 0.276 & 0.291 & 0.143 & 0.18 & 0.066 \\
$-0.75$ & $-1.50$ & $-1.54$ & 5.71 & 0.447 & 0.195 & 0.211 & 0.159 & 0.09 & 0.080 \\
$-1$ & $-1.67$ & $-1.71$ & 1.78 & 0.290 & 0.137 & 0.165 & 0.172 & 0.04 & 0.092 \\
$-1.5$ & $-2.00$ & $-1.96$ & 0.52 & 0.172 & 0.079 & 0.112 & 0.180 & 0.01 & 0.103 \\
\bottomrule
\end{tabular}

\end{table}

The exponent of the forcing spectrum was varied between $-1/2$ and $-3/2$, with a DNS and three LES for
each value (Table~\ref{tab:beta}). The spectra of the DNS follow \eqref{eq:spectrum-law} up to the
slope $-2$ of isolated shocks, which is reached for $\beta=-3/2$. This agreement includes the two values $\beta\le-1$ for which the flux is no longer
proportional to $k^{1+\beta}$. The pointwise error of the LES decreases as the forcing at small scales
is reduced, in the same proportion with and without a closure. For every exponent, the dynamic Smagorinsky model
reduces the error to $\val{beta.dsovernone.min}$ to $\val{beta.dsovernone.max}\,\%$ of the value without a
closure. Its error is smaller than that of the dynamic Wong--Lilly model
throughout, and the difference grows as the shocks become more isolated.

The spectral error does not follow the pointwise error. With the dynamic Smagorinsky model, it is
$\val{les512_fd4rk4_dsmag_b050.spec}$, $\val{les512_fd4rk4_dsmag.spec}$,
$\val{les512_fd4rk4_dsmag_b100.spec}$ and $\val{les512_fd4rk4_dsmag_b150.spec}$ for the four exponents.
The increase for the steep spectra comes from the upper half of the resolved wavenumbers alone
($\val{les512_fd4rk4_dsmag.spechigh}$ for $\beta=-3/4$ against
$\val{les512_fd4rk4_dsmag_b150.spechigh}$ for $\beta=-3/2$, with $\val{les512_fd4rk4_dsmag.speclow}$
and $\val{les512_fd4rk4_dsmag_b150.speclow}$ in the lower half). At the cut-off, the spectrum of the LES
is $\val{les512_fd4rk4_dsmag.spec.rkc}$ and $\val{les512_fd4rk4_dsmag_b150.spec.rkc}$ times that of the DNS for these two exponents.

As $\beta$ decreases, the Smagorinsky coefficient and the ratio $\theta$ of the Wong--Lilly model rise
towards the values of the single-shock problem with the same discretisation, $\val{ss.dsmag_fd4_trap.coef}$
and $\val{ss.dwl_fd4_trap.theta}$ for $2|c|/a=0.5$ (Section~\ref{sec:shock}). For $\beta=-3/2$, they are
$\val{les512_fd4rk4_dsmag_b150.coef}$ and $\val{les512_fd4rk4_dwl_b150.theta}$. The negative contribution of the expansions to the numerator $\avg{\mathcal LM}$ of the dynamic procedure amounts to $\val{les512_fd4rk4_dsmag_b050.lmneg}\,\%$ of that of the compressions
for $\beta=-1/2$ but to $\val{les512_fd4rk4_dsmag_b150.lmneg}\,\%$ for $\beta=-3/2$. For the flatter spectra, the
rough field that the small-scale force maintains between the shocks lowers the coefficients below those
of a single shock.
For $\beta=-3/2$, the flow consists of separate shocks on smooth ramps, to which the analysis of
Section~\ref{sec:shock} applies most closely.

\subsection{Summary of the sensitivity studies}
\label{sec:sens-summary}

\begin{table}[t]
\centering
\caption{Summary of the sensitivity studies: pointwise and spectral errors before and after each change, and the change in per cent, computed from the unrounded errors ($512$ points, FC4, RK4, wide stencil and trapezoidal test filter unless the change concerns them). The last row gives the smallest
and the largest error of the four realisations and half their range.}
\label{tab:sens-summary}
\footnotesize
\begin{tabular}{lcccccc}
\toprule
 & \multicolumn{3}{c}{$e_u$} & \multicolumn{3}{c}{$e_E$} \\
\cmidrule(lr){2-4}\cmidrule(lr){5-7}
Change & from & to & \% & from & to & \% \\
\midrule
\multicolumn{7}{l}{\emph{Closure}} \\
no closure $\to$ dynamic Smagorinsky & 0.447 & 0.195 & $-56$ & 0.540 & 0.182 & $-66$ \\
Smagorinsky, $C_s=0.16\to0.5$ & 0.352 & 0.175 & $-50$ & 0.440 & 0.131 & $-70$ \\
Deardorff, $C_k=0.1\to0.25$ & 0.333 & 0.232 & $-30$ & 0.388 & 0.207 & $-46$ \\
dynamic Smagorinsky $\to$ dynamic Wong--Lilly & 0.195 & 0.211 & $+8$ & 0.182 & 0.239 & $+31$ \\
dynamic Smagorinsky $\to$ dynamic mixed & 0.195 & 0.210 & $+8$ & 0.182 & 0.194 & $+6$ \\
\addlinespace
\multicolumn{7}{l}{\emph{Numerical method (dynamic Smagorinsky)}} \\
scheme, FC2 $\to$ FC4 & 0.295 & 0.195 & $-34$ & 0.285 & 0.182 & $-36$ \\
scheme, FC4 $\to$ FC6 & 0.195 & 0.159 & $-18$ & 0.182 & 0.144 & $-21$ \\
scheme, FC4 $\to$ Fourier (cut-off test filter) & 0.195 & 0.079 & $-60$ & 0.182 & 0.123 & $-32$ \\
SGS stencil, wide $\to$ compact & 0.195 & 0.151 & $-22$ & 0.182 & 0.130 & $-29$ \\
test filter, trapezoidal $\to$ Simpson & 0.195 & 0.243 & $+24$ & 0.182 & 0.294 & $+61$ \\
time integration, RK4 $\to$ AB2 (FC2) & 0.295 & 0.295 & $0$ & 0.285 & 0.285 & $0$ \\
\addlinespace
\multicolumn{7}{l}{\emph{Problem (dynamic Smagorinsky)}} \\
resolution, $N=256\to512$ & 0.293 & 0.195 & $-33$ & 0.280 & 0.182 & $-35$ \\
resolution, $N=512\to1024$ & 0.195 & 0.111 & $-43$ & 0.182 & 0.089 & $-51$ \\
forcing exponent, $\beta=-3/4\to-1$ & 0.195 & 0.137 & $-30$ & 0.182 & 0.204 & $+12$ \\
realisation of the force (range of 4) & 0.188 & 0.210 & $\pm6$ & 0.166 & 0.182 & $\pm5$ \\
\bottomrule
\end{tabular}

\end{table}

\begin{figure}[t]
\centering
\includegraphics[width=\textwidth]{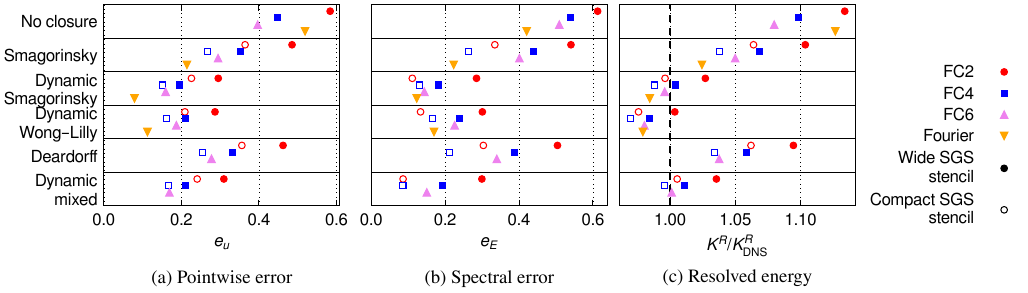}
\caption{All closures on $512$ points with the four spatial discretisations (RK4); the data of
Table~\ref{tab:numerics}.}
\label{fig:les-errors}
\end{figure}

Table~\ref{tab:sens-summary} lists the effect of each variation on the two error measures for
$N=512$, and Figure~\ref{fig:les-errors} displays the errors of all closures with all discretisations.
The largest effects are those of the choices that determine the magnitude of the dissipation at the grid scale. Adding the dynamic Smagorinsky model to the simulation without a closure is one of them, and
raising the constant of the static model from $0.16$ to $0.5$ has nearly the same effect. This group also contains a doubling of the resolution, which requires four times the computational cost at a fixed Courant number, and the replacement of FC4 by the Fourier method with a spectral cut-off as the test filter. The choices within the finite-difference method come next. These are the stencil of the SGS term, the test filter and the order of the convective scheme, although the step from FC2 to FC4 equals a doubling of the resolution. None of them is a property of a closure.
Apart from the time integration, which has no effect, the smallest effects are those of the choice
among the dynamic closures. They are comparable with the half-range between realisations of the force,
except for the spectral error of the dynamic Wong--Lilly model. For a given realisation, however, the dynamic Smagorinsky model has the smallest pointwise error in every case. A
ranking obtained with one scheme, one stencil and one test filter need not hold with
another (Table~\ref{tab:numerics}). With FC2, the dynamic Wong--Lilly model has the smallest pointwise
error of all closures, whereas with FC4, FC6 and the Fourier method the dynamic Smagorinsky model has
it. Similarly, the smallest spectral error is that of the dynamic Smagorinsky model with the wide stencil but that of the
dynamic mixed model with the compact one.

\section{The closures at a shock}
\label{sec:shock}

The observations of Sections~\ref{sec:aposteriori} and~\ref{sec:sensitivity} have a common origin, since the features on which a closure acts in an LES of Burgers turbulence are shocks thinner than the grid spacing. The behaviour of each closure at such a shock can be derived.

\subsection{The Smagorinsky shock}
\label{sec:smag-shock}

Consider the inviscid Burgers equation with the Smagorinsky term,
\begin{equation}
  \pd{u}{t}+\pd{}{x}\!\left(\frac{u^2}{2}\right)=\pd{}{x}\!\left[(\Cs\Delta)^2\,|\partial_xu|\,\partial_xu\right],
  \label{eq:smag-burgers}
\end{equation}
and a shock from $u=c+a/2$ on the left to $u=c-a/2$ on the right, whose speed $c$ can be removed by
Galilean invariance. Integrating the steady equation once, with $\partial_xu<0$ inside the shock,
gives $u^2/2+(\Cs\Delta)^2(\partial_xu)^2=a^2/8$, which is solved by
\begin{equation}
  u(x)=-\frac a2\,\sin\!\left(\frac{x}{\sqrt2\,\Cs\Delta}\right)
  \quad\text{for}\quad |x|\le\frac{\pi}{2}\sqrt2\,\Cs\Delta,
  \qquad u=\mp\frac a2 \quad\text{beyond.}
  \label{eq:smag-shock}
\end{equation}
The profile has compact support and the full width $\pi\sqrt2\,\Cs\Delta\approx4.44\,\Cs\Delta$, and
$80\,\%$ of the jump takes place over
\begin{equation}
  w_{80}=2\sqrt2\,\arcsin(0.8)\;\Cs\Delta\approx2.62\,\Cs\Delta .
  \label{eq:w80}
\end{equation}
Unlike the thickness $4\nu/a$ of a viscous shock, this width does not depend on the amplitude,
because the eddy viscosity at the centre of the shock, $\nu_t=\Cs\Delta\,a/(2\sqrt2)$, is proportional
to it. Von Neumann and Richtmyer~\citep{VonNeumann1950} introduced their quadratic artificial viscosity to obtain a
shock width that is a fixed multiple of the mesh size at any shock strength. In
compression, the Smagorinsky term has the form of this viscosity \citep[see also][]{Richtmyer1967}.
The equation also has the scaling symmetry $u\to\lambda u$, $t\to t/\lambda$.

These properties are tested on an isolated shock, with the inviscid equation and the travelling-wave force
$f=(A^2/4)\sin(x-ct)$, whose entropy solution is
\begin{equation}
  u(x,t)=c+A\sin(\phi/2),\qquad \phi=x-ct\in(-\pi,\pi] ,
  \label{eq:single-shock}
\end{equation}
a single shock of amplitude $a=2A$ that moves across the grid at the speed $c$. The problem is solved on $256$ points ($512$ for $\Delta=8h$)
with FC4, RK4 and no molecular viscosity until the shock has crossed the domain once (a quarter
of it for $2|c|/a\le0.1$). Statistics are taken over the last two thirds of the run in the frame of
the shock. They comprise the dynamic coefficient, the phase-averaged profile,
its $80\,\%$ width and the largest overshoot beyond the outer states. The ratio $2|c|/a$ of the shock
speed to half the jump is $0.5$ unless stated otherwise.

\begin{figure}[t]
\centering
\includegraphics[width=\textwidth]{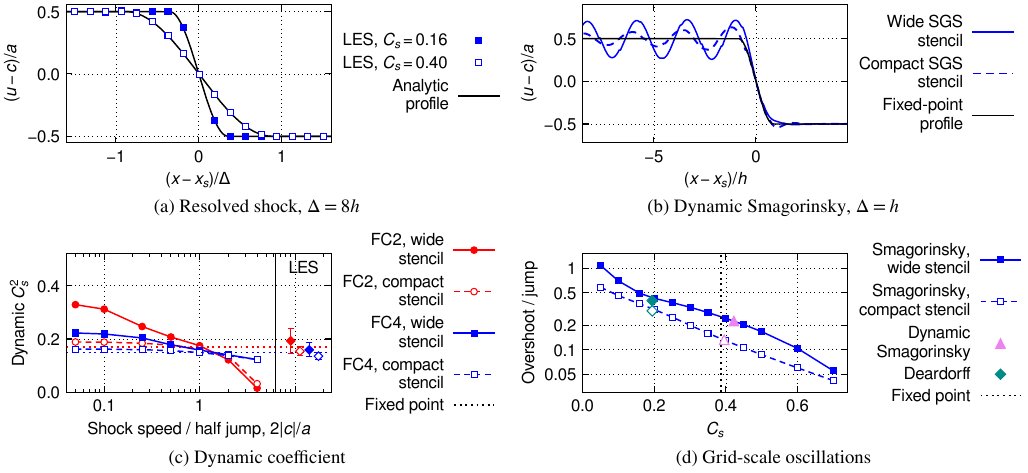}
\caption{Closures at an isolated shock (problem \eqref{eq:single-shock}, FC4 unless stated):
(a)~phase-averaged profiles and \eqref{eq:smag-shock}; (b)~profiles for the two SGS stencils and
\eqref{eq:smag-shock} with the fixed-point coefficient; (c)~coefficient of the dynamic Smagorinsky
model, with the fixed points of Table~\ref{tab:shock} and the mean and standard deviation in the
turbulent LES on $512$ points (diamonds); (d)~largest overshoot, the Deardorff model being placed at
its equilibrium constant \eqref{eq:tke-equilibrium}. In (a) $\Delta=8h$ on $512$ points, with
$\Cs=0.16$ (filled symbols) and $0.4$ (open); in (c,d) filled symbols denote the wide stencil and open
symbols the compact one.}
\label{fig:shock}
\end{figure}

For a filter width of eight grid spacings on $512$ points, for which the shock is resolved, the
simulations confirm
\eqref{eq:smag-shock} (Figure~\ref{fig:shock}a). The measured widths are
$\val{ss.smag_wide_cs016.width}\,h$ for $\Cs=0.16$ and $\val{ss.smag_wide_cs040.width}\,h$ for
$\Cs=0.4$, against $3.36\,h$ and $8.39\,h$ from \eqref{eq:w80}. In an LES with $\Delta=h$ and $\Cs=0.16$, the shock would therefore be $w_{80}=0.42\,h$ wide. The model then requires
a profile that the grid cannot represent, and a central scheme produces grid-scale oscillations
around the shock. Spreading a shock over one grid spacing requires $\Cs\approx0.38$. In the
single-shock problem, the overshoot is $\val{ss.smag_fd4_cs016.over}$ of the jump for $\Cs=0.16$ and
$\val{ss.smag_fd4_cs040.over}$ for $\Cs=0.4$ with the wide stencil, and
$\val{ss.smag_fd4_cs016_stag.over}$ and $\val{ss.smag_fd4_cs040_stag.over}$ with the compact stencil
(Figure~\ref{fig:shock}d).

\subsection{The dynamic coefficient at a shock}
\label{sec:dyn-shock}

For a discontinuity between two grid points, the dynamic procedure can be evaluated analytically
(Appendix~\ref{app:step}). With second-order differences, the trapezoidal test filter, $\alpha=2$ and
$\Delta=h$, only the two points adjacent to the step contribute, and
\begin{equation}
  \Cs^2\big|_{\rm dyn}=\frac{\mathcal L}{M}=\frac{3a^2/16}{3a^2/4}=\frac14 ,
  \label{eq:step}
\end{equation}
independently of the amplitude. This value corresponds to $\Cs=0.5$, a coefficient ten times the
standard $\Cs^2=0.0256$. The
values for the other discretisations (Table~\ref{tab:shock}, column `step') are smaller for
higher-order differences, which return a larger gradient at the step. They are roughly half as large for
the Simpson filter or for the trapezoidal filter with $\alpha=\sqrt6$.

The step is the profile for a vanishing coefficient. With a non-zero coefficient, the shock has the
profile \eqref{eq:smag-shock}. Applied to that profile on the grid and averaged over the position of the shock relative to the grid points, the procedure returns a coefficient $C_{\rm dyn}(\Cs)$. This coefficient decreases monotonically from the step value, because a smoother profile has a
smaller resolved stress relative to the model term. A self-consistent state requires
\begin{equation}
  C_{\rm dyn}(\Cs^{*})=\Cs^{*2} .
  \label{eq:fixed-point}
\end{equation}
The solution is unique and the feedback is negative, since a coefficient that is too small sharpens the
shock, which raises the returned coefficient. For the baseline discretisation (FC4,
trapezoidal filter), the fixed point is $\Cs^{*2}=\val{shock.fd4_trap.cs2}$, i.e.\
$\Cs^{*}=\val{shock.fd4_trap.cs}$, for which \eqref{eq:w80} gives
$w_{80}=\val{shock.fd4_trap.w80}\,h$. The dynamic procedure thus settles at the coefficient for which a shock is spread over one grid spacing. Applied to Burgers turbulence, the dynamic Smagorinsky
model is a self-calibrating artificial viscosity. The standard constant is not a fixed point, since
the procedure returns $\Cs^2=\val{shock.fd4_trap.dyn016}$ on the profile that $\Cs=0.16$ would produce.

\begin{table}[t]
\centering
\caption{Coefficients of the dynamic models at a shock. `Step': dynamic procedure applied to a
discontinuity; `fixed point': solution of \eqref{eq:fixed-point} and its analogues; `single-shock
LES': time average in problem \eqref{eq:single-shock} with $2|c|/a=0.5$; `turbulent LES': average over
$100\le t\le200$ on $512$ points. For the Wong--Lilly model $\theta=\nu_t/(a_{\rm eff}h)$, with the
amplitude of the single shock or the effective amplitude \eqref{eq:aeff}. A dash: not simulated or not defined.}
\label{tab:shock}
\footnotesize
\begin{tabular}{llcccccc}
\toprule
 & & \multicolumn{2}{c}{Theory} & \multicolumn{2}{c}{Single-shock LES} & \multicolumn{2}{c}{Turbulent LES} \\
\cmidrule(lr){3-4}\cmidrule(lr){5-6}\cmidrule(lr){7-8}
Scheme & Test filter & step & fixed point & wide & compact & wide & compact \\
\midrule
\multicolumn{8}{l}{\emph{Dynamic Smagorinsky,} $C_s^2$} \\
FC2 & trapezoidal, $\alpha=2$ & 0.250 & 0.169 & 0.207 & 0.177 & 0.193 & 0.154 \\
FC2 & Simpson, $\alpha=2$ & 0.143 & 0.107 & 0.120 & 0.108 & -- & -- \\
FC2 & trapezoidal, $\alpha=\sqrt6$ & 0.143 & 0.107 & 0.132 & 0.115 & -- & -- \\
FC4 & trapezoidal, $\alpha=2$ & 0.211 & 0.149 & 0.178 & 0.156 & 0.159 & 0.135 \\
FC4 & Simpson, $\alpha=2$ & 0.113 & 0.089 & 0.096 & 0.088 & 0.086 & -- \\
FC4 & trapezoidal, $\alpha=\sqrt6$ & 0.119 & 0.093 & 0.113 & 0.100 & 0.100 & -- \\
FC6 & trapezoidal, $\alpha=2$ & 0.203 & 0.145 & 0.170 & 0.152 & 0.149 & -- \\
FC6 & Simpson, $\alpha=2$ & 0.106 & 0.084 & 0.089 & 0.082 & -- & -- \\
FC6 & trapezoidal, $\alpha=\sqrt6$ & 0.114 & 0.090 & 0.108 & 0.096 & -- & -- \\
\midrule
\multicolumn{8}{l}{\emph{Dynamic mixed,} $C$} \\
FC2 & trapezoidal, $\alpha=2$ & -- & 0.128 & 0.166 & 0.136 & 0.153 & 0.115 \\
FC4 & trapezoidal, $\alpha=2$ & -- & 0.107 & 0.137 & 0.115 & 0.120 & 0.097 \\
FC6 & trapezoidal, $\alpha=2$ & -- & 0.103 & 0.129 & 0.111 & 0.110 & -- \\
\midrule
\multicolumn{8}{l}{\emph{Dynamic Wong--Lilly,} $\theta=C_{\rm WL}h^{1/3}/a$} \\
FC2 & trapezoidal, $\alpha=2$ & -- & 0.101 & 0.124 & 0.108 & 0.085 & 0.078 \\
FC4 & trapezoidal, $\alpha=2$ & -- & 0.097 & 0.110 & 0.101 & 0.080 & 0.074 \\
FC4 & Simpson, $\alpha=2$ & -- & 0.073 & 0.076 & 0.076 & 0.051 & -- \\
FC4 & trapezoidal, $\alpha=\sqrt6$ & -- & 0.071 & 0.083 & 0.077 & 0.054 & -- \\
FC6 & trapezoidal, $\alpha=2$ & -- & 0.097 & 0.106 & 0.099 & 0.077 & -- \\
\bottomrule
\end{tabular}

\end{table}

In the single-shock problem (Table~\ref{tab:shock}), the baseline gives
$\Cs^2=\val{ss.dsmag_fd4_trap.coef}\pm\val{ss.dsmag_fd4_trap.coefstd}$ with the wide stencil and
$\val{ss.dsmag_fd4_trap_stag.coef}\pm\val{ss.dsmag_fd4_trap_stag.coefstd}$ with the compact stencil,
with shock widths of $\val{ss.dsmag_fd4_trap.width}\,h$ and
$\val{ss.dsmag_fd4_trap_stag.width}\,h$. The coefficient does not depend on the amplitude of the shock, by the scaling symmetry (it is the same to four digits for $A$ between $0.25$ and $4$), and hardly on the resolution ($\val{ss.dsmag.nmin}$ to $\val{ss.dsmag.nmax}$ for $64\le N\le1024$). The fixed
point reproduces the trends of $\Cs^2$ with the order of the scheme and the test filter in all cases, and
the values with the compact stencil to within $\val{ss.fixed.compactmax}\,\%$. Those with the wide
stencil are $\val{ss.fixed.widemin}$ to $\val{ss.fixed.widemax}\,\%$ larger
(Section~\ref{sec:wave-train}).

The coefficients of the turbulent LES are close to the fixed points. In the \val{shockcmp.les.nword} configurations of Table~\ref{tab:shock}, the two differ by between
$\val{shockcmp.les.widemin}$ and $\val{shockcmp.les.widemax}\,\%$ with the wide stencil and by
$\val{shockcmp.les.compactmax}\,\%$ with the compact stencil. Over all $\val{shockcmp.les.nall}$ LES
with this model and a conservative finite-difference scheme, at any resolution and with any forcing
(Section~\ref{sec:sensitivity}), the difference lies between $\val{shockcmp.les.allmin}\,\%$ (compact
stencil on $64$ points) and $\val{shockcmp.les.allmax}\,\%$ ($\beta=-3/2$). Shocks dominate the averages in \eqref{eq:dyn} because $\mathcal L M$ and $M^2$
scale with the fourth power of the velocity jump over a few grid spacings.

\subsection{Moving shocks, wave trains and the stencil of the SGS term}
\label{sec:wave-train}

A central scheme leaves a train of short waves behind a moving discontinuity, on the side from which
the shock comes (Figure~\ref{fig:shock}b). The wavelength is between $2.3\,h$ and $2.8\,h$ for $2|c|/a=0.5$,
depending on the order, and longer for faster shocks. These waves are part of the field from which the
dynamic procedure computes its coefficient. They are the reason why the coefficient of the single-shock
problem differs from the fixed point and depends on the speed at which the shock moves across the grid
(Figure~\ref{fig:shock}c). With
the compact stencil and FC4, the coefficient stays within $10\,\%$ of the fixed point for
$2|c|/a\le2$. With the wide stencil, it rises to $\val{ss.dsmag_fd4_trap_c0.05.coef}$ (FC4) and
$\val{ss.dsmag_fd2_trap_c0.05.coef}$ (FC2) for slowly moving shocks. For fast shocks, $2|c|/a=4$,
the wave train of FC2 fills the domain with either stencil and the coefficient decays, to $\val{ss.dsmag_fd2_trap_c4.coef}$ (wide) and $\val{ss.dsmag_fd2_trap_stag_c4.coef}$
(compact) after one crossing of the domain and to $\val{ss.dsmag_fd2_trap_c4_x2.coef}$ and
$\val{ss.dsmag_fd2_trap_stag_c4_x2.coef}$ after two.

The two stencils differ in the factor that they apply to a Fourier mode. For a
uniform eddy viscosity and second-order differences, this factor is $\sin^2(kh)/h^2$ for the wide and $4\sin^2(kh/2)/h^2$ for the compact stencil. The first vanishes at the grid cut-off $kh=\pi$, whereas the second is
largest there. The wide stencil therefore removes little energy from the waves that a
central scheme generates at a shock. In the single-shock problem, the overshoot of the dynamic model is $\val{ss.dsmag_fd4_trap.over}$ of the jump with the wide and $\val{ss.dsmag_fd4_trap_stag.over}$ with
the compact stencil, and the error in the smooth part of the solution, more than half a unit of length
away from the shock, is $\val{ss.dsmag_fd4_trap.smooth}\,A$ and
$\val{ss.dsmag_fd4_trap_stag.smooth}\,A$. In the turbulent simulations, the strong shocks move slowly. The median of $2|c|/a$ in the baseline LES is $\val{les512_fd4rk4_dsmag.speedmed}$ (quartiles $\val{les512_fd4rk4_dsmag.speedq1}$ and $\val{les512_fd4rk4_dsmag.speedq3}$), with speed and amplitude taken as the mean and the difference of the velocities two to four cells on either side of a shock, and with the weight $a^4$ of the averages in \eqref{eq:dyn}. Between $2|c|/a=0.25$ and
$1$, the single-shock coefficients fall from $\val{ss.dsmag_fd4_trap_c0.25.coef}$ to
$\val{ss.dsmag_fd4_trap_c1.coef}$ (wide) and from $\val{ss.dsmag_fd4_trap_stag_c0.25.coef}$ to
$\val{ss.dsmag_fd4_trap_stag_c1.coef}$ (compact) for FC4, and from
$\val{ss.dsmag_fd2_trap_c0.25.coef}$ to $\val{ss.dsmag_fd2_trap_c1.coef}$ and from
$\val{ss.dsmag_fd2_trap_stag_c0.25.coef}$ to $\val{ss.dsmag_fd2_trap_stag_c1.coef}$ for FC2. The turbulent means of Table~\ref{tab:shock} depend on the stencil and the order in the same
way, but they are $\val{shockcmp.slow.defmin}$ to $\val{shockcmp.slow.defmax}\,\%$ below the values for
$2|c|/a=0.25$, an effect of the field between the shocks (Section~\ref{sec:beta}).

\subsection{The Wong--Lilly model at a shock}
\label{sec:wl-shock}

The Wong--Lilly eddy viscosity is uniform in space, so that the shock is a viscous shock,
$u=-(a/2)\tanh(ax/4\nu_t)$. With $\nu_t=\theta\,a\,h$, its $80\,\%$ width is $8.8\,\theta\,h$. The
dynamic procedure applied to this profile returns an eddy viscosity $\theta_{\rm dyn}(\theta)\,a\,h$
with a decreasing function $\theta_{\rm dyn}$. The fixed point is
$\theta^*=\val{shock.fd4_trap.theta}$ for the baseline discretisation, which again corresponds to a shock about one
grid spacing wide ($w_{80}=\val{shock.fd4_trap.wlw80}\,h$). In terms of the coefficient of \eqref{eq:wl},
with $\Delta=h$,
\begin{equation}
    \Cwl=\theta^{*}\,a\,h^{-1/3} .
  \label{eq:cwl-shock}
\end{equation}
Thus, the coefficient is proportional to the amplitude of the shock and increases with the resolution as
$N^{1/3}$. In the single-shock problem, $\Cwl$ is proportional to $A$ exactly, by the scaling symmetry, and for $64\le N\le1024$ it varies as $N^{\val{ss.dwl.nslope}}$, with $\theta$
between $\val{ss.dwl.thetamin}$ and $\val{ss.dwl.thetamax}$ (wide stencil). The scaling
$\nu_t\propto\Delta^{4/3}$ of the model is that of a Kolmogorov inertial range, whereas the viscosity
needed to capture a shock on the grid scales as $a\,\Delta$. The dynamic procedure obtains the scaling $a\,\Delta$ by varying the coefficient. The Smagorinsky model has this scaling already, since $\Delta^2|\partial_xu|\sim a\,\Delta$ at a shock, and its dynamic coefficient is therefore independent
of amplitude and resolution.

In a turbulent field, many shocks of different amplitudes $a_j$ share a single coefficient. At
a shock, $\mathcal L\sim a_j^2$ and $\mathcal N\sim\Delta^{4/3}a_j/h$ over a few points, so that the sums
in \eqref{eq:wl} are dominated by the strong shocks, and
\begin{equation}
  \Cwl\simeq\theta^{*}\,a_{\rm eff}\,h^{-1/3},\qquad a_{\rm eff}=\frac{\sum_j a_j^3}{\sum_j a_j^2} .
  \label{eq:aeff}
\end{equation}
The eddy viscosity $\theta^*a_{\rm eff}h$, applied everywhere, is right for shocks of amplitude
$a_{\rm eff}$, too small for the strongest shocks and too large for the smooth parts of the flow and for all weaker shocks, which are spread over $a_{\rm eff}/a_j$ grid spacings. Relation
\eqref{eq:aeff} makes three predictions, confirmed in Sections~\ref{sec:aposteriori}
and~\ref{sec:sensitivity}. First,
$\Cwl(t)$ follows the amplitude of the strongest shocks present and therefore fluctuates much more
than the Smagorinsky coefficient. Second, its mean increases with the resolution, as $N^{1/3}$ for a given
effective amplitude. Third, the model is more dissipative at small scales than the dynamic Smagorinsky
model. In the baseline LES, the effective $\theta$ is about $\val{shockcmp.theta.def}\,\%$ below
$\theta^*$, and $\val{shockcmp.theta.defmin}$ to $\val{shockcmp.theta.defmax}\,\%$ below it in the other
\val{shockcmp.theta.notherword} configurations of Table~\ref{tab:shock}.

\subsection{The mixed, Deardorff and gradient models at a shock}
\label{sec:other-shock}

A shock is a region of compression, so that relation (ii) of Section~\ref{sec:exact} applies. The
dynamic mixed model therefore has the same shock as the dynamic Smagorinsky model, with a coefficient smaller by
$c_g/2=0.042$. The single-shock values of Table~\ref{tab:shock} differ by $\val{ss.mixdiff.min}$ in all six cases (three orders, both stencils), and the turbulent values, before rounding, by
$\val{les.mixdiff.min}$ to $\val{les.mixdiff.max}$. For the Deardorff model, the resolved flow in the
frame of a shock converges on the shock from both sides, so that the SGS energy produced there is
not carried away. Integrating \eqref{eq:tke} across a steady shock, with negligible $k_s$ outside,
shows that production and dissipation balance over the shock as a whole. In that balance, by relation (iii), the
model is a Smagorinsky model with $\Cs=0.19$, which is too small by a factor of two. For a shock that is resolved on the grid ($\Delta=8h$), the $80\,\%$ width is
$\val{ss.tke_wide.widthdelta}\,\Delta$, the value of \eqref{eq:w80} for $\Cs=\val{ss.tke_wide.cseq}$.
With $\Delta=h$, the overshoot is $\val{ss.tke_fd4.over}$ (wide) and $\val{ss.tke_fd4_stag.over}$
(compact), a little less than the $\val{ss.smag_fd4_cs020.over}$ and
$\val{ss.smag_fd4_cs020_stag.over}$ of the Smagorinsky model with $\Cs=0.2$
(Figure~\ref{fig:shock}d). With upwind transport of $k_s$, it is $\val{ss.tke_fd4_upw.over}$
and $\val{ss.tke_fd4_stag_upw.over}$, between these values and the $\val{ss.smag_fd4_cs016.over}$ and
$\val{ss.smag_fd4_cs016_stag.over}$ for $\Cs=0.16$. The difference is due to the limiter of $k_s$, which adds
SGS energy at an unresolved shock (Appendix~\ref{app:deardorff}). In compression, by relation (i), the gradient model is a
Smagorinsky model with $\Cs=0.204$. In expansion, its eddy
viscosity is negative. The wave train behind a shock contains expansions, which the model amplifies, and
in the single-shock problem the overshoot keeps growing, to $\val{ss.grad_fd4.over}$ times the jump after one
crossing of the domain and $\val{ss.grad_fd4_x2.over0}$ times after two. The gradient
model alone does not regularise a shock.

\section{Conclusions}
\label{sec:discussion}

The present study examined what the stochastically forced Burgers equation measures when it is used
as a benchmark for subgrid-scale closures. DNS on $8192$ points and $\val{campaign.nles}$ LES driven
by the same realisations of the force were compared point by point, and the observations were explained
by the behaviour of each closure at an isolated shock.

The subgrid problem of this flow is one of shock capturing. In the filtered DNS, one per cent of the
grid points account for $\val{ap.box.diss1}\,\%$ of the transfer to the subgrid scales. The transfer
has one sign there and the exact stress has the Smagorinsky form. Consequently, the Smagorinsky closure
correlates with the exact stress at the level of $\val{ap.box_fd4.512.corr.stress.smag}$ and with the
exact transfer at $\val{ap.box_fd4.512.corr.transfer.smag}$ to
$\val{ap.cut_spec.512.corr.transfer.smag}$, far above the levels of three-dimensional
turbulence. Backscatter is frequent but weak, and the mixed model, which could represent it, gives
the solution of the purely dissipative Smagorinsky model. The closure is thus an artificial
viscosity in the sense of \citet{VonNeumann1950}, for which constants calibrated for three-dimensional
turbulence are too small. The argument of \citet{Lilly1967}, applied to a field of shocks
(Appendix~\ref{app:step}), gives $\Cs=1/\sqrt{12}\approx0.29$ if the gradient is evaluated exactly and
$0.5$ to $0.7$ with central differences. The static model performs best with
$\Cs$ between $0.4$ and $0.6$, depending on the measure, and the dynamic procedure settles at
$\Cs=\val{les512_fd6rk4_dsmag.cs}$ to $\val{les512_fd2rk4_dsmag.cs}$. With $\Cs=0.16$, or with the
Deardorff model and its standard constants ($\Cs=0.19$ in local equilibrium), the eddy viscosity is smaller by a factor of four to eight. In the FC4 baseline, these two closures dissipate $\val{les512_fd4rk4_smag.sgsfrac}$ to $\val{les512_fd4rk4_tke.sgsfrac}\,\%$ of the injection, whereas $\val{dnsflux.512.fluxfrac}\,\%$ of it crosses the cut-off in the DNS. Their pointwise error
is a fifth to a quarter below that of a simulation without a closure, against more than a half for the
dynamic models. With a suitable constant, the Smagorinsky model performs like the dynamic models, and
the Deardorff model nearly so.

In this flow, the dynamic procedure acts as a self-calibrating artificial viscosity. A discontinuity
has no scale and has the same form at the grid-filter and test-filter levels, so that the coefficient is
a pure number fixed by the difference stencil and the test filter. Coupled to the solution, the
procedure settles at the coefficient for which a shock is spread over one grid spacing. This fixed
point contains no adjustable parameter and reproduces the coefficients of the dynamic Smagorinsky
model in the turbulent simulations to within $\val{shockcmp.les.maxdev}\,\%$ for $\beta=-3/4$ on $512$ points and
$\val{shockcmp.les.maxdevall}\,\%$ at all resolutions and forcing exponents. It also reproduces their
dependence on the order of the scheme ($\Cs^2=\val{les512_fd2rk4_dsmag.coef}$, $\val{les512_fd4rk4_dsmag.coef}$ and
$\val{les512_fd6rk4_dsmag.coef}$ for FC2, FC4 and FC6, the first two differing by
$\val{sens.orderfac}\,\%$) and on the test filter (a factor of $\val{sens.filterfac}$). The dependence
on the stencil of the SGS term ($\val{sens.stagfac}$ to $\val{sens.stagfac2}\,\%$) is reproduced by
simulations of a single shock, where it is caused by the short waves that a central scheme leaves behind
a moving discontinuity. The value $\Cs\approx0.4$ of the dynamic Smagorinsky model in this problem is therefore a property of the discretisation and does not involve an inertial range. It is also not an optimum, since with
the wide stencil a larger static coefficient gives smaller errors. The three dynamic closures are nearly equivalent, since the coefficient of each is set by the shocks. In compression, the gradient model is a Smagorinsky model, so
that the dynamic mixed model returns a coefficient lower by $1/24$ and the same solution. The dynamic
Wong--Lilly model has the scaling of an inertial range, and its coefficient is therefore proportional to the amplitude of the strongest shocks, varies in time by a factor of eight and
changes with the resolution. Its eddy viscosity is uniform in space and smears the weaker shocks. Thus, a
dynamic procedure corrects the magnitude of an eddy viscosity with an unsuitable scaling but leaves its
distribution in space unchanged.

Because the closure acts at the scale of the grid, it cannot be separated from its discretisation.
With an energy-conserving scheme, raising the order from two to four lowers the pointwise error of the
dynamic models by a quarter to a third, and a compact discretisation of the SGS term independently lowers it by a
further fifth to a quarter. By this measure, the same closure with different discretisations
differs more than different dynamic closures with the same discretisation, whereas the spectral error
separates the closures as much as the discretisations. The test filter changes the pointwise error by up to
$\val{sens.filtererr.max}\,\%$, the time-integration scheme does not change it, and non-conservative forms of
the convective term fail with or without a closure. For the Navier--Stokes equations, numerical errors are comparable with the SGS term when the filter width equals the grid spacing \citep{Ghosal1996,Kravchenko1997,Chow2003,Meyers2003,Vire2009}. Here, with no separation of scales between the shocks and the grid, rankings of closures cannot be transferred between codes
unless the numerical method is the same, including the stencil of the SGS term and the
test filter.

The pointwise comparison is possible because perturbations of a solution decay, so that an LES driven
by the force of the DNS from the same initial state can be compared with the filtered DNS field by
field. This comparison removes most of the statistical uncertainty. Over the statistics window, the
kinetic energy
has a standard deviation of $\val{dnsseeds.kecv}\,\%$ between realisations, whereas on $512$ points
the resolved energy of a dynamic model relative to its own DNS varies by
$\val{seeds.512.dynkespread}$ percentage points and its pointwise error by about
$\pm\val{sum.seeds.eu}\,\%$. Differences of a few per cent between closures can therefore be
distinguished (the resolved energy of the dynamic models differs from the reference by $\val{sens.dynke.maxdev}\,\%$
at most there). However, the decay of perturbations is specific to this problem, and the closures were not tested for their effect on chaotic dynamics. Capturing the shocks is also only part of the task of an LES. On grids whose spacing
is some eighty shock thicknesses or more, a fifth-order WENO scheme without a closure has a smaller
pointwise error than any closure discretised with the wide stencil, but it removes up to
$\val{les64_weno5_none.convfrac}\,\%$ of the injected energy numerically. Only about a third of the variance of the resolved gradient remains, and the spectral error exceeds that of every dynamic
closure at every resolution. With the compact stencil, the dynamic Smagorinsky model is the more
accurate on every grid by the pointwise measure as well (by $\val{sweep.stag.belowweno.min}$ to
$\val{sweep.stag.belowweno.max}\,\%$), and with the wide stencil from $\val{sweep.cross.eu}$ points on.
Its error decreases as $N^{-\val{sweep.dsmag.ratecoarse}}$ (wide) or
$N^{-\val{sweep.dsmagstag.ratecoarse}}$ (compact) between $128$ and $512$ points, where the shocks are not resolved, and as $N^{-\val{sweep.dsmag.ratefine}}$ or $N^{-\val{sweep.dsmagstag.ratefine}}$
beyond. On the finest grids, the dynamic closures dissipate
more than the flux that reaches the cut-off, because the coefficient depends on the shape of a shock
on the grid and is independent of the energy to be removed.

Success on this benchmark therefore demonstrates the ability to regularise shocks on the grid in use. The
problem is well suited to verifying an implementation (conservation, the energy budget of a
closure, and the dynamic coefficients, for which the single-shock problem provides reference values),
to studying the interaction between a closure and the discretisation at the scale of the grid, and to
testing the robustness of a method at discontinuities. It is not suited to calibrating constants, to
ranking closures for flows with a cascade, or to assessing models of backscatter. For
data-driven closures trained on this problem
\citep[e.g.][]{BarSinai2019,Subel2021,Shankar2023,vanGastelen2024}, the Smagorinsky model with
$\Cs=0.16$ is a weak baseline, which a new closure can outperform by being more dissipative. A
more demanding baseline is the dynamic Smagorinsky model with its discretisation stated, or the static model
with $\Cs$ between $0.4$ and $0.5$. Generalisation to other shock amplitudes and grid spacings should also be checked, since the viscosity required at a shock scales as their product. The
Smagorinsky form contains this scaling, whereas a learned model must acquire it from data that cover both ranges. Such comparisons should use an energy-conserving scheme of at least fourth order, a
compact discretisation of the SGS term, a stated test filter, a grid that does not resolve the shocks, and the same force and initial state for
DNS and LES. They should also include the run without a closure and an implicit LES among the baselines,
and a spectral measure next to the pointwise error.

The present study has several limitations. The filter was implicit, of the width of the grid spacing.
A wider, explicit filter would separate the numerical from the modelling error
\citep{Lund2003,Gullbrand2003,Bose2010}, and the dynamic coefficient should then depend less on the
difference stencil. One viscosity and one forcing amplitude were considered, so that the ratio of the
shock thickness to the grid spacing was varied mainly through the resolution. The analysis treats an isolated, steady shock, whereas in the turbulent field shocks of many amplitudes move, merge and are
continuously created. The Deardorff model was used in its simplest form, and one-equation models with
dynamic coefficients \citep{Ghosal1995,Kim1995} were not examined. The statistics were based on windows of
six turnover times and, for the six FC4 baseline cases, on four realisations of the force, which limits
the one-point statistics of the DNS more than the pointwise comparison. Possible extensions are
explicit filtering, closures designed for this flow, e.g.\ an eddy viscosity based on the velocity
jump across a cell, and the two-dimensional Burgers equation, where shocks are curved. A further
extension is the interface of a two-phase flow, another discontinuity that is captured on the grid
\citep{Taran2026}.

\paragraph{Code and data availability.}
The solver \burg{}, its test suite, the definition of all \val{campaign.nruns} simulations, the
processed results, and the scripts that generate every figure, table and quoted number of this paper
are openly available at \url{https://github.com/cloner0110/StochasticBurgersTurbulence}. The raw
results can be regenerated with \code{experiments/campaign.py}. The complete campaign takes about
\val{campaign.cpuhours} core hours on a workstation.

\appendix
\section{The Smagorinsky coefficient at a step and at a filtered shock}
\label{app:step}

\paragraph{Dynamic procedure at a step.}
Consider the grid function $u_i=a/2$ for $i\le0$ and $u_i=-a/2$ for $i\ge1$, second-order central
differences, the trapezoidal test filter, $\alpha=2$ and $\Delta=h$. The gradient is non-zero at two
points, $S_0=S_1=-a/2h\equiv-s$, and the filtered quantities at the points $i=-1,0,1,2$ are
\begin{equation}
\begin{array}{l|cccc}
 i & -1 & 0 & 1 & 2\\\hline
 \tf u_i & a/2 & a/4 & -a/4 & -a/2\\[1pt]
 \tf{u^2}_i & a^2/4 & a^2/4 & a^2/4 & a^2/4\\[1pt]
 \mathcal L_i=\tf{u^2}_i-\tf u_i^{\,2} & 0 & 3a^2/16 & 3a^2/16 & 0\\[1pt]
 \tf S_i & -s/4 & -3s/4 & -3s/4 & -s/4\\[1pt]
 \tf{|S|S}_i & -s^2/4 & -3s^2/4 & -3s^2/4 & -s^2/4\\[1pt]
 \alpha^2|\tf S_i|\tf S_i & -s^2/4 & -9s^2/4 & -9s^2/4 & -s^2/4\\[1pt]
 M_i=2\Delta^2\big(\tf{|S|S}_i-\alpha^2|\tf S_i|\tf S_i\big) & 0 & 3\Delta^2s^2 & 3\Delta^2s^2 & 0
\end{array}
\end{equation}
while $\mathcal L_i$, $\tf S_i$ and $M_i$ vanish at all other points. Hence, $\mathcal L_i=C\,M_i$ holds
exactly at every point with
$C=(3a^2/16)/(3\Delta^2s^2)=\tfrac14(h/\Delta)^2=\tfrac14$, whatever the amplitude, the grid spacing
and the position of the step between two grid points. The vanishing of $M$ at the outer points and the pointwise validity of
the Germano identity are specific to this case. For other test filters and
stencils, the least-squares value \eqref{eq:dyn} has to be used. For the Simpson filter with $\alpha=2$, it is $175/1226\approx0.143$.

\paragraph{A box-filtered shock.}
Let $u=a/2$ for $x<\chi h$ and $u=-a/2$ for $x>\chi h$, with $-\tfrac12<\chi<\tfrac12$, so that the shock
lies in the cell of node $0$. Since $u^2=a^2/4$ everywhere, the stress of any filter is
$\tau=a^2/4-\ub^{\,2}$. For the box filter of width $\Delta$, the filtered velocity is a ramp of slope
$-a/\Delta$, and its transfer integrates to
\begin{equation}
  \int\Pi_\Delta\,\dd x
  =\frac{a}{2\Delta}\int_{-\Delta/2}^{\Delta/2}\Big(\frac{a^2}{4}-\frac{a^2x^2}{\Delta^2}\Big)\dd x
  =\frac{a^3}{12},
\end{equation}
the dissipation of the shock, whatever the filter width. With exact derivatives, the Smagorinsky model
gives $\int\Cs^2\Delta^2|S|^3\dd x=\Cs^2a^3$, the gradient model $a^3/24$ and a uniform eddy viscosity
$\nu_ta^2/\Delta$. Thus, the transfer is reproduced by $\Cs^2=1/12$ and by $\nu_t=a\Delta/12$, and the
gradient model supplies one half of it. On the grid, with $\Delta=h$, the cell averages are
$\ub_0=a\chi$ and $\ub_i=\pm a/2$ for $i\lessgtr0$, so that the stress is non-zero at node $0$ only,
$\tau_0=a^2(\tfrac14-\chi^2)$, with mean $a^2/6$ over the positions $\chi$. A central difference at
node $0$ does not involve $\ub_0$ and gives $S_0=-\sigma a/h$ with $\sigma=\tfrac12$, $\tfrac7{12}$ and
$\tfrac{37}{60}$ for orders two, four and six, so that the nodal transfer $-\tfrac12\tau_0S_0$,
averaged over $\chi$ and multiplied by $h$, is $\sigma a^3/12$. For second-order differences, the
gradients at the two neighbouring nodes are $S_{\pm1}=-(a/2h)(\tfrac12\pm\chi)$, and averaging over
$\chi$ gives $h^3\sum_i|S_i|^3=\tfrac3{16}a^3$ and $h^2\sum_iS_i^2=\tfrac5{12}a^2$. The coefficients
that reproduce the nodal transfer are therefore $\Cs^2=(1/24)/(3/16)=2/9$ and
$\nu_t=(a^3/24)/(5a^2/12h)=ah/10$, and the gradient model supplies the fraction $3/16$. The coefficients for which the model, evaluated
at the nodes, dissipates the whole of $a^3/12$ are larger by the factor $1/\sigma$, namely $\Cs^2=4/9$ and
$\nu_t=ah/5$. The values for the higher orders and those of the dynamic procedure in
Table~\ref{tab:apriori-step} were obtained by evaluating the same sums numerically for 2000 positions
$\chi$.

\section{Discretisation of the Deardorff model}
\label{app:deardorff}

The transport term $\partial_x(u\,k_s)$ of \eqref{eq:tke} is discretised in divergence form with the
central difference of the order of the momentum equation, and the diffusion term compactly, with the
diffusivity $\nu+2\nu_t$ interpolated to the mid-points. The production is the discrete counterpart
of $-\tfrac12\tau S$ consistent with the SGS force. It is $P_i=-\tfrac12\tau_iS_i$ for the wide
stencil and the average of the two adjacent mid-point values of $-\tfrac12\tau_{i+1/2}S_{i+1/2}$ for
the compact stencil, so that $\sum_iP_i=-\sum_iu_iF_{{\rm sgs},i}$ to machine precision. The energy removed
from the resolved field is thus exactly that received by $k_s$. The eddy viscosity and the
dissipation are evaluated with $\max(k_s,0)$, and $k_s$ is advanced with the time scheme of the velocity and limited from below by
$10^{-14}$ after each time step.

The central discretisation of the transport term does not preserve the positivity of $k_s$. At the
shocks, it produces negative values, which the limiter removes. In the baseline simulation with FC4,
$k_s$ is at its lower limit at $\val{sens.tke.wide.floor}\,\%$ of the grid points and instants of the
statistics window ($\val{sens.tke.compact.floor}\,\%$ with the compact stencil), and the limiter thereby adds SGS energy. The mean dissipation of $k_s$, $C_\varepsilon\avg{k_s^{3/2}}/\Delta$, is
$\val{les512_fd4rk4_tke.ksdiss}\,\epsin^R$ and the production is $\val{les512_fd4rk4_tke.ksprod}\,\epsin^R$,
so that the limiter supplies $\val{les512_fd4rk4_tke.kslimprod}$ times the production
($\val{les512_fd4rk4_tke_stag.kslimprod}$ with the compact stencil,
$\val{les512_fd4rk4_tke_ck025.kslimprod}$ and $\val{les512_fd4rk4_tke_stag_ck025.kslimprod}$ with
$C_k=0.25$, and $\val{sweep.tke.kslimprod.min}$ to $\val{sweep.tke.kslimprod.max}$ on the other
grids). The budget of the total energy is therefore not closed. The resolved field is affected
only through the eddy viscosity, which the added SGS energy raises. As a check, $k_s$ was also transported with the first-order donor-cell (upwind) scheme, which is conservative and keeps
$k_s$ positive. The limit is then practically never reached, and production and dissipation of $k_s$
balance. The model is also less dissipative (the SGS dissipation falls from
$\val{les512_fd4rk4_tke.sgsfrac}$ to $\val{les512_fd4rk4_tke_upw.sgsfrac}\,\%$ of the injection with
the wide stencil and from $\val{les512_fd4rk4_tke_stag.sgsfrac}$ to
$\val{les512_fd4rk4_tke_stag_upw.sgsfrac}\,\%$ with the compact one). By its errors, SGS
dissipation and resolved energy, it is equivalent to the Smagorinsky model with $\Cs=\val{sens.tke.cseq.upwind.min}$ to
$\val{sens.tke.cseq.upwind.max}$ instead of $\val{sens.tke.cseq.central.min}$ to
$\val{sens.tke.cseq.central.max}$. The pointwise error changes by $\val{sens.tke.upw.errmax}\,\%$ at most and the spectral error by up to $\val{sens.tke.upw.specmax}\,\%$ ($e_u=\val{les512_fd4rk4_tke_upw.err}$ instead of $\val{les512_fd4rk4_tke.err}$ with the wide
stencil and $\val{les512_fd4rk4_tke_stag_upw.err}$ instead of $\val{les512_fd4rk4_tke_stag.err}$ with
the compact one, and with $C_k=0.25$, $\val{les512_fd4rk4_tke_upw_ck025.err}$ instead of
$\val{les512_fd4rk4_tke_ck025.err}$ and $\val{les512_fd4rk4_tke_stag_upw_ck025.err}$ instead of
$\val{les512_fd4rk4_tke_stag_ck025.err}$). The limiter thus makes the present Deardorff model more dissipative than its equations prescribe. Without the limiter, the model with its standard constants performs
like the Smagorinsky model with $\Cs=0.16$ ($e_u=\val{les512_fd4rk4_smag.err}$), whereas with it
the error is slightly smaller.
The central discretisation, that of the momentum equation, is retained.

\paragraph{Declaration of competing interests.}
The author declares no known competing financial interests or personal relationships that could have
appeared to influence the work reported in this paper.

\bibliographystyle{unsrtnat-initials}
\renewcommand{\bibsection}{}
\setlength{\columnsep}{14pt}
\begin{multicols}{2}[\section*{References}]
\urlstyle{same}
\bibliography{refs}
\end{multicols}

\end{document}